\documentclass[11pt,a4paper]{article}
\pdfoutput=1

\usepackage{jheppub}
\usepackage[utf8]{inputenc}
\usepackage{amsmath,amssymb,amsthm}
\usepackage{physics,mathtools,tikz-cd,float}
\usepackage{hyperref}
\usepackage{booktabs}

\usepackage{tikz}
\usetikzlibrary{arrows.meta, positioning}

\makeatletter
\def\@fpheader{\vspace{0.1mm}}
\makeatother
\newtheorem{theorem}{Theorem}
\newtheorem{proposition}[theorem]{Proposition}
\newtheorem{definition}[theorem]{Definition}
\usepackage{colortbl}
\definecolor{ddred}{RGB}{198,31,31}
\definecolor{ddgreen}{RGB}{0,160,77}
\usepackage{hyperref}
\hypersetup{
    colorlinks=true,
    linkcolor=ddred,
    filecolor=blue,      
    urlcolor=ddred,
    citecolor=ddgreen}

\title{From Quantum Integrability to Gravity}

\author{Martina B\'{a}rtov\'{a}\,$^{a}$}
\author{and Samuel Valach\,$^b$\linebreak\vspace{-0.2cm}}

\affiliation[a]{School of Mathematics and Hamilton Mathematics Institute,
Trinity College, Dublin 2, Ireland}
\affiliation[b]{Faculty of Mathematics and Physics, University of Ljubljana, SI-1000, Ljubljana, Slovenia}

\abstract{In this paper we introduce a structural correspondence between certain quantum integrable lattice systems and semi-classical gravity. The lattice systems in question are a special class of integrable models with underlying Onsager algebra. By representing the Onsager generators as covariant derivatives, we map the defining conditions of the algebra into a generalized Klein-Gordon equation for the Riemannian curvature tensor in the semi-classical gravity. We solve these conditions in Minkowski, AdS$_3$ and dS$_3$ spacetimes and for the planar AdS black hole, where, for a natural class of solutions, the Onsager generators are isometry generators. In the curved examples, the tower of commuting charges seemingly collapses. We show that the charges nevertheless remain linearly independent over $\mathbb{C}$, and that the quantum Ising chain exhibits the same collapse within its momentum blocks, with spacetime playing the role of the Brillouin zone and the gravitational transfer matrix reproducing Onsager's dispersion relation. For the BTZ black hole, the Ising couplings are set by the left and right temperatures, the Brillouin zone becomes the region between the black hole horizons, and the critical point is the non-rotating black hole.}

\begin{document}

\maketitle


\section{Introduction and Summary}\label{s.intro}

In his solution of the two-dimensional Ising model, Onsager introduced an infinite-dimensional Lie algebra that now carries his name~\cite{Onsager:1943jn}. Four decades later, Dolan and Grady showed that a Hamiltonian $H=A+\lambda B$ is integrable whenever the two operators $A$ and $B$ satisfy a pair of cubic relations, now called the Dolan-Grady relations~\cite{Dolan:1981sh}. Every such pair comes with an infinite tower of mutually commuting conserved charges $J_m$, with $J_0=H$. Davies later proved that the two structures are equivalent: the Dolan-Grady relations generate the Onsager algebra~\cite{10.1063/1.529036}. Together, they define the class of Onsager integrable models, which includes the transverse-field Ising chain~\cite{Onsager:1943jn}, the generalized XZ models~\cite{Ahn:1990um}, $\mathbb{Z}_n$-symmetric quantum chains~\cite{VONGEHLEN1985351} and the superintegrable chiral Potts model~\cite{ALBERTINI1989741,davies1990onsager}.

The starting point of this paper is a simple observation. Both the Onsager algebra and the Dolan-Grady relations are purely algebraic. They do not specify on which space the operators act, whether this space is discrete or continuous, or what its dimension is. In the past, the generators were almost exclusively represented by spin operators on a lattice. Here we ask what happens if one instead chooses a continuous, geometric representation. Concretely, we represent the Dolan-Grady pair by covariant derivatives,
\begin{equation}
    A=\nabla_u\qq{and}B=\nabla_v,
\end{equation}
along two vector fields $u$ and $v$ on a spacetime $(M,g)$.

Throughout, we work in the standard setting of \textit{semi-classical gravity}: quantum fields propagate on a classical Lorentzian spacetime $(M,g)$. The metric $g$ should solve the semi-classical Einstein equations, sourced by the expectation value of the stress tensor of the quantum fields. In this paper, for concreteness, we pick a known solution -- Minkowski, AdS$_3$, dS$_3$ or the planar AdS black hole -- and treat the QFT as living on this fixed background, neglecting its backreaction.

Under this map, the commutator $[A,B]$ becomes the Riemann curvature of the spacetime. The Dolan-Grady relations then become differential conditions on the triplet $(u,v,g)$. In the simplest setting, these take the form of a generalized Klein--Gordon equation for the Riemann tensor, with squared mass given by the constant $\alpha$ of the Dolan-Grady relations. Every (non-degenerate) solution comes with an infinite tower of mutually commuting operators $J_m$. Requiring $J_0=\nabla_{u+v}$ to be associated with a conserved quantity of the QFT forces $w=u+v$ to be a Killing vector.\footnote{Thus acting as an \textit{external} (spacetime) symmetry, as opposed to the lattice side, where it is usually associated with \textit{internal} symmetries.} Even without this requirement, the tower is highly non-trivial and may serve as a useful basis with respect to which one can decompose the Hilbert space. The construction can be read in two ways. For a fixed metric, it is a set of equations for the vector fields $(u,v)$ from which the Onsager tower can be constructed. As a joint system for $(u,v,g)$, it also constrains the background itself.

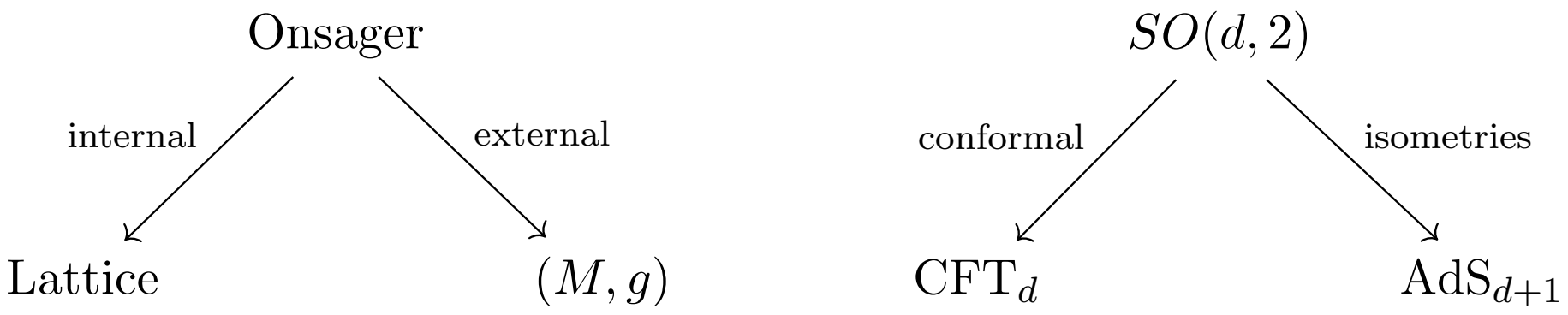
\begin{figure}[ht]
\centering
\begin{tikzcd}[column sep=0.9em, row sep=3.2em]
& \text{Onsager}
    \arrow[dl, swap, "\text{internal}"]
    \arrow[dr, "\text{external}"]
& & \quad\,\, & & SO(d,2)
    \arrow[dl, swap, "\text{conformal}"]
    \arrow[dr, "\text{isometries}"]
& \\
\text{Lattice} & & \phantom{b}(M,g) & & \text{CFT}_d & & \text{AdS}_{d+1}
\end{tikzcd}
\caption{Left: the structural correspondence studied in this paper, in which an Onsager integrable lattice model and a QFT on a curved background $(M,g)$ provide two distinct realizations of the Onsager algebra. The algebra is associated with internal symmetries for the lattice model but external (i.e.\ spacetime) ones in the QFT. Right: the bottom-up view of the AdS/CFT correspondence, in which CFT$_d$ and AdS$_{d+1}$ are two realizations of the same symmetry group $SO(d,2)$.}
\label{fig:duality}
\end{figure}

As we will see on concrete examples such as the transverse Ising chain, one can relate various properties of the lattice models to the properties of the semi-classical gravity. This is because the Onsager integrable lattice models and our curved spacetime Dolan-Grady construction appear as two distinct realizations of the same algebra, see Figure~\ref{fig:duality}. It is instructive to contrast it with the \textit{bottom-up} view of the AdS/CFT correspondence~\cite{Maldacena:1997re, Gubser:1998bc, Witten:1998qj}, in which AdS$_{d+1}$ and CFT$_d$ are regarded as two realizations of the same symmetry group $SO(d,2)$: as isometries on one side and as conformal transformations on the other. In our case, the shared structure is the infinite-dimensional Onsager algebra, and the two sides are of a very different nature -- a discrete quantum spin chain on one side and the continuous geometry of a Lorentzian spacetime on the other. The guiding question of this paper is then a simple one: given a certain structure on one side, what does it correspond to on the other?

Our results point in two directions:

First, the construction offers a new way of organizing spacetime symmetries. Requiring $J_0=\nabla_w$ to be a symmetry generator, the Dolan-Grady relations constrain how the Killing vector $w$ can be split into the pair $(A,B)=(\nabla_u,\nabla_v)$. A priori, there is no reason why $u$ and $v$ should be related to any symmetry. Nevertheless, in the curved examples of this paper, within the natural class of solutions whose integral curves are geodesics, the Dolan-Grady relations force $u$ and $v$ to be Killing vectors themselves. In AdS$_3$ the splitting is even unique: $u$ and $v$ are precisely the left- and right-moving components of $w$, i.e.\ the Onsager splitting of an isometry is its chiral decomposition. Once the pair is fixed, the higher charges produce more independent isometries within the subalgebra generated by $u$ and $v$. What the Onsager structure adds is a selection: the tower picks a family of mutually commuting isometry generators. Commuting sets of spacetime symmetries can thus be realized as (truncated) Onsager towers, the spacetime counterpart of the tower of conserved charges of an integrable spin chain.

Second, and more importantly, the construction lets us relate properties of certain lattice systems to those of the gravitational background, and of black holes in particular, in a consistent way. At first sight, the correspondence seems to fail already at the level of the charges $J_m$. In all of our curved examples, the gravitational tower appears to collapse: every higher charge takes the form $J_m=J_0+\big(T_m(\Xi)-1\big)\mathcal{M}$, where $T_m$ are the Chebyshev polynomials, $\mathcal{M}$ is a fixed endomorphism and $\Xi$ is a local scalar built from the geometry and the vector fields $(u,v)$, which plays the role of a spectral parameter. We show that this collapse holds only over the ring of smooth functions on $M$. Over $\mathbb{C}$, which is the relevant notion for quantum operators, the charges remain linearly independent whenever $\Xi$ is non-constant, as it is in all our curved examples. Exactly the same fibrewise collapse occurs on the lattice. After the Jordan-Wigner and Fourier transformations of the transverse-field Ising chain, the charges in each momentum block take the form $\mathcal{J}_m(p)=T_m(\cos p)\,\mathcal{J}_0(p)$. More abstractly, both realizations are governed by evaluation representations of the same loop algebra~\cite{10.1063/1.529036,date2000algebraic}. Under this correspondence, the Brillouin zone is replaced by spacetime, the pseudospin $\mathfrak{su}(2)_p$ by the local Lorentz algebra $\mathfrak{so}(1,2)_z$ at each point $z$, and $\cos p$ by the spectral parameter $\Xi$.

We then give this structural correspondence a physical meaning through the transfer matrix, the object for which Onsager originally introduced the algebra. Its gravitational counterpart factorizes into an isometry and a local Lorentz transformation whose spectrum reproduces Onsager's dispersion relation exactly under the identification $\cos p\leftrightarrow\Xi$. The rotating BTZ black hole~\cite{Banados:1992wn,Banados:1992gq} is the quotient of AdS$_3$ by precisely the isometry-part of the transfer matrix. On it, the transfer matrix simplifies significantly and via the structural correspondence every feature of the Ising spectrum acquires a geometric counterpart. In particular:
\begin{itemize}
    \item the two Ising couplings are set by the left and right temperatures of the black hole,
    \item the Brillouin zone is the region between the inner and outer horizons, and the lattice momentum measures the proper time elapsed since the inner horizon,
    \item the band edges lie on the horizons, with the gap on the outer horizon and the top of the band on the inner one,
    \item complex momenta, which set the correlation lengths, correspond to the regions outside the black-hole interior,
    \item the critical point of the Ising model is the non-rotating black hole, and away from it the mass of the Majorana fermion is set by the angular momentum,
    \item Kramers--Wannier duality reverses the angular momentum of the black hole.
\end{itemize}
The collapse of the tower, which initially looked like an obstruction, thus turns out to be the organizing principle of the correspondence. We stress that the resulting dictionary is kinematical -- it matches algebraic structures and spectra, and whether it extends to the dynamics of the two systems remains an open question.

Finally, the construction is not restricted to the examples studied here. We focus on maximally symmetric spacetimes and the black brane because they allow explicit solutions, and for the same reason we mostly impose additional simplifying assumptions. The map and the Dolan-Grady conditions, however, are much more general. This includes solutions of the semi-classical Einstein equations with backreaction, as well as backgrounds with higher-curvature corrections, for which the same steps can be followed.

\subsection*{Outline}

The rest of the paper is organized as follows. In Section~\ref{s.integrability} we review the Onsager algebra and the Dolan-Grady relations, list examples of Onsager integrable lattice models, and show how the transverse-field Ising chain decomposes into $2\times2$ momentum blocks. In Section~\ref{s.gravity} we construct the map to semi-classical gravity, derive the Dolan-Grady conditions on $(u,v,g)$, and discuss when the resulting tower is associated with conserved quantities. Section~\ref{s.exmpls} contains explicit solutions in Minkowski, AdS$_3$, dS$_3$ and the planar AdS black brane, where we also observe the algebraic collapse of the tower. In Section~\ref{s.resolution} we resolve the collapse and derive the structural dictionary between the lattice and gravity sides. In Section~\ref{s.trans} we construct the gravitational transfer matrix and apply it to the BTZ black hole. We conclude in Section~\ref{s.disc} with a discussion and directions for future work. In Appendix~\ref{a.lbd} we restore the Dolan-Grady coupling $\lambda$, which is set to one in the main text, while Appendix \ref{a.killing} discusses some of the more technically involved computations.


\section{Onsager Quantum Integrability}\label{s.integrability}

In the lattice theory certain systems possess a remarkable property -- their transfer matrix can be diagonalized with respect to mutually commuting operator basis generated by the Onsager algebra generators. This class of (quantum or classical) integrable models is called \textit{Onsager integrable}. The Hamiltonian of such systems can then be written as an element of the algebra. There is a well-established apparatus for treating such (lattice) systems within this class. If one wishes to examine quantum integrable systems admitting the Onsager algebra structure, then the apparatus ensures the existence of the infinite tower of mutually commuting operators (conserved charges) coming from one generating equation. One might also choose a finite dimensional representation by choosing a closure of the algebra to treat classical systems or finite lattice (or chain) systems in general. In this section we provide basic definitions and properties of Onsager integrability.

\subsection{Onsager Algebra}
The Onsager algebra was first constructed by Lars Onsager in the investigation of the planar Ising model on finite lattice \cite{Onsager:1943jn}. This underlying structure provides an algebraic approach to integrability, as one is able to use the algebra to diagonalize the transfer matrix and define a tower of mutually commuting operators. This extra structure of certain integrable models led some authors to call the Onsager integrable models \textit{superintegrable} (most famously the ``superintegrable'' chiral Potts model~\cite{ALBERTINI1989741,date2000algebraic,davies1990onsager}).
\begin{definition}
Onsager algebra $\mathcal{O}$
\end{definition}
\noindent is an infinite dimensional non-associative Lie algebra over the field $\mathbb{K}$ with a Lie bracket $[\cdot,\cdot]:\mathcal{O}\times\mathcal{O}\longrightarrow\mathcal{O}$ generated by $span(\mathcal{O})=\{A_m, \, G_\ell\, \big|\, m\,\in\,\mathbb{Z},\,\ell\,\in\,\mathbb{N}_+\}$, with generators satisfying
\begin{flalign}
[A_\ell,A_m]&=a\, G_{\ell-m}, \qquad\qquad \qquad \ell>m,\nonumber\\
[G_\ell,A_m]&=b\Big(A_{m+\ell}-A_{m-\ell}\Big),\label{onsager}\\
[G_\ell,G_m]&=0,\nonumber
\end{flalign}
where the skew-symmetry of the Lie bracket dictates $G_\ell=-G_{-\ell}$ and $G_0=0$.\vspace{0.3cm}\\ 
\noindent\textbf{Remark:} The presented definition of the algebra \eqref{onsager} uses a general normalization of $a,b\in\mathbb{C}$ rather than explicitly spelled out factors. There is a certain freedom one has in choosing the factors as they appear in the \textit{defining} relations for $G$'s and $A$'s. This remark will be discussed later.

One may also examine the classical Onsager integrable systems or quantum integrable systems on the finite lattice/chain (including loops). This is done via choosing a specific algebra closure $\sum \gamma_i A_i=0$ . In this case, the eigenvalues of the Hamiltonian can be directly calculated, which is a matter of \cite{davies1990onsager}. The original Onsager's  generators were used in the finite dimensional matrix representation $A_m,G_\ell\,\in\, \text{Mat}(2^L\!\times 2^L)$ together with the algebra closure $A_{2L}=A_0$ in order to describe the classical 2D Ising model on a cylinder\cite{Onsager:1943jn}. 

The finite case is not the matter of this paper, since we focus on the general description and infinite dimensional case. The presented definition \eqref{onsager} is purely algebraic and a priori does not specify any representation of its generators, which will be the core fact used in the later sections.

\subsection*{Dolan-Grady Relations}

Forty years later to Lars Onsager, Louise Ann Dolan and her student Michael Grady \cite{Dolan:1981sh} rediscovered the Onsager algebra structure in certain integrable models while also directly constructing the set of mutually commuting operators using the Onsager algebra generators \eqref{onsager}. Their approach featured Onsager algebra only implicitly, as their setup was seemingly completely different. It had been only later proven by Brian Davies \cite{10.1063/1.529036} that the two definitions are, in fact, isomorphic\footnote{The proof uses the normalization $a=4$ and $b=2$ but remains valid for the general one as well. One just needs to change prefactors accordingly.} under the map $A \longmapsto A_0$ and $B \longmapsto A_1$.

The results of Dolan and Grady are as follows. A model with Hamiltonian 
\begin{equation}\label{model}
H=A +\lambda B
\end{equation} 
is integrable by construction when the operators $A,B$ satisfy the following relations
\begin{definition}
Dolan-Grady relations
\end{definition}
\vspace{-5mm}
\begin{align}
    \comm{A}{\comm{A}{\comm{A}{B}}}&=\alpha\comm{A}{B},\label{e.DG1}\\
    \comm{B}{\comm{B}{\comm{B}{A}}}&=\alpha\comm{B}{A}.\label{e.DG2}
\end{align}
To illustrate the link between the relations \eqref{e.DG1}, \eqref{e.DG2} and the Onsager algebra \eqref{onsager} we commute the first two generators 
\begin{flalign}
&[A_1,A_0]=a \,G_1,\\
&[A_1,[A_1,A_0]]=a\,[A_1,G_1]=-ab\Big(A_2-A_0\Big),\\
&[A_1,[A_1,[A_1,A_0]]]=-a^2b\Big(G_{-1}-G_{1}\Big)=2a^2b\,G_1=2ab\, [A_1,A_0],\\
&[A_0,[A_0,[A_0,A_1]]]=a^2b\Big(G_{-1}-G_{1}\Big)=-2a^2b\,G_1=2ab\, [A_0,A_1].
\end{flalign}

The proportionality constant $\alpha\in\mathbb{C}$ in \eqref{e.DG1}, \eqref{e.DG2} is exactly determined by the choice of the Onsager normalization in \eqref{onsager} as $\alpha=2ab$. Another way to look at it is that once working with a concrete integrable Hamiltonian $H=A+\lambda B$, the operators already carry some information about the normalization that needs to be used. 

In statistical physics the most prominent example is 1D Ising model 
\begin{equation}
H=A+\lambda B\quad  \text{with}\quad A=-\sum_j\sigma^1_j\quad\text{and}\quad B=\sum_j\sigma^3_j\sigma^3_{j+1},
\end{equation}
yielding $\alpha=16$ when plugged in the Dolan-Grady relations (if one uses the standard Pauli normalization\footnote{$[\sigma^i,\sigma^j]=2i\sigma^k$ with the cyclic permutations $i,j,k=1,2,3$.}). This is consistent with the choice of $a=4$ and $b=2$ that is standard in the literature. More examples are listed in Section \ref{examp}.

The tower of conserved charges constructed by Dolan and Grady\footnote{Notation in \cite{Dolan:1981sh} is different and reads as $W_{2n}=-A_n$ and $\widetilde{W}_{2n}=A_{n+1}$.} is
\begin{equation}\label{charges0}
2J_m=A_m+ A_{-m}+\lambda\big( A_{1+m}+A_{1-m}\big),\qquad m=0,1,2\ldots
\end{equation}
where $\lambda$ is the coupling parameter that appears in the Hamiltonian \eqref{model}. Then by the construction the first few charges are 
\begin{align}
    J_0&=A_0+\lambda A_1=A+\lambda B\,\equiv H\,, \label{e.J0}\\
    J_1&=B+\lambda A+\frac{1}{\alpha}[[A,B],A-\lambda B]\,,\label{e.J1}\\
    J_2&=A+\lambda B +\frac{2}{\alpha^2}[[A,B],[[A,B],A+\lambda B]]=H+\frac{2}{\alpha^2}[[A,B],[[A,B],H]]\,.\label{e.J2}
\end{align}

\subsection{Methodology}\label{ss.metho}

The main work of this paper uses the following simple idea. By \cite{10.1063/1.529036} we know that the Dolan-Grady relations and the Onsager algebra are in fact isomorphic. Thus instead of starting with a Hamiltonian of some specific model and proving it fits within the algebraic description, we start with the Dolan-Grady conditions and then solve them for $A,B$ to then construct the integrable Hamiltonian and the whole corresponding Onsager algebra.

\begin{center}
\boxed{
\begin{tikzpicture}[
    >=Stealth,node distance=0.8cm,every node/.style={align=center, font={\fontsize{10pt}{10pt}\selectfont}}]
    \node (eqs) {$
        \begin{aligned}
            [A,[A,[A,B]]]\!&=\!\alpha [A,B]\\
            [B,[B,[B,A]]]\!&=\!\alpha [B,A]
        \end{aligned}$};
    \node (anz) [right=of eqs] {ansatz\\$A, B$};
    \node (solve) [right=of anz] {solve\\$A, B$};
    \node (charges) [right=of solve] {construction of $\mathcal{O}$,\\conserved charges,\\transfer matrix$\ldots$};
    \draw[->] (eqs) -- (anz);
    \draw[->] (anz) -- (solve);
    \draw[->] (solve) -- (charges);
\end{tikzpicture}
}
\end{center}

A crucial step comes when we choose to represent the generators in a continuous, geometric manner, rather than a discrete lattice or fermion description.

\subsection*{Degenerate Pairs}\label{degen}

In order to be able to generate an infinite tower of independent conserved charges, we need to make sure all operators are well-defined and nontrivial. Apart from the obvious $A\neq B$, $\alpha, A,\,B\neq 0$ and $[A,\,B]\neq0$ there are two more conditions worth mentioning. An important loophope in the construction of the isomorphism between Dolan-Grady and Onsager algebra not discussed explicitly in \cite{Dolan:1981sh} is that there can exist operators satisfying the Dolan-Grady conditions \eqref{e.DG1},\eqref{e.DG2} that fail to generate the full Onsager algebra.

Such pairs include solutions in the form
\begin{equation}
    [A,\,[A,\,B]]= \gamma B\quad\text{or}\quad [B,\,[B,\,A]]=\widetilde{\gamma}A\,.
\end{equation}
In this particular case the Onsager algebra is not generated because the generators start to be linearly dependent on each other or just plainly vanish, e.g.
\begin{flalign}
    A_2&=A_0+\frac{1}{b}[G_1,A_1]=A_0-\frac{1}{ab}[A_1,[A_1,A_0]]=\Big(1-\frac{2\widetilde{\gamma}}{\alpha}\Big)A_0\\
    a\, G_2&=[A_2,A_0]=0\,.
\end{flalign}
An explicit example would be a certain class of tridiagonal Leonard pairs \cite{terwilliger1999two}  or $sl_2(\mathbb{K})$ algebra generators
\begin{equation}
\begin{split}
    [h,e]&=2e\qquad [h,f]=-2f\qquad [e,f]=h\\
    [h,e+f]&=2e-2f\quad \Rightarrow \quad [h,[h,e+f]]=4(e+f)\,.
\end{split}
\end{equation}

Generally, we want to avoid the cases where $A$, $B$ and $[A,B]$ close into a 3-dimensional algebra. If this is the case, one says $A$ and $B$ form a \textit{degenerate pair} and the Onsager tower will include just one independent charge. We are thus not interested in these cases.

Importantly, this is (philosophically) different than what happens for a finite dimensional lattice systems, where the algebra closes after a finite number of steps,\footnote{This is equivalent to choosing boundary conditions for a lattice system, e.g.~in \cite{Onsager:1943jn} Onsager used $A_{2L}=A_0$ or $\sum c_i A_i=0$ in \cite{davies1990onsager}.} but the Dolan-Grady relations are still satisfied nontrivially.

\subsection{Examples}\label{examp}

Let us list some explicit examples of models governed by the Onsager algebra.

\subsection*{Spin-chain Examples}

Some discrete statistical physics models (with a convenient choice $a=4$, $b=2$) include:

\begin{itemize}
\item The 1D transverse field Ising model 
\begin{equation}\label{transising}
    H=-\sum_j\Big( \sigma^1_j +\lambda \sigma^3_j \sigma^3_{j+1}\Big) \quad \text{with}\quad A=-\sum_j\sigma^1_j\quad\text{and}\quad B=\sum_j\sigma^3_j\sigma^3_{j+1}.
\end{equation}

\item The Kitaev chain (and related)
\begin{equation}
    H=\sum_j\Big( \sigma^2_{2j}\sigma^2_{2j+1} +\lambda \sigma^1_{2j-1} \sigma^1_{2j}\Big) \quad \text{with}\,\,A=\sum_j\sigma^2_{2j}\sigma^2_{2j+1}\,\,\text{and}\,\, B=\sum_j \sigma^1_{2j-1} \sigma^1_{2j}.
\end{equation}
In fact, Kitaev chain and many other models related via Jordan-Wigner transformation~\cite{Minami:2017lld,Minami:2021vlr} can be mapped to the above 1D transverse Ising model

\item Generalized XZ models (the Ising family)
\begin{align}
    H[\lambda_m]=&\sum_j \Big(\lambda_0\sigma^1_j+\lambda_1\sigma^3_j\sigma^3_{j+1}+\sum_{m=2}(-1)^{m+1}\lambda_m\sigma^3_j\sigma^1_{j+1}\sigma^1_{j+2}\cdots\sigma^1_{j+m-1}\sigma^3_{j+m}\nonumber\\
    &+\sum_{m=1}(-1)^{m+1}\lambda_{-m}\sigma^2_j\sigma^1_{j+1}\sigma^1_{j+2}\cdots\sigma^1_{j+m-1}\sigma^2_{j+m}\Big).
\end{align}
This family of models can again be obtained from the 1D transverse field Ising model by applying the construction of Ahn and Shigemoto \cite{Ahn:1990um} which is slightly different than the one of Dolan and Grady.

\item $\mathbb{Z}_N$-symmetric model (non-free fermion example)
\vspace{0.2cm}\\
All the above examples are considered free fermion examples in the sense that they are connected to 1D quantum Ising model which is a free fermion model. However von Gehlen and Rittenberg \cite{VONGEHLEN1985351} proved the following model is Onsager integrable
\begin{equation}
    -H=\sum_j M^z_j+\frac{1}{2}\lambda \sum_j \!\sum_{k=1}^{N-1}\left(1-i\,\text{cot}\frac{\pi k}{N}\right)\Gamma_j^k \,\,\Gamma_{j+1}^{N-k}\equiv A+\lambda B,
\end{equation}
with the definitions
\end{itemize}
\vspace{-0.5cm}
\begin{equation}
    \qquad M^z_j=\!\sum_{k=1}^{N-1}\frac{e^{-i\left(\frac{\pi}{2}-\frac{\pi k}{N}\right)}}{2\sin \frac{\pi k}{N}}\,\sigma_j^{\,k}\,,\,\,\,
\sigma_j = \!\left(\begin{smallmatrix}
1 & & & & \\
& \omega & & & \\
& & \omega^2 & & \\
& & & \!\!\!\ddots & \\
& & & & \omega^{N-1}\!
\end{smallmatrix}\right)_{\!j}
,\,\Gamma_j =\!\left( \begin{smallmatrix}
0 &  \phantom{ww} &      &     & & \phantom{ii}1 \\
1 & \phantom{\frac{|}{.}}0 &      &     & & \\
  & \,\,1 &  0    &     & & \\
  &   &\,\,\ddots&  \!\ddots   & & \\
  &   &      &  \phantom{\big{|}}1 &\,0  & \\
  &   &      &   &\phantom{i}1  & \phantom{ii}0
\end{smallmatrix}\right)_{\!j}\nonumber
\end{equation}
\begin{itemize}
\item[] and $\omega=\text{exp}(2\pi i/N)$. Note, that for $N=2$ the model coincides with the Ising model \eqref{transising} and for $N=3$ with Potts model (this one is a bit more complicated as extra adjustments have to be done and the details are discussed in \cite{VONGEHLEN1985351}).
\end{itemize}

\subsection*{Fermion Examples}

Using single component complex fermions as the defining operators yields $(\alpha; a,b)=(4;-i,2i)$ as the most convenient choice. To simplify the formulas, it is useful to decompose a complex fermion on $j$-th site of the lattice/chain into a sum of two Majorana\footnote{We dare to use $\mathfrak{frak}$ font for Majorana fermions to avoid any possible clash of notation.} fermions $c_j=\frac{1}{2}(\mathfrak{a}_j+i \mathfrak{b}_j)$.

\begin{itemize}
    \item (1+1)D staggered fermions \cite{Chatterjee:2024gje}
    \begin{equation}
        H=-i\sum_{j=1}^L\left(c^\dagger_j \,c^{\phantom{\dagger}}_{j+1}+c^{\phantom{\dagger}}_j\,c^\dagger_{j+1} \right)=-\frac{i}{2}\sum_{j=1}^L\big(\mathfrak{a}_j \,\mathfrak{a}_{j+1}+\mathfrak{b}_j\,\mathfrak{b}_{j+1} \big)\,,
    \end{equation}
    from which the Onsager generators read\footnote{Notation in the cited paper is $A_n=Q_n$ and $A_0=Q^V,\,A_1=Q^A$.}
    \begin{equation}
        A_n=\frac{i}{2}\sum_j\mathfrak{a}_j\,\mathfrak{b}_{j+n}\,\,,\quad A_0=\frac{i}{2}\sum_j\mathfrak{a}_j\,\mathfrak{b}_{j}=\sum_j\left(c^\dagger_j\,c^{\phantom{\dagger}}_j-\frac{1}{2}\right).
    \end{equation}
    Interestingly, the first Onsager generator $A_0$ is the fermion number generator with which the Hamiltonian commutes $[H,A_0]=0$. In the continuum limit the Hamiltonian becomes the one of a single free Dirac fermion $\sim \bar{\Psi}\Gamma^\mu \partial_\mu \Psi$, see \cite{Chatterjee:2024gje}.
    
    \item Graphene toy model \cite{Pace:2025rfu}\vspace{0.2cm}\\
    This model essentially describes spinless fermions with a single complex fermion operator $c_{{\bf{r}}}$ on a honeycomb lattice ${\bf{r}}\in\Lambda_h$  summed over the nearest neighbours sites $({\bf{r}},{\bf{r'}})$ 
    \begin{equation}
        H=\sum_{({\bf{r}},{\bf{r'}})}c^\dagger_{{\bf{r}\phantom{'}}}c^{\phantom{\dagger}}_{{\bf{r}'}}.
    \end{equation}
    Using the vector labelling of the original paper
    \begin{equation}
        A_{{\bf{x}}}=\frac{i}{2}\sum_{{\bf{r}}\in\Lambda_h}\mathfrak{a}_{{\bf{r}}}\,\mathfrak{b}_{{\bf{r+x}}}\,\,,\,\,
        G_{{\bf{x}}}=\frac{i}{2}\sum_{{\bf{r}}\in\Lambda_h}\left(\mathfrak{a}_{\bf{r}}\mathfrak{a}_{{\bf{r+x}}}-\mathfrak{b}_{\bf{r}}\mathfrak{b}_{{\bf{r+x}}}\right),
    \end{equation}
    where the vector-labelled generators satisfy Onsager algebra relations for any two Bravais vector lattice shifts ${\bf{x_1}},{\bf{x_2}}$.

    \item (3+1)D staggered fermions (or $\pi$-flux models)~\cite{Kourkoulou:2026lzx,Aoki:2025vtp,Catterall:2025vrx,Kim:2025tzc}\vspace{0.2cm}\\
    This model describes free fermions in (3+1) dimensions. The Onsager algebra used here needs to be generalized to \textit{G--Onsager} algebra, where $G$ is a crystalline symmetry group (lattice vector translations) \cite{Pace:2025rfu}. If $G$ is abelian, the defining relations are similar to Onsager's, while if $G=\mathbb{Z}$ the $\mathbb{Z}$--Onsager is the original \cite{Onsager:1943jn} Onsager exactly.\\
    Taking a cubic lattice with sites labelled by ${\bf{r}}=(x,y,z)\in\mathbb{Z}_3$
    \begin{equation}
        H=\frac{i}{4}\sum_{{\bf{r}}}\!\sum_{k=1}^3\eta_k({\bf{r}})\left(\mathfrak{a}_{\bf{r}\phantom{\hat{{\bf{i}}}}\!}\mathfrak{a}_{{\bf{r}}+\hat{{\bf{k}}}}+\mathfrak{b}_{\bf{r}\phantom{\hat{{\bf{i}}}}\!}\mathfrak{b}_{{\bf{r}}-\hat{{\bf{k}}}}\right),
    \end{equation}
    where $\hat{{\bf{k}}}$ denotes a shift by a single lattice site in the $k = 1, 2, 3$ direction and
    \begin{equation}
        \eta_1({\bf{r}})=-1\,,\,\,\eta_2({\bf{r}})=(-1)^x\,,\,\,\eta_3({\bf{r}})=(-1)^{x+y}.
    \end{equation}
    Due to the vector labelling one needs to be a bit more careful with labels of the Onsager generators. For example the fermion number operator will be one of the charges as in (1+1)D case
    \begin{equation}
        A_{\mathbf{0}}=\frac{i}{2}\sum_{{\bf{r}}}\mathfrak{a}_{{\bf{r}}}\,\mathfrak{b}_{{\bf{r}}}=\sum_{{\bf{r}}}\left(c^\dagger_{{\bf{r}}}\,c^{\phantom{\dagger}}_{{\bf{r}}}-\frac{1}{2}\right)\,.
    \end{equation}
\end{itemize}

\subsection{Fermionization}\label{ss.jw_momentum}

To understand better how the Onsager algebra $\mathcal{O}$ acts in the Hilbert space it is instructive to examine the transverse-field Ising chain as introduced above \eqref{transising} and map it explicitly to the fermion algebra, same way Bruria Kaufman did in \cite{Kaufman:1949ks}.\footnote{We shall use the Majorana fermions of Subsection~\ref{examp}, which map to her gamma operators as $\Gamma_{2j-1}=\mathfrak{a}_j$ and $\Gamma_{2j}=\mathfrak{b}_j$.} The Ising spin-chain is defined on the chain of length $L$ as
\begin{equation}\label{e.ising_ham}
    H = A_0 + \lambda A_1, \qquad A_0 = -\sum_{j=1}^L \sigma_j^1, \qquad A_1 = \sum_{j=1}^L \sigma_j^3 \sigma_{j+1}^3,
\end{equation}
where $H,A_1,A_0\in\, \text{Mat}(2^L\!\times 2^L)$ and a cyclicity condition $\sigma^a_{j+L}\equiv\sigma^a_j$ is assumed. Note that the sign of $A_0$ is purely conventional. This particular choice of generators results in Dolan-Grady relations \eqref{e.DG1}--\eqref{e.DG2} with $\alpha = 16$. Since $\alpha=2ab$, this fixes only the product of the normalization constants in \eqref{onsager}, $ab=8$. We keep $a$ general and set $b=8/a$, with $a=4$, $b=2$ being the standard choice. Recursively applying the commutation relations \eqref{onsager} one can derive \cite{Onsager:1943jn} the general operators\footnote{For a comprehensive summary see for example \cite{perk2017onsager}.}
\begin{align}
    A_m &= \sum_{j=1}^L \sigma_j^3 \Big(\prod_{k=1}^{m-1} \sigma_{j+k}^1\Big) \sigma_{j+m}^3,\qquad A_{-m} = \sum_{j=1}^L \sigma_j^2 \Big(\prod_{k=1}^{m-1} \sigma_{j+k}^1\Big) \sigma_{j+m}^2, \label{e.spin_strings_A}\\
    G_\ell &= -\frac{2i}{a}\sum_{j=1}^L \Big[ \sigma_j^3 \Big(\prod_{k=1}^{\ell-1} \sigma_{j+k}^1\Big) \sigma_{j+\ell}^2+ \sigma_j^2 \Big(\prod_{k=1}^{\ell-1} \sigma_{j+k}^1\Big) \sigma_{j+\ell}^3 \Big], \label{e.spin_strings_G}
\end{align}
for $m,\ell\in\mathbb{N}_+$, while $G_{-\ell}=-G_\ell$ and $G_0=0$.

The generators \eqref{e.spin_strings_A}--\eqref{e.spin_strings_G} act on the $2^L$-dimensional Hilbert space $\mathcal{H} = (\mathbb{C}^2)^{\otimes L}$. The algebraic structure simplifies under the Jordan-Wigner transformation \cite{Jordan:1928wi}. Introducing one component fermionic creation and annihilation operators $c_j^\dagger, c^{\phantom{\dagger}}_j$ satisfying the canonical anticommutation relations
\begin{equation}
    \acomm{c^{\phantom{\dagger}}_j}{c_\ell^\dagger} = \delta^{\phantom{\dagger}}_{j\ell}, \qquad \acomm{c^{\phantom{\dagger}}_j}{c^{\phantom{\dagger}}_\ell} = \acomm{c_j^\dagger}{c_\ell^\dagger} = 0\,,\quad \text{and}\quad c_j=\frac{1}{2}\big(\mathfrak{a}_j+i\mathfrak{b}_j\big)\,,
\end{equation}
where the Majorana fermions are Hermitian and normalized as $\acomm{\mathfrak{a}_j}{\mathfrak{a}_\ell}=\acomm{\mathfrak{b}_j}{\mathfrak{b}_\ell}=2\delta_{j\ell}$, $\acomm{\mathfrak{a}_j}{\mathfrak{b}_\ell}=0$. The Jordan-Wigner transformation then reads
\begin{equation}\label{e18}
    \sigma_j^1 = -i\,\mathfrak{a}_j\mathfrak{b}_j=1-2c_j^\dagger c^{\phantom{\dagger}}_j\,, \qquad 
    \sigma_j^2 = -\left(\prod_{k=1}^{j-1}\sigma^1_k\right) \mathfrak{b}_j\,,\qquad 
    \sigma_j^3 = \left(\prod_{k=1}^{j-1}\sigma^1_k\right)\mathfrak{a}_j\,.
\end{equation}
As a result, every generator of the Onsager algebra becomes strictly  bilinear in fermion operators:
\begin{align}
    A_m&=-i\sum_{j=1}^L\mathfrak{b}_j\mathfrak{a}_{j+m}
    =\sum_{j=1}^L \big(c_j^\dagger 
    -c^{\phantom{\dagger}}_j\big)\big(c_{j+m}^\dagger + c^{\phantom{\dagger}}_{j+m}\big)\,, \qquad m\in\mathbb{Z}, \label{e.fermion_Am}\\
    G_\ell &= -\frac{2}{a}\sum_{j=1}^L \big(\mathfrak{a}_j\mathfrak{a}_{j+\ell}-\mathfrak{b}_j \mathfrak{b}_{j+\ell}\big)=-\frac{4}{a}\sum_{j=1}^L\big(  c^\dagger_j c^\dagger_{j+\ell}+c^{\phantom{\dagger}}_j c^{\phantom{\dagger}}_{j+\ell}\big)\,, \qquad \ell\in\mathbb{Z}. \label{e.fermion_Gl}
\end{align}

Because the fermionized generators \eqref{e.fermion_Am}--\eqref{e.fermion_Gl} are translationally invariant and quadratic, they can be block-diagonalized when going to momentum space via discrete Fourier transform
\begin{equation}
    c_j = \frac{1}{\sqrt{L}}\sum_{p} e^{-i pj} c_p,
\end{equation}
where the lattice quasimomentum $p$ lies in the first Brillouin zone $p \in (-\pi, \pi)$, with $p=(2l-1)\pi/L$ for integers $l$. The transformation pairs each momentum mode $+p$ with $-p$. Grouping the positive-momentum pairs $p \in (0, \pi)$ into two-component spinors,
\begin{equation}\label{e.steve}
    \Psi_p = \mqty(c_p \\ c_{-p}^\dagger), \qquad \Psi_p^\dagger = \mqty(c_p^\dagger\phantom{f} & \, c_{-p}),
\end{equation}
the Onsager generators decompose into a direct sum of $2 \times 2$ matrix blocks acting on the independent two-dimensional subspaces at each quasimomentum $p$:
\begin{equation}\label{e.direct_sum_p}
    A_m = \sum_{p>0} \Psi_p^\dagger\,\mathcal{A}_m(p)\,\Psi_p, \qquad G_\ell = \sum_{p>0} \Psi_p^\dagger\,\mathcal{G}_\ell(p)\,\Psi_p.
\end{equation}
Denoting the Pauli matrices acting in the two-dimensional pseudospin space by $\tau^1, \tau^2, \tau^3$, the fundamental Dolan-Grady pair within a fixed-$p$ block takes the form
\begin{equation}\label{e24}
    \mathcal{A}_0(p) = 2\tau^3, \qquad \mathcal{A}_1(p) = 2\Big(\cos(p)\,\tau^3 + \sin(p)\,\tau^2\Big).
\end{equation}
More generally, a spatial separation of $m$ lattice sites in \eqref{e.fermion_Am}--\eqref{e.fermion_Gl} simply translates into a multiple-angle phase $e^{\pm i m p}$ in Fourier space, yielding
\begin{equation}\label{e.Onsager_p_blocks}
    \mathcal{A}_m(p) = 2\Big(\cos(m p)\,\tau^3 + \sin(m p)\,\tau^2\Big), \qquad \mathcal{G}_\ell(p) = \frac{8i}{a}\sin(\ell p)\,\tau^1,
\end{equation}
for $m,\ell\in\mathbb{Z}$; for the standard normalization $a=4$ this is $\mathcal{G}_\ell(p)=2i\sin(\ell p)\,\tau^1$. Using the $\mathfrak{su}(2)$ commutation relations $\comm{\tau^a}{\tau^b} = 2i\varepsilon^{abc}\tau^c$, one readily verifies that the $2 \times 2$ blocks \eqref{e.Onsager_p_blocks} satisfy the full Onsager algebra \eqref{onsager} with $b=8/a$, i.e.\ with $\alpha = 2ab = 16$, at each value of $p$:
\begin{align}
    \comm{\mathcal{A}_\ell(p)}{\mathcal{A}_m(p)} &= 8i\sin\big((\ell - m)p\big)\,\tau^1 = a\,\mathcal{G}_{\ell-m}(p),\\
    \comm{\mathcal{G}_\ell(p)}{\mathcal{A}_m(p)} &= \frac{8}{a}\Big(\mathcal{A}_{m+\ell}(p) - \mathcal{A}_{m-\ell}(p)\Big), \qquad \comm{\mathcal{G}_\ell(p)}{\mathcal{G}_m(p)} = 0.
\end{align}

Finally, evaluating the Dolan-Grady conserved charges \eqref{charges0} within this momentum-space representation gives
\begin{equation}\label{e.Jm_momentum}
    J_m = \sum_{p>0} \Psi_p^\dagger\,\mathcal{J}_m(p)\,\Psi_p,
\end{equation}
where the trigonometric identities $\cos(mp) = \frac{1}{2}(\cos(mp)+\cos(-mp))$ and $2\cos(mp)\cos(p) = \cos((1+m)p) + \cos((1-m)p)$ simplify the $m$-th charge block $\mathcal{J}_m(p)$ to
\begin{equation}\label{e.Jm_chebyshev}
    \mathcal{J}_m(p) = \cos(m p)\Big(\mathcal{A}_0(p) + \lambda \mathcal{A}_1(p)\Big) = T_m(\cos p)\,\mathcal{J}_0(p),
\end{equation}
with $T_m(x) = \cos(m\arccos x)$ denoting the $m$-th Chebyshev polynomial of the first kind.


\section{Realization in Gravity}\label{s.gravity}

Although the Onsager algebra approach was mainly used for treating lattice systems, the definition of the algebra itself does not require it. In fact, one is free to use a completely different realization, as the apparatus does not specify dimensionality or discreteness. Therefore, we choose a continuous representation of the first two generators as the first order linear differential operators 
\begin{equation}\label{e.gagadefi}
A=\nabla_u\left(\,\cdot\,\right) \qquad\& \qquad B=\nabla_v \left(\,\cdot\,\right).
\end{equation}
Such operators naturally occur as e.g.\ momentum operators for scalar fields in QFT on curved spacetime $M$ with a metric $g$. In this section we discuss this realization in more detail. For simplicity, we set the coupling parameter from the previous section to $\lambda=1$ while the case of
general $\lambda$ is discussed in Appendix~\ref{a.lbd}.

\subsection{The Map}\label{ss.construc}

We want to construct a representation of the Onsager algebra discussed in the previous section, in the case of \textit{semi-classical gravity}, i.e.\ classical gravity with quantum fields living on a well-defined Lorentzian spacetime. To construct such representation, we first establish a map between the endomorphisms of the Hilbert space $\mathcal{H}$ and endomorphisms of vector fields $\Gamma(TM_g)$ on a $d$-dimensional spacetime $M$ with metric $g$:
\begin{equation}\label{e.map1}
    \text{end}(\mathcal{H})\longrightarrow\text{end}(\Gamma(TM_g)),
\end{equation}
focusing on the operators $A,B,\ldots\in\text{end}(\mathcal{H})$ mapped to the covariant derivatives $\nabla_q,\nabla_p,\ldots$, seen as the maps $\nabla_q:\Gamma(TM_g)\to \Gamma(TM_g)$.\footnote{Since $\mathcal{H}$ is a complex vector space, we let the covariant derivatives act on complexified vector fields $\Gamma(TM_g\otimes\mathbb{C})$. This changes none of the equations and results below.}

The map \eqref{e.map1} also suggests a way of viewing the states. As is common in physics, a state in $\mathcal{H}$ generally carries several labels, some discrete (e.g.\ spin or colour indices) and some continuous. The operators $A$ and $B$ need not act on all of them, much like a spacetime derivative acts on the spacetime dependence of a field while leaving its colour index untouched. One may therefore regard the part of a state on which $A$ and $B$ act, i.e.\ $d$ of its components together with their dependence on the spacetime point, as a vector field on $M$, while all remaining labels are kept intact. In this loose sense, elements of $\mathcal{H}$ can be pictured as (families of) vector fields in $\Gamma(TM_g)$. This picture is only meant as a guide -- the constructions below rely solely on the map \eqref{e.map1} between operators.
\begin{figure}[ht]
\centering
\begin{tikzcd}[row sep=3.5em, column sep=4em]
\text{end}(\mathcal{H}) 
    \arrow[r, "A\,\mapsto\,\nabla_u"] 
    \arrow[d, swap, "\ket{\psi}\,=\,A\ket{\phi}"] 
& \text{end}(\Gamma(TM_g)) 
    \arrow[d, "w\,=\,\nabla_u v"]
\\
\mathcal{H} 
    \arrow[r, dashed, "\mqty{\ket{\phi}\,\mapsto\,v\\\ket{\psi}\,\mapsto\,w}"'] 
& \Gamma(TM_g) 
\end{tikzcd}
\caption{Schematic picture of the map \eqref{e.map1}. The top arrow is the map between operators used throughout the paper. The dashed bottom arrow is only heuristic: the part of a state on which $A$ acts is pictured as a vector field on $M$, with the remaining labels of the state left intact.}
\label{fig:integrable_to_tangent}
\end{figure}
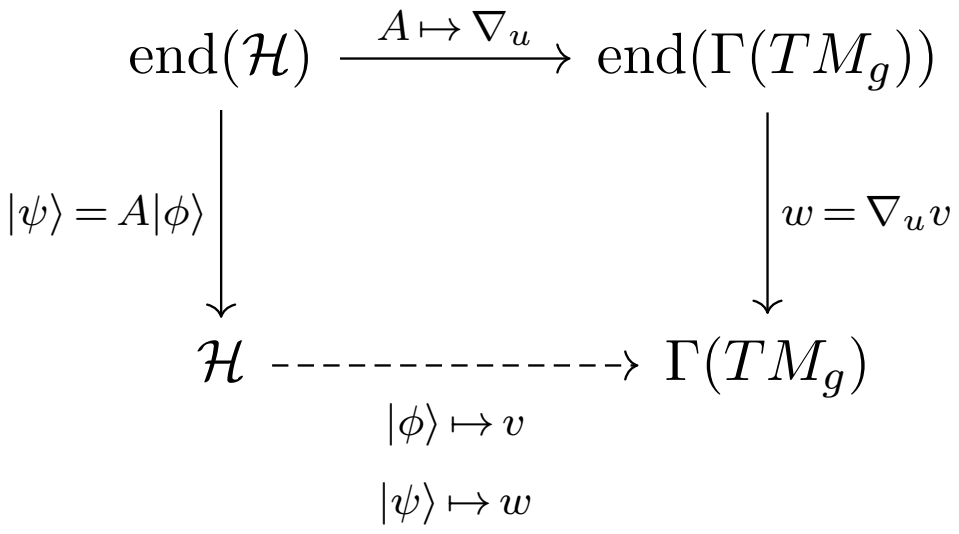

Importantly, the commutator $\comm{A}{B}$ on the lattice side is mapped onto\footnote{If not otherwise stated or apparent, the operators apply to the vector one by one from right to left, e.g.\ $\nabla_u\nabla_v\,q=\nabla_u(\nabla_v\,q)$}
\begin{equation}
    \comm{A}{B}\ket{\xi}=(AB-BA)\ket{\xi}\mapsto(\nabla_u\nabla_v-\nabla_v\nabla_u)\,q=\nabla_u\nabla_v\,q-\nabla_v\nabla_u\,q,
\end{equation}
acting on a vector field $q$ which corresponds to the state $\ket{\xi}$. Note the RHS of the above expression can be expressed via the Riemann curvature tensor as
\begin{equation}\label{e35}
    (\nabla_u\nabla_v-\nabla_v\nabla_u)\,q=R(u,v)\,q+\nabla_{\comm{u}{v}_\mathcal{L}}\,q,
\end{equation}
where $\comm{\cdot}{\cdot}_\mathcal{L}$ is the Lie bracket on $TM_g$ and $R(u,v)$ is Riemann curvature tensor treated as a $(1,1)$ tensor. In coordinates one has $\left(R(u,v)\right)^\mu_\nu=R^\mu_{\nu\alpha\beta}u^\alpha v^\beta$.

Now, to construct a system that would reflect the Onsager structure, we need to find a concrete form of the operators $A=\nabla_u$ and $B=\nabla_v$ that satisfy the Dolan-Grady relations \eqref{e.DG1} and \eqref{e.DG2}. Using the above map, these conditions read
\begin{equation}\label{e.hard}
\begin{split}
    \comm{\nabla_u}{\comm{\nabla_u}{R(u,v}}+&\comm{\nabla_u}{R(u,\comm{u}{v}_\mathcal{L})}+R(u,\comm{u}{\comm{u}{v}_\mathcal{L}}_\mathcal{L})+\nabla_{\comm{u}{\comm{u}{\comm{u}{v}_\mathcal{L}}_\mathcal{L}}_\mathcal{L}}\\
    &\hspace{1cm}=\alpha \left(R(u,v)+\nabla_{\comm{u}{v}_\mathcal{L}}\right),
\end{split}
\end{equation}
and the same equation with $u\leftrightarrow v$. Eq.~\eqref{e.hard} should hold if applied on any vector field $q$. As such, it is a set of differential equations for the triplet $(u,v,g)$ fixing which determines both -- the gravitational background and the infinite Onsager tower of mutually  commuting (differential) operators (charges) via the construction presented in the previous section.

Finding $(u,v,g)$ that satisfy the differential equations \eqref{e.hard} is in general not simple. Requiring vanishing Lie bracket
\begin{equation}\label{e.liebrac}
    \mathcal{L}_uv=\comm{u}{v}_\mathcal{L}=0,
\end{equation}
simplifies the equations significantly.\footnote{Note generically one still finds $\comm{A}{B}=\comm{\nabla_u}{\nabla_v}\neq0$ for a generic curved background.} Note that this \textit{unnecessary} condition is demanded only for the equations to simplify. This reduces the set of equations to
\begin{equation}\label{e.medzi}
    \nabla_u\nabla_uR(u,v)-2\nabla_uR(u,v)\nabla_u+R(u,v)\nabla_u\nabla_u=\alpha R(u,v),
\end{equation}
and the same equation with $u\leftrightarrow v$. Crucially, this still presents a set of equations of order higher than two in the metric $g$. To reduce the problem to the second order, the natural condition is to assume locally symmetric spacetimes, in which case
\begin{equation}\label{e.help}
    0=(\nabla_sR)(q,p)r=\nabla_s(R(q,p)r)-R(\nabla_sq,p)r-R(q,\nabla_sp)r-R(q,p)\nabla_sr\,, 
\end{equation}
where the first term on the RHS is simply $\nabla_sR(q,p)r$ in our notation. Eq.~\eqref{e.help} thus allows us to bring covariant derivatives inside the arguments of the curvature tensor. Using \eqref{e.help} in \eqref{e.medzi}, the equation simplifies to
\begin{equation}\label{e.maxred}
    R(\nabla_u^2u,v)+2R(\nabla_uu,\nabla_uv)+R(u,(\nabla_u^2-\alpha)v)=0,
\end{equation}
and its mirror version with $u\leftrightarrow v$. By $\nabla_u^2(\cdot)$ we mean $\nabla_u(\nabla_u(\cdot))$. Finally, this equation can be rewritten in an elegant form
\begin{equation}\label{e.cat}
    (\nabla_u^2R(u,v))q=\alpha R(u,v)q
\end{equation}
which should be, together with the mirrored equation under $u\leftrightarrow v$, valid for any vector field $q$. This equation can be viewed as a generalized Klein–Gordon equation for the Riemann curvature tensor with the proportionality Dolan-Grady constant to be mass squared $\alpha=m^2$.

Note that if $u$ and $v$ are vector fields whose integral curves are geodesics, the above equation generically reduces to
\begin{equation}
    (\nabla_u^2-\alpha)v=0\qq{and}(\nabla_v^2-\alpha)u=0,
\end{equation}
which can, again, be seen as an intertwined system of generalized Klein–Gordon equations with $\alpha$ representing the mass squared. 

\subsection*{Tackling the Problem}

As said above, the Dolan-Grady relations in gravity are represented as a system of intertwined partial differential equations for the triplet $(u, v, g)$ which in general has $d+d+d(d+1)/2$ variables to be fixed. Even with the simplifications considered, it is not an easy task to solve the equations. So, instead of solving the PDEs for a general triplet, we fix the background metric and solve the equations for the pair of  vectors $(u,v)$. This allows us to examine the apparatus and mechanisms on the gravitational backgrounds we all know and love, such as Minkowski, AdS, dS or a black hole.   

\subsection{Demonstration: \texorpdfstring{$d=2$}{d=2}}\label{ss.2d}

Before discussing concrete solutions and examples that have interesting physical implications, we first consider 2-dimensional spacetimes as an illustrative toy models. This situation is very special. In particular,\footnote{Up to (now unimportant) topological differences.} the condition of local symmetry \eqref{e.help} is equivalent to $M$ being a maximally symmetric spacetime, meaning we have only three possible spacetimes: Minkowski $\mathbb{R}^{1,1}$, dS$_2$ and AdS$_2$. As we will discuss in Section~\ref{ss.mink}, the Minkowski space is trivial in the low dimensional cases, so instead we focus on the case of AdS$_2$\footnote{The discussion for dS$_2$ is \textit{completely analogous} and will therefore be omitted here.}
\begin{equation}\label{e.metricAdS2}
    \dd s^2=-L^2r^2\dd t^2+\frac{L^2}{r^2}\dd r^2,
\end{equation}
where $L$ is the AdS scale.

Another advantage of $d=2$ is that the Dolan-Grady equation \eqref{e.maxred} can be solved by brute force. In particular, we can assume the vector fields $u$ and $v$ as 
\begin{align}
    u&=u^t(t,r)\partial_t+u^r(t,r)\partial_r\Leftrightarrow u=\mqty(u^t(t,r)\\u^r(t,r)),\\
    v&=v^t(t,r)\partial_t+v^r(t,r)\partial_r\Leftrightarrow v=\mqty(v^t(t,r)\\v^r(t,r)).
\end{align}
The simplifying assumption $\comm{u}{v}_\mathcal{L}=0$ reads
\begin{align}
    v^t(t,r)\pdv{u^t(t,r)}{t}+v^r(t,r)\pdv{u^t(t,r)}{r}&=u^t(t,r)\pdv{v^t(t,r)}{t}+u^r(t,r) \pdv{v^t(t,r)}{r},\label{e.bb1}\\
    v^t(t,r)\pdv{u^r(t,r)}{t}+v^r(t,r)\pdv{u^r(t,r)}{r}&=u^t(t,r)\pdv{v^r(t,r)}{t}+u^r(t,r) \pdv{v^r(t,r)}{r}.\label{e.bb2}
\end{align}
Therefore, the set of equations we need to solve is \eqref{e.bb1}, \eqref{e.bb2} and the Dolan-Grady \eqref{e.maxred} (and its mirror $u\leftrightarrow v$) for the fixed  AdS$_2$ metric \eqref{e.metricAdS2}. These together form a system of 6 (not-necessarily independent) partial differential equations. Examples of solution classes include the following:

\paragraph{Example (trivial):} Assuming $u^r(t,r)=v^r(t,r)=0$, we get the following solution
\begin{equation}
    u=a(t,r)\partial_t\qq{and}v=b(r)a(t,r)\partial_t\,,
\end{equation}
for arbitrary functions $a(t,r)$ and $b(r)$. Note however, that these solutions are trivial because of the vanishing commutator $[A,B]=[\nabla_u,\nabla_v]=0$.

\paragraph{Example (trivial):} Similarly, assuming $u^t(t,r)=v^t(t,r)=0$, we get
\begin{equation}
    u=a(t,r)\partial_r\qq{and}v=b(t)a(t,r)\partial_r\,,
\end{equation}
for arbitrary functions $a(t,r)$ and $b(t)$ and again $[A,B]=[\nabla_u,\nabla_v]=0$.

\paragraph{Example (nontrivial):} Assume now $u^t(t,r)=v^r(t,r)=0$. The vanishing Lie bracket conditions \eqref{e.bb1} and \eqref{e.bb2} are now
\begin{equation}
    u^r(t,r)\pdv{v^t(t,r)}{r}=0\qq{and}v^t(t,r)\pdv{u^r(t,r)}{t}=0\,,
\end{equation}
yielding $v^t(t,r)=v^t(t)$ and $u^r(t,r)=u^r(r)$. Assuming nonzero $u^r(t,r)$ and $v^t(t,r)$, the remaining equations from the Dolan-Grady conditions lead to two independent equations
\begin{align}
    v^t(t)\dv[2]{v^t(t)}{t}+\left(\dv{v^t(t)}{t}\right)^2&=\alpha\\
    u^r(r)\dv[2]{u^r(r)}{r}+\left(\dv{u^r(r)}{r}\right)^2&=\alpha\,,
\end{align}
with a solution
\begin{equation}\label{e.solinka}
    u=\pm\sqrt{\alpha(r+a)^2+b}\,\partial_r\qq{and}v=\pm\sqrt{\alpha(t+f)^2+h}\,\partial_t,
\end{equation}
where\footnote{The square roots are real on the region considered.} $a,b,f,h\in\mathbb{R}$  and one can choose any combination of overall signs for both $u$ and $v$. This constitutes a non-trivial example with $[\nabla_u,\nabla_v]\neq0$.

\paragraph{Example (nontrivial):} Assuming $u^r(t,r)=v^t(t,r)=0$, one finds a non-trivial solution identical to \eqref{e.solinka}, with $u\leftrightarrow v$.\\

In summary, one can find various solutions for $u$, $v$, ($A$ and $B$) that, by construction, yield nontrivial infinite tower of mutually commuting operators \eqref{charges0}. The concrete expressions for higher charges are quite long and will not be presented here explicitly.

\subsection{Symmetries and Collapse}\label{ss.sym}

The $d=2$ demonstration above shows how to get the tower of mutually commuting operators for a given metric $g$. For lattice systems the operators $J_m$ were automatically associated with conserved quantities as they all commute with $J_0$ which is the lattice Hamiltonian by construction. On the gravity side, this is more subtle. A generic spacetime does \textit{not} have a time-translation symmetry, hence no conservation of energy and the notion of ``Hamiltonian'' has no special place. In such cases the role of the lattice Hamiltonian can, in principle, be played by any of the isometry generators. There is a priori no reason why \textit{any} symmetry generator should be a solution to the Dolan-Grady equations \eqref{e.hard}, but as we will see, in many canonical examples this is indeed the case. Requiring $J_0$ to be associated with a symmetry generator in many cases automatically yields the higher charges to be associated with symmetry generators as well. This is a nice and nontrivial aspect of the Onsager representation in gravity.

For the symmetry structure of our semi-classical gravity (QFT on a curved background) we assume a certain generalization of the Coleman-Mandula theorem \cite{Coleman:1967ad}. In particular, we assume that the continuous symmetries are exhausted by background isometries and locally covariant internal symmetries.\footnote{For example, we are ignoring the situations where additional independent conserved quantities can appear due to hidden symmetries, such as for the Kerr spacetime \cite{Carter:1968rr,Carter:1977pq}.} These two actions commute \cite{Fewster:2012yc}, so their Lie algebras form a direct sum
\begin{equation}
    \mathfrak{g}=\mathfrak{iso}(M,g)\oplus\mathfrak{g}_{\rm int},
\end{equation}
where $\mathfrak{g}_{\rm int}$ is the algebra of internal symmetries\footnote{Internal symmetries in QFTs can be infinite dimensional which yields the standard notion of quantum integrable theories. Here, however, we are \textit{not} interested in this part of the symmetry group.} and $\mathfrak{iso}(M,g)$ is the algebra of isometries of the Lorentzian manifold $M$ with metric $g$. 

By construction, the operators $A$ and $B$ are first order spacetime derivatives, so, if $J_0$ corresponds to any symmetry generator in the QFT, it has to be a generator of $\mathfrak{iso}(M,g)$. For example, in Minkowski spacetime $\mathfrak{iso}(M,g)$ is the Poincaré algebra, and the relevant operators are the translation generators (momentum operator and Hamiltonian), rotation generators (angular momentum operator) and Lorentz boosts. Generally, in the position space representation of a QFT on $(M,g)$, the (single-particle) Hilbert space operator $K$ generating an isometry takes the form of a Lie derivative
\begin{equation}\label{e.kiliLIE}
    K\propto\mathcal{L}_{k},
\end{equation}
where $k$ is a Killing vector field of the spacetime. 

First, consider a case where the QFT in consideration describes only scalar fields. In such case \eqref{e.kiliLIE} is equivalent to
\begin{equation}
    K\propto\nabla_k,
\end{equation}
If we want to associate the tower of charges $J_m$ (or at least $J_0$) with the conserved quantities on the gravity side, we must solve for the triplet $(u,v,g)$ and only keep a class of solutions where $J_0=\nabla_{u+v}$ is an operator associated with an isometry. In other words, $w=u+v$ must be a Killing vector field of the Lorentzian manifold $(M,g)$. If this is not the case, the  tower $J_m$ \textit{still} yields an infinite tower of mutually commuting operators, but these might not be associated to the conserved quantities on the gravity side. For example, the concrete solutions to $w\equiv u+v$ in the case of AdS$_2$ discussed above are \textit{not} Killing vector fields, hence, despite the existence of the infinite tower of mutually commuting operators, they do not correspond to the conserved quantities of the QFT on AdS$_2$ in the standard sense. In the next section we will study concrete examples where one can construct the tower with $J_0$ being a symmetry generator for the QFT in the standard sense. In addition, in some cases such as the AdS$_3$ or dS$_3$, not only one finds Killing solutions to Dolan-Grady equations, but also $A$ and $B$ themselves can be associated with isometries. As an immediate consequence, all higher charges will also be related to \textit{some} Killing vector fields by construction.

If we work with theories including vector, tensor or spinor degrees of freedom, one generally needs to associate $J_0$ with the Lie derivative \eqref{e.kiliLIE} along a Killing vector field.\footnote{For the notion of Lie derivative in the context of spinors see e.g.~\cite{Kosmann:1971ugf,Dalak:2026zbz}.} Although this is not directly covered by the assumed setup \eqref{e.gagadefi}, we will show in Section~\ref{s.disc} that by a simple reshuffling of the Onsager tower $(J_0,J_1,\ldots)$ into $(I_0,I_1,\ldots)$, one can convert the covariant derivative setup into the Lie derivative one (along the same Killing vector fields).\footnote{At this point a reader may ask why we have not constructed the representation of the Onsager algebra in terms of Lie derivatives to begin with. The answer is that, despite a few obvious simplifications this may have brought, one would loose the easy interpretation of Dolan-Grady conditions in terms of the Riemann curvature tensor \eqref{e.cat}.} We therefore choose to study operators written via covariant derivative and \textit{at the end} map the tower $(J_0,J_1,\ldots)\to(I_0,I_1,\ldots)$, to obtain the other formulation, if needed. For this reason, we choose only to discuss the covariant derivative realization of the Onsager algebra in the main body of the paper.

Finally, note that since the group of isometries of a QFT on finite-dimensional spacetime is finite, only a subset of the Onsager charges $J_m$ may yield independent conserved quantities on the gravity side.\footnote{Alternatively, a quick mathematical explanation is the fact that both $A$ and $B$ are first order differential operators by definition and the construction of $J_m$ consist of using commutators only. Since algebra of operators of the form $\mathcal{D} = \nabla_q + Q$ is closed under commutators, all $J_m$ must be the first (or less) order differential operators. Since on any finite-dimensional manifold the algebra of first order differential operators is finite over $C^\infty$, only a finite number of $J_m$ can be linearly independent over $C^\infty$.} This is not a paradox: the operators on the lattice side may form an infinite integrable tower, since on the lattice side this is associated with the \textit{internal} symmetry group of the system which can be infinite, while at the same time lead to functionally dependent space-time operators on the gravity side. We will demonstrate this explicitly in the examples below and discuss the degeneration/collapse in each case separately. In Section~\ref{s.resolution} we will show this is consistent with the behaviour of the lattice systems, and one can, in fact, precisely reproduce such collapse on the level of spin-chain systems as well.


\section{Examples}\label{s.exmpls}

\subsection{Minkowski Spacetime}\label{ss.mink}

In this subsection we construct the solutions to the equation \eqref{e.cat} for Minkowski spacetime. Despite the vanishing Riemann tensor, it will be useful to examine this case in detail. We will focus on solutions in which the operators $A$ and $B$ isometry generators themselves. As a consequence, for suitable pairs $(u,v)$, one can start with a symmetry generator $J_0$ and find that the higher order operators $J_m$ for $m=1,\ldots,N$ correspond to \textit{new}, independent symmetry generators of the Poincaré group. Furthermore, we demonstrate the degeneration of the charge tower at sufficiently high $N$.

\subsection*{Constructing the Tower $J_m$}

For the Minkowski spacetime $\mathbb{R}^{1,d-1}$ the covariant derivatives act as
\begin{equation}
    \nabla_q\,p=(\nabla_q\,p)^\mu\partial_\mu=q^\nu(\nabla_\nu p^\mu)\partial_\mu\equiv q(p),
\end{equation}
where the last equality is the standard identification of the action of vector fields as differential operators. Requiring nontrivial solutions $[A,B]\neq0$ one finds that the Lie bracket of the vector fields $u,v$ also cannot vanish i.e.
\begin{equation}
    \comm{\nabla_u}{\nabla_v}\neq0\Longleftrightarrow[u,v]_{\mathcal{L}}\neq0\,.
\end{equation}

So, in the flat space example we simply drop out the (anyway self-imposed) simplifying condition \eqref{e.liebrac}. 

Furthermore, since for Minkowski spacetime $R(q,p)=0$ for any vector fields $q$ and $p$, the commutator of $A$ and $B$ simply takes the form
\begin{equation}\label{e.identifications}
    \comm{A}{B}=\comm{\nabla_u}{\nabla_v}=R(u,v)+\nabla_{[u,v]_{\mathcal{L}}}=\nabla_{[u,v]_{\mathcal{L}}}
\end{equation}
and the Dolan-Grady relation \eqref{e.hard} reads
\begin{equation}
    \nabla_{\comm{u}{\comm{u}{\comm{u}{v}_{\mathcal{L}}}_{\mathcal{L}}}_{\mathcal{L}}-\alpha\comm{u}{v}_{\mathcal{L}}}q=0\qquad\forall q\in \Gamma(TM_g),
\end{equation}
which is generically true only if
\begin{equation}\label{e.lastovicka}
    \comm{u}{\comm{u}{\comm{u}{v}_{\mathcal{L}}}_{\mathcal{L}}}_{\mathcal{L}}=\alpha\comm{u}{v}_{\mathcal{L}}\,,
\end{equation}
and analogously for $u\leftrightarrow v$. 

Note relation \eqref{e.lastovicka} is precisely consistent with the identification of covariant derivatives $\nabla_q$ with the corresponding directional derivative $q(\cdot)$ via eq.~\eqref{e.identifications}.

First, to get some intuition about the structure of the solutions of \eqref{e.lastovicka}, we choose to work in adapted coordinates $x^\mu=(t,x^i)$ for $i=1,\dots,d-1$ such that the field $u=\partial_t$, which is always possible for any open region where $u\neq0$. Therefore $\comm{u}{v}_{\mathcal{L}}=(\partial_tv^\nu)\partial_\nu$ and the \eqref{e.lastovicka} takes the form of a system of $d$-decoupled differential equations
\begin{equation}
    \partial_t^3v^\mu(t,x^i)=\alpha\partial_t v^\mu(t,x^i).
\end{equation}
Integrating both sides yields harmonic oscillators with a shift term. For real $\alpha\neq0$ there are two classes of solutions:
\begin{align}
    &\alpha=\omega^2>0:\qquad &v(t,x^i)=v_0(x^i)+v_+(x^i)e^{\omega t}+v_-(x^i)e^{-\omega t},\hspace{1.1cm}\label{e.solM1}\\
    &\alpha=-\omega^2<0:\qquad &v(t,x^i)=v_0(x^i)+v_1(x^i)\cos(\omega t)+v_2(x^i)\sin(\omega t).\label{e.solM2}
\end{align}
The mirrored equation with $u\leftrightarrow v$ provides additional constraints on the coefficient functions of \eqref{e.solM1} and \eqref{e.solM2}. 

Note that in order for the Onsager tower to be associated with conserved spacetime quantities, we need  $w=u+v$ to be a Killing vector. In flat space this does \textit{not} generically force $u$ and $v$ to be Killing vectors as well. The equation \eqref{e.lastovicka} is preserved by every diffeomorphism preserving $w$, which generically maps a Killing pair to a non-Killing one with the same $w$.\footnote{For instance, $u=M_{12}+h(t)\partial_t$, $v=M_{23}-h(t)\partial_t$ with non-constant $h$ satisfy \eqref{e.lastovicka} with $\alpha=-1$ and have the Killing sum $w=M_{12}+M_{23}$.} For simplicity, however, we restrict to the natural class where $u$ and $v$ are Killing vectors themselves. Looking at the structure of solutions \eqref{e.solM1} and \eqref{e.solM2}, one might guess that $u,v$ are related to rotations and boosts. Indeed, simple $d=4$ examples are provided by two orthogonal Lorentz boosts
\begin{equation}\label{e.leo1}
\begin{split}
    &\hspace{0.54cm}u=M_{01}\qq{and}v=M_{02}\qq{thus}\comm{u}{v}_{\mathcal{L}}=M_{12}\\
    &\comm{u}{\comm{u}{v}_{\mathcal{L}}}_{\mathcal{L}}=v\qq{and}\comm{v}{\comm{v}{u}_{\mathcal{L}}}_{\mathcal{L}}=u\qq{hence}\alpha=1,
\end{split}
\end{equation}
or by two orthogonal spatial rotations, e.g.
\begin{equation}\label{e.leo2}
\begin{split}
    &\hspace{0.95cm}u=M_{12}\qq{and}v=M_{23}\qq{thus}\comm{u}{v}_{\mathcal{L}}=M_{13}\\
    &\comm{u}{\comm{u}{v}_{\mathcal{L}}}_{\mathcal{L}}=-v\qq{and}\comm{v}{\comm{v}{u}_{\mathcal{L}}}_{\mathcal{L}}=-u\qq{hence}\alpha=-1,
\end{split}
\end{equation}
where we use the generators $M_{\mu\nu}=x_\mu\partial_\nu-x_\nu\partial_\mu$ and $P_\mu=\partial_\mu$ of the Poincaré algebra, with $x_\mu=\eta_{\mu\nu}x^\nu$ in mostly-plus signature (the values $\alpha=\pm1$ do \textit{not} depend on this choice).

\subsection*{Higher Charges and the Tower Degeneration}

Importantly, in both of the above examples \eqref{e.leo1} and \eqref{e.leo2}, the corresponding solutions form a degenerate pair (see Sec.~\ref{degen}) meaning all higher charges are multiples of $J_0$. In particular $J_1=0$ and $J_2=-J_0$. The question now is whether one can choose such Dolan-Grady solutions where this issue is (at least partially) avoided. The answer is yes in sufficiently high dimensions.

\paragraph{General structure:} Suppose $u,v$ solve the flat space Dolan-Grady relation \eqref{e.lastovicka}. For any boost $u$ (Killing vector related to $M_{01}$) the map $\text{ad}_u\equiv\comm{u}{\,\cdot\,}_{\mathcal{L}}$ has eigenvalues $0,\pm1$ on $\mathfrak{iso}(1,d-1)$, so that $\text{ad}_u^3=\text{ad}_u$. For every rotation (related to $M_{12}$) the eigenvalues are $0,\pm i$ and $\text{ad}_u^3=-\text{ad}_u$. Consequently, any two boosts satisfy the Dolan-Grady relations with $\alpha=1$, and any two rotations with $\alpha=-1$.

Moreover, since $\comm{\nabla_u}{\nabla_v}=\nabla_{\comm{u}{v}_{\mathcal{L}}}$ by \eqref{e.identifications}, every element of the Onsager algebra generated by $A=\nabla_u$ and $B=\nabla_v$ is a covariant derivative $\nabla_k$ along a Killing vector $k$ in the Lie subalgebra
\begin{equation}
    \mathfrak{g}\subset\mathfrak{iso}(1,d-1)
\end{equation}
generated by $u$ and $v$. Due to vanishing Christoffel symbols, all charges $J_m$ are strictly of the form
\begin{equation}
    J_m=\nabla_{w_m}\qq{with} w_0=w,
\end{equation}
and since $u$, $v$ and $w$ are Killing vectors, so must be all $w_m$. Finally, the vectors $w_m$ mutually commute, because the charges do. In particular, all $w_m$ must lie in the centralizer of $w$, whose dimension is precisely $\text{rank}(\mathfrak{g})$. Since independent $w_m$ are in one-to-one correspondence with the independent charges, we conclude that the number of independent charges is bounded by the rank of $\mathfrak{g}$.

Every finite dimensional Onsager algebra generated by a Dolan-Grady pair is isomorphic to a direct sum of copies of $\mathfrak{sl}_2(\mathbb{C})$ \cite{10.1063/1.529036,date2000algebraic}. Suppose first that $u$ and $v$ generate a single copy, as do two boosts or two rotations acting on a common 3-dimensional subspace. Since $\nabla_\mu u_\nu$ and $\nabla_\mu v_\nu$ are constant two-forms of equal norm, we can define the angle between the planes of the two boosts or rotations $\theta$ as
\begin{equation}\label{e.angle}
    \Xi\equiv\cos\theta=\frac{\nabla_\mu u_\nu\,\nabla^\mu v^\nu}{\nabla_\mu u_\nu\,\nabla^\mu u^\nu}\,.
\end{equation}
 The higher generators $A_m$ of the Onsager algebra are then obtained from $u$ by a rotation by the angle $m\theta$ within the plane spanned by $u$ and $v$ and the charges \eqref{charges0} reduce to
\begin{equation}
    J_m=T_m(\Xi)\,J_0,
\end{equation}
where $T_m$ is the $m$-th Chebyshev polynomial of the first kind defined by $T_m(\cos\theta)\equiv\cos(m\theta)$. Such a pair is therefore degenerate. If $\mathfrak{g}$ contains several copies of $\mathfrak{sl}_2(\mathbb{C})$ one can obtain more independent charge. To achieve this in practice, one must either assume two rotations that act in isolated subspaces (analogous choice is impossible for boosts as these always share time axis) or to assume either $u$ or $v$ to be a mixture of rotations, boosts and translations. We demonstrate this on the below examples.

\paragraph{Boosts:} Assume any two boosts
\begin{equation}\label{uvdeg}
    u=M_{0\vec{n}_1}\qq{and}v=M_{0\vec{n}_2},\qquad M_{0\vec{n}}\equiv n^iM_{0i}.
\end{equation}
The unit vectors $\vec{n}_{1,2}$ act only on the 3-dimensional Minkowski subspace spanned by the time axis, $\vec{n}_1$ and $\vec{n}_2$. This generates $\mathfrak{g}=\mathfrak{so}(1,2)\cong\mathfrak{sl}_2(\mathbb{R})$, i.e.\ every such pair leads to linearly dependent operators $J_m=T_m(\vec{n}_1\cdot\vec{n}_2)\,J_0$.

\paragraph{Rotations:} In general, rotations generate a subalgebra of $\mathfrak{so}(d-1)$. For $d\le4$ this is at most $\mathfrak{so}(3)$, of rank one, and every such pair is degenerate, with $\Xi$ as in \eqref{e.angle}.\footnote{In such case $\Xi$ is the cosine of the angle between the two rotation axes.} Going to higher dimensions the rank of $\mathfrak{g}$ rises. For $d\ge5$ the rotations can act on $\mathbb{R}^4$ and the algebra
\begin{equation}
    \mathfrak{so}(4)\cong\mathfrak{so}(3)_L\oplus\mathfrak{so}(3)_R
\end{equation}
has rank two. Let $u$ and $v$ be rotations in two planes of $\mathbb{R}^4$ with principal angles $\varphi_1$ and $\varphi_2$. The values of $\Xi$ in the two copies of $\mathfrak{so}(3)$ are then $\Xi_{L,R}=\cos(\varphi_1\mp\varphi_2)$, and
\begin{equation}
    J_m=T_m(\Xi_L)\,(J_0)_L+T_m(\Xi_R)\,(J_0)_R,
\end{equation}
where $(J_0)_{L,R}$ are the components of $J_0$ in the two factors. For $\Xi_L\neq \Xi_R$, the charges $J_0$ and $J_1$ are independent, and all higher charges are linear combinations of these two. The two charges coincide only if $\varphi_1$ or $\varphi_2$ vanishes, i.e.\ if the two planes share a line. Both rotations then act on a common $\mathbb{R}^3$, and we are back to the degenerate case of $\mathfrak{so}(3)$. More generally, every abelian subalgebra of $\mathfrak{so}(d-1)$ has dimension less or equal its rank $\lfloor(d-1)/2\rfloor$, so using two rotations yields at most $\lfloor(d-1)/2\rfloor$ independent charges. Reversing the logic, if we want to secure $k>1$ independent charges purely from rotations, we must be in $d\ge2k+1$.

\paragraph{Mixing:} To obtain even more independent Onsager charges we need to combine boosts, rotations and translations. 

\begin{itemize}
    \item \textit{Boosts and Rotations:} Consider\footnote{In this case the vector $v$ can be rewritten as $v=e^{\eta M_{03}}M_{02}\,e^{-\eta M_{03}}$, i.e.\ as a boost that was transformed by a finite action of another boost. Therefore using $\text{Ad}_{e^X}=e^{\text{ad}_X}$,  such $(u,v)$ automatically satisfy Dolan-Grady relations.}
    \begin{equation}
        u=M_{01},\qquad v=\cosh\eta\,M_{02}+\sinh\eta\,M_{32},\qquad\eta\neq0,
    \end{equation}
    which generate the algebra $\mathfrak{g}=\mathfrak{so}(1,3)$. Its real rank is one, but its complexification $\mathfrak{sl}_2(\mathbb{C})\oplus\mathfrak{sl}_2(\mathbb{C})$, has rank two. In the two copies $\Xi$ takes the complex conjugate values $\pm i\sinh\eta$, and correspondingly $J_1=\pm\sinh\eta\,{\star}J_0$, where $\star$ denotes the Hodge dual of a Lorentz generator (e.g.\ ${\star}M_{01}\propto M_{23}$). This generator commutes with $J_0$ but is linearly independent of it.
    \item \textit{Boosts and Translations:} As a second  example, \eqref{e.lastovicka} is satisfied if we combine boost with a translation:
    \begin{equation}\label{e.pusinka}
        u=M_{01},\qquad v=M_{02}+\tau P_2,\qquad \tau\neq0.    
    \end{equation}
    These generate $\mathfrak{g}=\mathfrak{iso}(1,2)$ even in $d=3$. This algebra has also  rank two, and the tower produces the translation $J_1=\tau\,(P_2-P_1)$ as a second independent charge.
    \item \textit{Rotations and Translations:} Shift $u\to u+z_1$ and $v\to v+z_2$, where the Killing vectors $z_{1,2}$ commute with $u$, $v$ and with each other. Such ``central terms'' $z_{1,2}$ automatically drop out of all commutators but they still enter the charges: $J_m\to J_m+\nabla_{z_1+z_2}$. Each independent pair of central terms can therefore contributes one additional independent charge. For example
    \begin{equation}
        u=M_{12}+c_1P_0,\qquad v=M_{23}+c_2P_0,\qquad c_1+c_2\neq0
    \end{equation}
    in $d=4$ give independent $J_1=(c_1+c_2)P_0$. \item \textit{Boosts, Rotations and Translations:} Consider a combination of the $\mathfrak{iso}(1,2)$ boost case \eqref{e.pusinka} above with additional central terms $P_3$. This yields three independent charges already in $d=4$.
\end{itemize}

Summary is that, depending on the spacetime dimension and the concrete choice of $u$ and $v$, one can build a tower with $\{J_m,\,m=0,1,\ldots,k-1\}$ independent operators, each corresponding to a symmetry generator. This means that a tower sprouting from such isometry generator $J_0$ yields $k-1$ other linearly independent generators, hence other independent Killing vectors. Note that this is only possible thanks to the underlying Onsager construction which builds the commuting tower just from $A$, $B$, their combinations and commutators, allowing it to probe various parts of the isometry subalgebra.

Finally, as is clear from the construction, for any $d<
\infty$ there exist only a finite number of operators $J_m$ that are linearly independent. The mechanism of the ``tower degeneration'' in the Minkowski spacetime is reminiscent of the algebra closure in the finite dimensional lattice systems, as discussed in Section \ref{ss.metho}.

\subsection{\texorpdfstring{AdS$_3$}{AdS3}}\label{ss.AdS3}

Studying AdS$_3$ is physically well motivated by the vast studies of AdS/CFT~\cite{Maldacena:1997re, Gubser:1998bc, Witten:1998qj}. In this case we utilize various properties of AdS$_3$ to solve the Dolan-Grady conditions and derive the solutions geometrically, as opposed to the brute force approach used in the previous example.

\subsection*{Killing Vectors as Solutions}\label{ss.kvss} 

The Riemann tensor for AdS$_3$ can be written as \footnote{In the sense that $(q\wedge p)s=(p\cdot s)q-(q\cdot s)p$, where the dot represents the inner product with respect to $g$.}
\begin{equation}
    R(q,p)= -\frac{1}{L^2}q\wedge p\,,
\end{equation}
where $L$ is the AdS scale. The Dolan-Grady condition \eqref{e.cat} is then
\begin{equation}\label{e.kari}
    (\nabla_u\nabla_u(u\wedge v))=\alpha\,u\wedge v\,,
\end{equation}
and its mirror under $u\leftrightarrow v$.

In order for the operator $J_0=\nabla_u+\nabla_v=\nabla_{u+v}$ to correspond to a conserved spacetime quantity, $w\equiv u+v$ has to be a Killing vector of AdS$_3$, i.e.\ the Lie derivative $\mathcal{L}_wg$ must vanish. From $[u,v]_{\mathcal{L}}=0$ follows that $[u,w]_{\mathcal{L}}=0$ and due to the skew-symmetry of $R$, we have $R(u,v)=R(u,w-u)=R(u,w)\propto u\wedge w$. Then~\eqref{e.kari} is equivalent to
\begin{equation}\label{e.centrum}
    (\nabla_u\nabla_u(u\wedge w))=\alpha\,u\wedge w\,.
\end{equation}
Expanding the LHS of ~\eqref{e.centrum} we get
\begin{equation}\label{e.banba}
    (\nabla_u\nabla_u(u\wedge w))=(\nabla_u\nabla_uu)\wedge w+2(\nabla_uu)\wedge(\nabla_uw)+u\wedge(\nabla_u\nabla_uw).
\end{equation}
We restrict ourselves to the class of solutions in which the integral curves of $u$ geodesics, $\nabla_uu=0$. For such $u$ the Killing identity \cite{Wald:1984rg} gives
\begin{equation}\label{e.zabka}
    \nabla_u\nabla_uw=R(u,w)u=-\frac{1}{L^2}\left((w\cdot u)u-(u \cdot u)w\right)
\end{equation}
(for general $u$ the right-hand side contains the additional term $\nabla_{\nabla_uu}w$), so that $u\wedge\nabla_u\nabla_uw=\frac{u^2}{L^2}(u\wedge w)$ and \eqref{e.centrum} reduces to $\big(\frac{u^2}{L^2}-\alpha\big)(u\wedge w)=0$, i.e.
\begin{equation}\label{e.3sol1}
    \nabla_uu=0\qq{and}u^2=\alpha L^2 .
\end{equation}
The same restriction for the mirrored equation gives
\begin{equation}\label{e.3sol2}
    \nabla_vv=0\qq{and}v^2=\alpha L^2 .
\end{equation}
In other words, within this class of solutions, the requirement that $w$ is a Killing vector forces $u$ and $v$ to be Killing vectors as well. 

Let us now construct such $u$ and $v$ explicitly. We use the fact that AdS$_3$ is locally isometric to $SL(2,\mathbb{R})$, hence the full isometry group of AdS$_3$ factorizes into left-moving and right-moving sectors
\begin{equation}
    \text{Iso}(\text{AdS}_3)\cong SL(2,\mathbb{R})_L\times SL(2,\mathbb{R})_R.
\end{equation}
Therefore, decomposing $w=w_L+w_R$ into its components in the left- and right-moving $\mathfrak{sl}(2,\mathbb{R})$ factors of the isometry algebra, one finds, up to exchanging $u$ and $v$, that $u=w_L$ and $v=w_R$ with $w_L^2=w_R^2=\alpha L^2$, see Appendix~\ref{a.killing} for more details. Thus to construct a concrete $J_0$ we simply follow the construction:
\begin{enumerate}
    \item Choose $u$ to be \textit{any} left-invariant vector field with norm $u^2=\alpha L^2$
    \item Choose $v$ to be \textit{any} right-invariant vector field with norm $v^2=\alpha L^2$
\end{enumerate}
This automatically ensures that $u$, $v$ and thus also $w$ are Killing vector fields and $[u,v]_{\mathcal{L}}=0$. Note also that the requirement $[A,B]=[\nabla_u,\nabla_v]\neq0$ is automatically satisfied for any above choice of $u$ and $v$ since 
\begin{equation}
    \comm{\nabla_u}{\nabla_v}(q)=R(u,v)(q)=-\frac{1}{L^2}\left((v\cdot q)u-(u\cdot q)v\right)
\end{equation}
does not vanish in general as left- and right-invariant vector fields are always linearly independent and thus $u\wedge v\neq 0$.

Assuming Poincaré coordinate patch with lightcone coordinates $x^{\pm}\equiv t\pm x$, the AdS$_3$ metric reads
\begin{equation}\label{e.pmmetrikka}
    \dd s^2=\frac{L^2}{z^2}(-\dd x^+\dd x^-+\dd z^2)\,.
\end{equation}
In this case the left-invariant sector depends only on $x^+$ and $z$, while the right-invariant sector depends on $x^-$ and $z$. The left-moving generators are
\begin{align}
    \zeta_{-1}&=\partial_+,\\
    \zeta_0&=x^+\partial_++\frac12z\partial_z,\\
    \zeta_1&=(x^+)^2\partial_++x^+z\partial_z+z^2\partial_-,
\end{align}
and the right-moving generators are
\begin{align}
    \xi_{-1}&=\partial_-,\\
    \xi_0&=x^-\partial_-+\frac12z\partial_z,\\
    \xi_1&=(x^-)^2\partial_-+x^-z\partial_z+z^2\partial_+.   
\end{align}
Hence, $u$ and $v$ are given as the linear combinations (with fixed norms)
\begin{align}
    u&=a\zeta_{-1}+b\zeta_0+c\zeta_1\qq{where}\frac{b^2}{4}-ac=\alpha,\\
    v&=f\xi_{-1}+g\xi_0+h\xi_1\qq{where}\frac{g^2}{4}-fh=\alpha.
\end{align}

\paragraph{Example (trivial):} As the first example, consider the trivial situation where $\alpha=0$ for which $u$, $v$ and $w$ are null spacetime fields. Assume
\begin{equation}
    u=\zeta_{-1}\qq{and}v=\xi_{-1},
\end{equation}
in which case
\begin{equation}
    J_0=\nabla_w\qq{where}w=u+v=\partial_t,
\end{equation}
i.e.\ we obtain the standard time-translation operator. However, because $\alpha=0$, this example is not relevant for the Onsager construction.

\paragraph{Example (nontrivial):} As another example, assume 
\begin{align}
    u&=2\zeta_0=(t+x)(\partial_t+\partial_x)+z\partial_z,\label{e.rania}\\
    v&=2\xi_0=(t-x)(\partial_t-\partial_x)+z\partial_z,
\end{align}
in which case $\alpha=1$ and
\begin{equation}\label{e.goodexample}
    J_0=\nabla_{w}\qq{where}w=u+v=2(t\partial_t+x\partial_x+z\partial_z),
\end{equation}
which is the standard dilatation generator of AdS$_3$. Via AdS/CFT this corresponds to the Hamiltonian of the dual CFT$_2$ in radial quantization.

\subsection*{Higher Charges and the Collapse}\label{ss.J1s}

In AdS$_3$ there is only 6 independent Killing vectors. Below we describe an ``algebraic collapse'' that results in action of all charges $J_m$ with $m\geq1$ to collapse to $J_0$ plus an algebraic term related to the curvature.

This can be demonstrated on \eqref{e.goodexample} for which the next operator $J_1$ is
\begin{equation}
     J_1=\nabla_u+\nabla_v-\frac1\alpha\comm{\nabla_u-\nabla_v}{R(u,v)}=\nabla_u+\nabla_v-\frac1\alpha\comm{\nabla_u-\nabla_v}{\nabla_u\nabla_v-\nabla_v\nabla_u},
\end{equation}
Using the symmetric space condition \eqref{e.help} and the Leibniz rule
\begin{align}
    \comm{\nabla_{\zeta_0}}{R(\zeta_0,\xi_0)}&=R(\nabla_{\zeta_0}\zeta_0,\xi_0)+R(\zeta_0,\nabla_{\zeta_0}\xi_0)\,,\\
    \comm{\nabla_{\xi_0}}{R(\zeta_0,\xi_0)}&=R(\nabla_{\xi_0}\zeta_0,\xi_0)+R(\zeta_0,\nabla_{\xi_0}\xi_0)\,.
\end{align}
Using $\nabla_{\zeta_0}\zeta_0=0$, $\nabla_{\xi_0}\xi_0=0$ and $\comm{\zeta_0}{\xi_0}=0$, we get  $\nabla_{\zeta_0}\xi_0=\nabla_{\xi_0}\zeta_0$ and thus overall
\begin{equation}
    J_1=J_0-8R(\zeta_0+\xi_0,\nabla_{\zeta_0}\xi_0).
\end{equation}
Here we see that $J_1$ is a first-order differential operator whose principal vector field is identical to $J_0$, while the cubic term collapsed into a purely algebraic tensor (an endomorphism that does not differentiate the vector it acts on). Due to the presence of the algebraic affine term, this is not an example of a degenerate pair, but an \textit{algebraic collapse} of the charge tower, where the  operator $J_1$ is linearly independent of $J_0$. In fact, all higher charges collapse in the same fashion and thus contain no new isometry, while having different affine terms. To demonstrate this, one can compute the next charge $J_2$. Because $(\zeta_0\cdot q)=(\xi_0\cdot q) = 0$ for $q\equiv\nabla_{\zeta_0}\xi_0=\nabla_{\xi_0}\zeta_0$, one finds $R(\zeta_0, \xi_0)q = 0$ and the double commutator closes onto the similar tensor structure as for the charge $J_1$, i.e.\
\begin{equation}
    J_2=J_0+16\left(\frac{4(\zeta_0\cdot\xi_0)}{L^2} - 1\right) R(\zeta_0+\xi_0,\nabla_{\zeta_0}\xi_0).
\end{equation}
Every higher Onsager charge $J_m$ is of the analogous form: differential operator $J_0$ plus an endomorphism $R(\zeta_0+\xi_0,\nabla_{\zeta_0}\xi_0)$ with polynomial prefactor depending on $(\zeta_0\cdot\xi_0)/L^2$. Explicitly, since $8R(\zeta_0+\xi_0,\nabla_{\zeta_0}\xi_0)=R(w,\nabla_uv)=(1+\chi)(\nabla w)$ with
\begin{equation}
\chi=u\cdot v/L^2=4(\zeta_0\cdot\xi_0)/L^2,
\end{equation}
all charges take the form 
\begin{equation}
J_m=J_0+\big(T_m(-\chi)-1\big)(\nabla w),
\end{equation}
with $T_m$ being Chebyshev polynomials of \eqref{e.Jm_chebyshev} and the dressing polynomial prefactor of $(\nabla w)$ is of degree $m$.

This is how the Onsager tower \textit{collapses}. Killing vectors can be seen as individual solutions to the Dolan-Grady constructions, but for each fixed choice of $u$ and $v$, the tower yields just one independent isometry generator -- the one associated with $J_0$. We expect the same algebraic collapse  happening generally for \textit{any} concrete solution of the AdS$_3$. When we relax the condition $[u,v]_{\mathcal{L}}=0$ (as in the Minkowski space), the tower may collapse at higher (but still finite) orders.

\subsection{\texorpdfstring{dS$_3$}{dS3}}\label{ss.dS3}

In this case one  follows the exact same approach as in the previous example, with a few minor adjustments. For dS$_3$ with radius $L$, the constant sectional curvature is positive ($+1/L^2$). Consequently, the Riemann curvature endomorphism flips sign relative to $\text{AdS}_3$
\begin{equation}
    R(q,p)r=\frac{1}{L^2}(q\wedge p)r\,.
\end{equation}
Assuming $[u,v]_{\mathcal{L}}=0$, $w=u+v$ is a Killing vector field and (as for AdS$_3$) that $\nabla_uu=0$. The Killing identity then gives $\nabla_u\nabla_uw=R(u,w)u=\big((w\cdot u)u-u^2w\big)/L^2$, which implies $u\wedge\nabla_u\nabla_u w=-u^2(u\wedge w)/L^2$. The second-order curvature equation $\nabla_u \nabla_u (R(u,v)) = \alpha R(u,v)$ reduces to
\begin{equation}\label{e.DGdS}
    (\nabla_u\nabla_u u)\wedge w+2(\nabla_uu)\wedge (\nabla_uw)=\left(\alpha+\frac{u^2}{L^2}\right)(u \wedge w)\,.
\end{equation}
The system (\eqref{e.DGdS} and $u\leftrightarrow v$) is then  solved by affinely parametrised geodesics with identical constant norm, and the argument of Section~\ref{ss.AdS3} again forces $u$ and $v$ to be Killing vectors again
\begin{equation}
    \nabla_u u = \nabla_v v = 0\,, \qquad \alpha = -\frac{u^2}{L^2} = -\frac{v^2}{L^2}\,.
\end{equation}

The isometry group of $\text{dS}_3$ is $SO(1,3)$, whose Lie algebra
\begin{equation}
    \mathfrak{so}(1,3) \cong \mathfrak{sl}(2,\mathbb{C})_{\mathbb{R}}
\end{equation}
has complex rank $2$ but real split rank $1$. The chiral factorization into commuting left and right sectors occurs only upon complexification:
\begin{equation}
    \mathfrak{so}(1,3)_{\mathbb{C}} \cong \mathfrak{sl}(2,\mathbb{C})_L \oplus \mathfrak{sl}(2,\mathbb{C})_R.
\end{equation}
As a result, $\text{dS}_3$ admits no non-trivial \emph{real} Killing vector fields of globally constant norm that can be used as $u$ and $v$. To construct solutions where their sum, $w = u+v$ is a real Killing vector field and $\alpha \in \mathbb{R}$, one needs to select complex-conjugate chiral Killing vectors:
\begin{equation}
    u \in \mathfrak{sl}(2,\mathbb{C})_L, \qquad v = \bar{u} \in \mathfrak{sl}(2,\mathbb{C})_R, \qquad u^2 = \bar{u}^2 \in \mathbb{R}.
\end{equation}
Then $[u,v]_{\mathcal{L}}=[u,\bar{u}]_{\mathcal{L}}=0$, while $w = u + v = 2\operatorname{Re}(u)$ and $i(u - v) = -2\operatorname{Im}(u)$ form a commuting pair of real Killing vector fields on $\text{dS}_3$.

\subsection*{Explicit Solutions in the $\text{dS}_3$ Planar Patch}

In planar (inflationary/Poincar\'e) coordinates $(\eta, x, y)$ with complex spatial coordinates $z = x + iy$ and $\bar{z} = x - iy$, the metric reads
\begin{equation}
    \dd s^2 = \frac{L^2}{\eta^2}(-\dd\eta^2 + \dd x^2 + \dd y^2) = \frac{L^2}{\eta^2}(-\dd\eta^2 + \dd z\,\dd\bar{z}).
\end{equation}
The commuting holomorphic ($L_n$) and anti-holomorphic ($R_n = \bar{L}_n$) Killing generators are
\begin{align*}
    L_{-1} &= \partial_z, & L_0 &= z\partial_z + \frac{1}{2}\eta\partial_\eta, & L_1 &= z^2\partial_z + z\eta\partial_\eta + \eta^2\partial_{\bar{z}}, \\
    R_{-1} &= \partial_{\bar{z}}, & R_0 &= \bar{z}\partial_{\bar{z}} + \frac{1}{2}\eta\partial_\eta, & R_1 &= \bar{z}^2\partial_{\bar{z}} + \bar{z}\eta\partial_\eta + \eta^2\partial_z.
\end{align*}
Any combination $u = a L_{-1} + b L_0 + c L_1$ has constant norm $u^2 = L^2\left(ac - \frac{b^2}{4}\right)$ and commutes with any $v \in \mathfrak{sl}(2,\mathbb{C})_R$:
\begin{itemize}
    \item \textit{Null Solution} ($\alpha = 0$, $u^2 = v^2 = 0$)\textit{:}
    \begin{equation}
        u = L_{-1} = \frac{1}{2}(\partial_x - i\partial_y), \qquad v = R_{-1} = \frac{1}{2}(\partial_x + i\partial_y), \qquad w = \partial_x.
    \end{equation}
    \item \textit{Dilatation Solution} ($\alpha = 1$, $u^2 = v^2 = -L^2$)\textit{:}
    Setting $u = 2L_0$ and $v = 2R_0$ and expanding via $\partial_z = \frac{1}{2}(\partial_x - i\partial_y)$ gives:
    \begin{align}
        u &= (x\partial_x + y\partial_y + \eta\partial_\eta) - i(x\partial_y - y\partial_x), \\
        v &= (x\partial_x + y\partial_y + \eta\partial_\eta) + i(x\partial_y - y\partial_x).
    \end{align}
    The sum $w = u+v = 2(x\partial_x + y\partial_y + \eta\partial_\eta)$ is then the real $\text{dS}_3$ dilatation generator.
\end{itemize}

\subsection*{Onsager Tower and Collapse}

Take the above solution $J_0 \equiv 2(\nabla_{L_0} + \nabla_{R_0})$, and let $\xi \equiv \nabla_{L_0} R_0 = \nabla_{R_0} L_0$. Since $(L_0\cdot \xi) = ( R_0\cdot\xi ) = 0$, the curvature endomorphism still annihilates the cross-derivative $R(L_0, R_0)\xi = 0$. However, the sign flip in the $\text{dS}_3$ Riemann tensor reverses the sign of the double commutator
\begin{equation}
    [R(L_0, R_0), R(L_0 - R_0, \xi)] = \left(\frac{1}{4} + \frac{L_0 \cdot R_0}{L^2}\right) R(L_0 + R_0, \xi).
\end{equation}
Consequently, the first two commuting Onsager charges are
\begin{align}
    J_1 &= J_0 - 8 R(L_0 + R_0, \xi), \\
    J_2 &= J_0 - 16\left(\frac{4(L_0 \cdot R_0)}{L^2} + 1\right) R(L_0 + R_0, \xi).
\end{align}
All higher charges $J_m$ remain first-order operators with principal part $J_0$ plus a scalar polynomial in $(L_0 \cdot R_0)/L^2$ multiplying the endomorphism $R(L_0 + R_0, \xi)$, i.e.\ we reach the same conclusion of the algebraic collapse as in the case of AdS$_3$. Explicitly, with $\chi=u\cdot v/L^2=4(L_0\cdot R_0)/L^2$ one has $8R(L_0+R_0,\xi)=R(w,\nabla_uv)=(1-\chi)(\nabla w)$ and $J_m=J_0+\big(T_m(\chi)-1\big)(\nabla w)$.

\subsection{Black Brane}\label{ss.bb}

For our next example we relax the condition of locally symmetric space and consider a black brane (i.e.\ planar AdS-black hole) in $d+1$ dimensions
\begin{equation}\label{e.bbg}
    \dd s^2=\frac{L^2}{z^2}\left(-f(z)\dd t^2+\frac{\dd z^2}{f(z)}+\dd x^2+\sum_{i=2}^{d-1}\dd y^2_i\right),\qquad f(z)=1-\left(\frac{z}{z_h}\right)^d,
\end{equation}
where $z$ is the radial coordinate with conformal boundary at $z=0$, curvature singularity (for $d\geq3$) at $z=\infty$ and $z_h$ denotes the location of the horizon and is related to the Hawking temperature $T_H$ via $z_h=d/(4\pi T_H)$.

We now show that it is possible to find $u$ and $v$ that satisfy the Dolan-Grady equations \eqref{e.hard} and  $[u,v]_{\mathcal{L}}=0$ with $w=u+v$ in the form of the time-translation Killing vector. 
Assume a 3-dimensional subbundle
\begin{equation}
    \mathcal{V}=\text{span}(\partial_t,\partial_x,\partial_z).    
\end{equation}
We choose the orthonormal frame on $\mathcal{V}$ as $e_0=\frac{z}{L\sqrt{f}}\partial_t$, $e_1=\frac{z}{L}\partial_x$, $e_2=\frac{z\sqrt{f}}{L}\partial_z$, and take the ansatz
\begin{equation}
    u=c\partial_t+s(z)\partial_x\qq{and}v=c\partial_t-s(z)\partial_x,
\end{equation}
where $c$ is a constant. This automatically satisfies $w=u+v=2c\partial_t$ which is the exact time-translation Killing vector for the background \eqref{e.bbg}. It also immediately yields the vanishing Lie Bracket $[u,v]_{\mathcal{L}}=0$ for any function $s(z)$.

Now, note that since $s(z)$ is independent of $t$ and $x$, it automatically commutes as a scalar multiplier with both $\nabla_{\partial_t}$ and $\nabla_{\partial_x}$. Furthermore, since $T=\partial_t$ and $X=\partial_x$ are commuting Killing vectors of the black brane, their Killing endomorphisms $A_Tq\equiv\nabla_q\partial_t$ and $A_Xq\equiv \nabla_q\partial_x$ vanish on all transverse directions $y_i$ and generate $\mathfrak{so}(1,2)$ algebra on $\mathcal{V}$
\begin{align}
    A_T &= -\omega_T(z) (e_0 \wedge e_2), \qquad\,\, A_X = -\omega_X(z) (e_1 \wedge e_2),\\
    &R(\partial_t, \partial_x) = [A_T, A_X] = -\omega_T(z)\omega_X(z) (e_0 \wedge e_1),
\end{align}
where $(e_a \wedge e_b)q \equiv (e_b\cdot q) e_a - (e_a\cdot q) e_b$ and the radial frequencies are
\begin{align}
    \omega_T(z) &= \frac{1}{z}\left(f(z) - \frac{z f'(z)}{2}\right) = \frac{1}{z}\left[1 + \left(\frac{d}{2} - 1\right)\left(\frac{z}{z_h}\right)^d\right],\\
    \omega_X(z) &= \frac{\sqrt{f(z)}}{z}\,.
\end{align}

For $\nabla_u = c\nabla_{\partial_t} + s(z)\nabla_{\partial_x}$ and $\nabla_v = c\nabla_{\partial_t} - s(z)\nabla_{\partial_x}$ we have
\begin{equation}
    \comm{\nabla_u}{\nabla_v}=R(u,v)=-2c\,s(z)[A_T, A_X],
\end{equation}
and both Dolan-Grady equations $[\nabla_u, [\nabla_u, [\nabla_u, \nabla_v]]] = \alpha [\nabla_u, \nabla_v]$ (and $u \leftrightarrow v$) reduce to a single algebraic equation
\begin{equation}
    c^2\omega_T(z)^2-s(z)^2\omega_X(z)^2=\alpha\,.
\end{equation}
Solving for $s(z)$ yields
\begin{equation}
    s(z) = \frac{\sqrt{c^2 \omega_T(z)^2 - \alpha}}{\omega_X(z)} = \sqrt{\frac{c^2 \left[1 + \left(\frac{d}{2} - 1\right)\left(\frac{z}{z_h}\right)^d\right]^2 - \alpha z^2}{1 - \left(\frac{z}{z_h}\right)^d}}\,.
\end{equation}
For $d=2$ and $d\geq3$ this yields:
\begin{itemize}
    \item \textit{Case $d=2$ (planar BTZ black brane):} Setting $c = \frac{z_h}{2}$ with $\alpha = \frac{1}{4}$, the $1 - z^2/z_h^2$ blackening factor cancels identically between numerator and denominator, yielding a constant $s(z) = \frac{z_h}{2}$. Thus
    \begin{equation}
        u = \frac{z_h}{2}(\partial_t + \partial_x), \qquad v = \frac{z_h}{2}(\partial_t - \partial_x),
    \end{equation}
    which are globally smooth, constant-norm ($u^2 = v^2 = L^2/4$) Killing vectors throughout the BTZ spacetime.
    \item \textit{Case $d\geq3$:} The curvature term $(\frac{d}{2}-1)(z/z_h)^d$ makes $s(z)$ radially dependent, so $u$ and $v$ are no longer individually Killing vectors, while $w = u+v = 2c\,\partial_t$ remains an exact Killing vector.
\end{itemize}

\subsection*{Higher charges and Collapse}

Using the $\mathfrak{so}(1,2)$ commutation relations $[A_X, [A_T, A_X]] = \omega_X(z)^2 A_T$ and $[A_T, [A_T, A_X]] = \omega_T(z)^2 A_X$, all higher Onsager charges align along the endomorphism
\begin{equation}
    \nabla w \equiv 2c A_T = -2c\,\omega_T(z)(e_0 \wedge e_2)
\end{equation}
in the following fashion
\begin{align}
    J_0 &= \nabla_w\,, \\
    J_1 &= \nabla_w + \frac{2}{\alpha}\,s(z)^2 \frac{f(z)}{z^2} (\nabla w)\,,\\
    J_2 &= \nabla_w + \frac{8}{\alpha^2}s(z)^2\frac{f(z)}{z^2}c^2\omega_T(z)^2(\nabla w)\,,
\end{align}
and similarly for the higher charges.\footnote{Note also that $(\nabla w)=\nabla_w-\mathcal{L}_w$.}

In the $d=2$ planar BTZ case ($c = s = z_h/2$, $w = z_h \partial_t$, $\omega_T = 1/z$), these simplify directly to
\begin{align}
J_0 &= z_h \nabla_{\partial_t}\,,\\ 
J_1 &= z_h \nabla_{\partial_t} + \frac{2 z_h^2}{z^2}\left(1 - \frac{z^2}{z_h^2}\right) (\nabla w)\,,\\
J_2 &= z_h \nabla_{\partial_t} + \frac{8 z_h^4}{z^4}\left(1 - \frac{z^2}{z_h^2}\right)(\nabla w)\,,
\end{align}
where the coefficients multiplying the term $(\nabla w)$ are proportional to $f(z)=1-z^2/z_h^2$ and hence vanish on the horizon $z = z_h$. Note that $(\nabla w)$ itself does not vanish there $\operatorname{tr}(\nabla w)^2=2z_h^2/z^2\to2$, reflecting the non-zero surface gravity of $w$.

As is clear from the construction, $J_m$ for $m\geq1$ are linearly dependent on $J_0$ and the algebraic term $(\nabla w)$ (respectively $J_1$), one finds
\begin{equation}\label{e.bbcolaps}
    J_m=J_0+\big(T_m(\Xi)-1\big)(\nabla w),\qquad \Xi=\frac{2c^2\omega_T(z)^2}{\alpha}-1,
\end{equation}
so that the dressing prefactor of $(\nabla w)$ is a polynomial of degree $m$ in $\omega_T(z)^2$. This is the algebraic collapse in the case of the black brane. We expect the same mechanism to persist  (possibly starting at $J_m$ with $m>1$) even for solutions with $[u,v]_{\mathcal{L}}\neq0$.


\section{Resolving the Collapse}\label{s.resolution}

At first sight, the algebraic collapse appears to present a tension at the heart of our correspondence. On one hand, the Dolan-Grady relations \eqref{e.DG1},\eqref{e.DG2} are satisfied non-trivially by the covariant derivatives $A = \nabla_u$ and $B = \nabla_v$ on curved backgrounds such as $\text{AdS}_3$, $\text{dS}_3$, and $(d+1)$-dimensional black branes, which algebraically guarantees an infinite Onsager tower of mutually commuting operators $\{J_m\}_{m=0}^\infty$. On the other hand, our explicit computations revealed an ``algebraic collapse'': rather than generating differential operators of ever-increasing order or new independent Killing vector fields, every higher charge $J_m$ reduces to the principal first-order operator $J_0 = \nabla_w$ shifted by an affine algebraic term\footnote{Allowing for solutions to the Dolan-Grady relations with $[u,v]_{\mathcal{L}}\neq0$ (as in the Subsection~\ref{ss.mink}) one may get more independent operators $J_m$, but always finitely many. In other words, there always exist $i_{\rm max}$ such that all $J_m$ with $m>i_{\rm max}$ can be constructed from the $J_0,J_1,\ldots,J_{i_{\rm max}}$.}
\begin{equation}\label{e.universal_collapse}
    J_m = J_0 + P_m(\Xi)\,\mathcal{M}, \qquad m \geq 0\,,
\end{equation}
where $\mathcal{M}=(\nabla w)$ is the endomorphism $q\mapsto\nabla_qw$, $P_m(\Xi)$ is a polynomial of degree $m$ and $\Xi$ is a scalar built from the background and the vector fields $(u,v)$, which we call the \textit{spectral parameter}. In the examined cases $P_m(\Xi)\equiv T_m(\Xi)-1$, were $T_m$ are the Chebyshev polynomials of \eqref{e.Jm_chebyshev}. The spectral parameter $\Xi$ can be seen as the relative angle of the endomorphisms $(\nabla u)$ and $(\nabla v)$ in the local Lorentz algebra\footnote{For the black brane, $(\nabla u)$ and $(\nabla v)$ are replaced by $cA_T\pm sA_X$.}
\begin{equation}\label{e.spectral_x}
    \Xi\equiv\frac{\operatorname{tr}[(\nabla u)(\nabla v)]}{\operatorname{tr}[(\nabla u)^2]}\,.
\end{equation}
In our examples it is the following
\begin{itemize}
    \item For $\text{AdS}_3$ and $\text{dS}_3$ (Subsections~\ref{ss.AdS3} and \ref{ss.dS3}), $\Xi=-(u\cdot v)/u^2$. For the solutions with $\alpha=1$ this is $\Xi=-\chi$ for $\text{AdS}_3$ and $\Xi=\chi$ for $\text{dS}_3$, with $\chi\equiv u\cdot v/L^2$ as in Section~\ref{s.exmpls}.
    \item For the $(d+1)$-dimensional black brane (Subsection~\ref{ss.bb}), $\mathcal{M}=(\nabla w)=2cA_T$ and $\Xi=2c^2\omega_T(z)^2/\alpha-1\,$.
\end{itemize}

In this section, we show that this algebraic collapse is not a pathology or trivialization of the gravitational realization. Rather, the apparent collapse is an artifact of viewing the operators through the lens of local Riemannian geometry, meaning as a module over the ring of smooth spacetime functions $C^\infty(M)$ rather than as quantum operators acting on a Hilbert space over the field of complex numbers $\mathbb{C}$. When treated over $\mathbb{C}$, as is standard in quantum integrability, the curved-spacetime charges $\{J_m\}_{m=0}^\infty$ in \eqref{e.universal_collapse} are strictly linearly independent. Moreover, we show that the exact same fiberwise collapse occurs on the lattice side within each $2\times 2$ momentum-space block derived in Subsection~\ref{ss.jw_momentum}, establishing a precise structural dictionary between lattice integrability and curved-spacetime geometry.

\subsection{Linear Independence}\label{ss.Cinf_vs_C}

To understand why \eqref{e.universal_collapse} appears to collapse from a differential-geometric viewpoint, recall that vector fields and bundle endomorphisms are naturally equipped with the structure of a module over the commutative ring of smooth functions $C^\infty(M)$. If one tests for linear dependence using spacetime-dependent coefficients $f_m\in C^\infty(M)$, then for any $m \geq 2$ one can trivially write
\begin{equation}\label{e.Cinf_dep}
    J_m - J_0 = \widetilde{P}_{m-1}(\Xi)\,(J_1 - J_0),\qquad \widetilde{P}_{m-1}(\Xi)\equiv\frac{T_m(\Xi)-1}{\Xi-1},
\end{equation}
where $\widetilde{P}_{m-1}$ is a polynomial of degree $m-1$, since $\Xi=1$ is a root of $T_m(\Xi)-1$.\footnote{For example, $\widetilde{P}_1=2(\Xi+1)$, which is the ratio $\rho$ of \eqref{eq:TM-rho}, and $\widetilde{P}_2=(2\Xi+1)^2$} The coefficient is therefore a smooth function on $M$. Similarly, if we restrict our attention to a single point $z \in M$, the spectral parameter $\Xi(z)$ is a fixed real number, and the entire infinite tower $\{J_m|_{z}\}_{m=0}^\infty$ collapses into the two-dimensional subspace spanned by $J_0|_{z}$ and $\mathcal{M}|_{z}$ (or equivalently $J_1|_{z}$). From the perspective of local tensor calculus over $C^\infty(M)$, only $J_0$ and $J_1$ are independent.\footnote{Again, omitting condition $[u,v]_{\mathcal{L}}=0$, one potentially gets more independent operators over $C^\infty(M)$, but never infinitely many.}

However, in quantum mechanics (just as in quantum spin chains) conserved charges are linear operators acting on the global Hilbert space $\mathcal{H}$ of field configurations over the entire spacetime $M$. The space of linear operators $\text{end}(\mathcal{H})$ is a vector space over the field of complex numbers $\mathbb{C}$ (or $\mathbb{R}$), \emph{not} a module over $C^\infty(M)$. Multiplying an operator $J_1$ by a non-constant function of the spacetime coordinates produces a new, distinct operator on $\mathcal{H}$. Consequently, a set of operators $\{J_0, J_1, \dots, J_K\}$ is linearly dependent in the quantum theory if and only if there exist \emph{constant} complex coefficients $c_0, c_1, \dots, c_K \in \mathbb{C}$, not all zero, such that the sum $\sum_{m=0}^K c_m J_m$ vanishes identically on all states.

Evaluated over $\mathbb{C}$, the gravitational Onsager tower \eqref{e.universal_collapse} does not collapse when the underlying spacetime curvature invariant $\Xi$ is non-constant.

\begin{proposition}\label{prop.C_independence}
Let $J_m = \nabla_w + P_m(\Xi)\,\mathcal{M}$, $m\geq0$, with $w\neq0$, $\mathcal{M} \in \operatorname{end}(TM_g)$, $P_0=0$ and $P_m$ ($m \geq 1$) a polynomial of degree $m$ in a smooth function $\Xi \in C^\infty(M)$. If $\Xi$ is non-constant on a connected open subset $U \subset M$ on which $\mathcal{M}$ does not vanish, then $\{J_m\}_{m=0}^\infty$ is linearly independent over $\mathbb{C}$.
\end{proposition}

\begin{proof}
Suppose there exist constant coefficients $c_0, c_1, \dots, c_K \in \mathbb{C}$ such that the finite linear combination vanishes identically as an operator on $\Gamma(TM_g)$:
\begin{equation}
    \sum_{m=0}^K c_m J_m = \left(\sum_{m=0}^K c_m\right) \nabla_w + \left(\sum_{m=1}^K c_m P_m(\Xi(z))\right) \mathcal{M}(z) = 0.
\end{equation}
Because a first-order differential operator $\beta \nabla_w + \Phi(z)\mathcal{M}(z)$ vanishes identically on all smooth vector fields $q \in \Gamma(TM_g)$ if and only if its principal symbol (first-order derivative part) and its $0$-th order algebraic part vanish separately at every point $z \in M$, we must have
\begin{equation}\label{e.indep_cond}
    \sum_{m=0}^K c_m = 0 \qquad \text{and} \qquad \sum_{m=1}^K c_m P_m(\Xi(z)) = 0 \quad \forall z \in U.
\end{equation}
Since $\Xi(z)$ is continuous and non-constant on the connected open set $U$, its image $\Xi(U) \subset \mathbb{R}$ contains an open interval $(\Xi_1, \Xi_2)$. The second condition in \eqref{e.indep_cond} therefore requires the single-variable polynomial
\begin{equation}
    \mathcal{P}(\Xi) \equiv \sum_{m=1}^K c_m P_m(\Xi)
\end{equation}
to vanish identically on the interval $(\Xi_1, \Xi_2)$. Because the polynomials $\{P_1(\Xi),\dots, P_K(\Xi)\}$ have strictly increasing degrees $\deg(P_m) = m$, they are linearly independent in the polynomial ring $\mathbb{C}[\Xi]$. Thus $\mathcal{P}(\Xi) \equiv 0$ implies $c_1 = c_2 = \dots = c_K = 0$. Substituting this back into the first condition of \eqref{e.indep_cond} immediately forces $c_0 = 0$.
\end{proof}

Proposition~\ref{prop.C_independence} sharply distinguishes our curved-spacetime realizations from the low-dimensional flat Minkowski examples of Section~\ref{ss.mink}:
\begin{itemize}
    \item \textbf{Flat Minkowski Spacetime:} Because $R(u,v) = 0$, the algebraic curvature term $\mathcal{M}$ is absent and the charges live inside the finite-dimensional Lie algebra of Killing vectors generated by $u$ and $v$. There is no non-constant scalar function $\Xi$ dressing the higher charges, so only finitely many $J_m$ are independent \emph{even over $\mathbb{C}$}.
    \item \textbf{Curved Spacetimes ($\text{AdS}_3$, $\text{dS}_3$, and Black Branes):} In all of our curved examples, the spectral parameter $\Xi$ is a non-trivial function of the bulk coordinates. For instance, in the dilatation realization on $\text{AdS}_3$, $\Xi=-(u\cdot v)/L^2=-4(\zeta_0\cdot\xi_0)/L^2=2x^+x^-/z^2-1$ varies continuously across the bulk --  similarly, in the $(d+1)$-dimensional black brane, $\Xi=2c^2\omega_T(z)^2/\alpha-1$ is a non-constant function of the holographic radial coordinate. By Proposition~\ref{prop.C_independence}, the resulting charges $\{J_m\}_{m=0}^\infty$ form an infinite set of linearly independent commuting operators over $\mathbb{C}$.
\end{itemize}

\subsection{Pointwise Collapse on the Lattice}\label{ss.lattice_collapse}

The coexistence of fiberwise algebraic collapse with global linear independence over $\mathbb{C}$ in gravity might be a bit perplexing but in fact  is completely natural. The exact same mechanism can be seen  when the Onsager algebra operates on standard integrable lattice/spin-chain models as well.

To see this explicitly, let us return to the transverse-field Ising chain after the Jordan-Wigner and Fourier transformations derived in Subsection~\ref{ss.jw_momentum}. As shown in \eqref{e.direct_sum_p}, the Hilbert space decomposes into a direct sum over positive quasimomenta $p \in (0, \pi)$ of 2-dimensional pseudospin spaces. Within a single fixed-$p$ block, the Dolan-Grady pair $(A_0, A_1)$ is represented by the $2\times 2$ matrices
\begin{equation}
    \mathcal{A}_0(p) = 2\tau^3, \qquad \mathcal{A}_1(p) = 2\Big(\cos(p)\,\tau^3 + \sin(p)\,\tau^2\Big)\,,
\end{equation}
which act on the two-component spinor $\Psi_p$.

Now consider what happens if we analyze the Onsager tower \emph{inside a single fixed-$p$ fiber}, analogous to examining our gravitational operators at a single spacetime point $z \in M$. Because the space of $2\times 2$ traceless Hermitian matrices at fixed $p$ is just the 3-dimensional, it is impossible for the infinite Onsager tower of matrices to remain linearly independent at fixed $p$. Indeed, from \eqref{e.Onsager_p_blocks} and \eqref{e.Jm_chebyshev}, we found that the $m$-th conserved charge block takes the form
\begin{equation}\label{e.lattice_collapse_p}
    \mathcal{J}_m(p) = \cos(m p)\,\mathcal{J}_0(p) = T_m(\cos p)\,\mathcal{J}_0(p),
\end{equation}
where $\mathcal{J}_0(p) = \mathcal{A}_0(p) + \lambda \mathcal{A}_1(p)$ and $T_m(\cos p)$ is the $m$-th Chebyshev polynomial.

Compare the momentum-space lattice relation \eqref{e.lattice_collapse_p} with the gravitational collapse relation \eqref{e.universal_collapse}--\eqref{e.Cinf_dep}:
\begin{itemize}
    \item \textbf{Pointwise/Function-Module Collapse on the Lattice:} At any fixed momentum $p = p_0$, $T_m(\cos p_0)$ is simply a real number, so every higher charge block $\mathcal{J}_m(p_0)$ is proportional to $\mathcal{J}_0(p_0)$. Likewise, if one treats the momentum-space operators as a module over the ring of smooth functions on the Brillouin zone $C^\infty([0,\pi])$ allowing momentum-dependent coefficients $f(p)$, then $\mathcal{J}_m(p) = f_m(p)\mathcal{J}_0(p)$ collapses onto a single generator $\mathcal{J}_0(p)$.
    \item \textbf{Global Independence over $\mathbb{C}$ on the Lattice:} The full charges in the direct space $J_m=\sum_{p>0}\Psi_p^\dagger\,\mathcal{J}_m(p)\,\Psi_p$ are nevertheless independent over $\mathbb{C}$, by the same argument as in the proof of Proposition~\ref{prop.C_independence}. Since $\mathcal{J}_0(p)\neq0$, a combination $\sum_m c_m J_m$ with constant coefficients vanishes only if $\sum_m c_m T_m(\Xi)=0$ for all $\Xi=\cos p\in(-1,1)$, which forces $c_m=0$. The independence comes from the variation of the spectral parameter $\Xi=\cos p$ across the Brillouin zone, just as on the gravity side it comes from the variation of $\Xi$ across spacetime. As expected, the number of independent charges becomes infinite in the large-volume limit $L\to\infty$.
\end{itemize}

\subsection{The Integrability--Gravity Dictionary}\label{ss.dictionary}

The parallel between \eqref{e.universal_collapse} and \eqref{e.lattice_collapse_p} reveals that the ``algebraic collapse'' is the exact geometric counterpart of the momentum-space block decomposition of free-fermion lattice models.\footnote{From the perspective of representation theory, both realizations are governed by the loop-algebra isomorphism of Davies \cite{10.1063/1.529036} and Roan \cite{date2000algebraic}, which identifies the abstract Onsager algebra $\mathcal{O}$ with the fixed-point subalgebra of the twisted loop algebra $\mathfrak{sl}_2 \otimes \mathbb{C}[t, t^{-1}]$ under a certain involution.} We can go further and compare the structures on the gravity and lattice sides, focusing on the AdS$_3$ example studied in the previous section:
\begin{itemize}
    \item \textbf{Base Space of Fibers:} On the lattice side, the representation of the Onsager algebra is fibered over the Brillouin zone $p \in (0, \pi)$. On the gravity side, the representation is fibered directly over the spacetime manifold $M$.
    \item \textbf{Local Fiber Algebra:} At each momentum $p$, the blocks \eqref{e.Onsager_p_blocks} act on the spinor fiber $\mathbb{C}^2_p$. The $\mathcal{A}_m(p)$ lie in the real span of $\tau^2,\tau^3$ and the $\mathcal{G}_\ell(p)$ in the real span of $i\tau^1$, so they generate $\mathrm{span}_{\mathbb{R}}\{\tau^2,\tau^3,i\tau^1\}\cong\mathfrak{sl}(2,\mathbb{R})$. Both fibers thus carry the same real form of $\mathfrak{sl}_2$.
    \item \textbf{Spectral Parameter and Chebyshev Dressing:} Evaluating the Onsager algebra inside a single fibre dresses a fixed $\mathfrak{sl}(2,\mathbb{R})$ element with the Chebyshev polynomials $T_m(\Xi)$ of the spectral parameter. On the lattice, $\Xi=\cos p$ and the dressed element is $\mathcal{J}_0(p)$. On the gravity side, $\Xi$ is the local scalar \eqref{e.spectral_x} $\Xi=-(u\cdot v)/u^2$.
\end{itemize}

We summarize this structural correspondence in Table~\ref{tab:onsager_dictionary}. The fiberwise truncation of the higher Onsager charges $J_m$ onto $J_0 + P_m(\Xi)\mathcal{M}$ is not a failure of the gravitational construction to produce new operators, it is rather the precise geometric mechanism by which an infinite-dimensional Onsager algebra embeds into the finite-rank tangent bundle $TM_g$ of a curved spacetime while preserving full linear independence over $\mathbb{C}$.

\begin{table}[ht]
\centering
\renewcommand{\arraystretch}{1.35}
\begin{tabular}{@{}lll@{}}
{\small
\textbf{Structural Feature}} & {\small\textbf{Ising Realization}} & {\small\textbf{$\text{AdS}_3$ Realization}} \\
\midrule
{\small Base space of decomposition} & {\small quasimomentum $p \in (0, \pi)$} & {\small point $z \in M$} \\
{\small Local fibre vector space} & {\small spinor space $\mathbb{C}^2_p$} & {\small tangent fibre $T_z M$} \\
{\small Local fibre Lie algebra} & {\small pseudospin: $\mathfrak{sl}(2,\mathbb{R})$} & {\small local Lorentz: $\mathfrak{sl}(2,\mathbb{R})$} \\
{\small Spectral parameter $\Xi$} & {\small $\cos p$} & {\small $-(u\cdot v)/u^2$}\\
{\small Onsager charge} & {\small $\mathcal{J}_m(p) = T_m(\Xi)\,\mathcal{J}_0(p)$} & {\small $J_m = J_0 + \big(T_m(\Xi)-1\big)\,\mathcal{M}$} \\
{\small Over function ring ($C^\infty$)} & {\small collapses onto $\mathcal{J}_0(p)$} & {\small collapses onto $\text{span}\{J_0, \mathcal{M}\}$} \\
{\small Over complex numbers ($\mathbb{C}$)} & {\small infinite independent tower} & {\small infinite independent tower} \\
\bottomrule
\end{tabular}
\caption{Exact structural dictionary between the momentum-space realization of the Onsager algebra in Jordan-Wigner integrable Ising spin chain and the covariant-derivative realization on AdS$_3$.}
\label{tab:onsager_dictionary}
\end{table}

Importantly, although we have phrased the dictionary for AdS$_3$, it carries over to the other curved examples of Section~\ref{s.exmpls}, with a few modifications. In dS$_3$ (Subsection~\ref{ss.dS3}) the fibre is again $T_zM$ with the local Lorentz algebra $\mathfrak{so}(1,2)_z$, but the Dolan-Grady pair consists of complex-conjugate chiral Killing vectors, $v=\bar u$. Hence $(\nabla u)$ and $(\nabla v)$ lie in the complexification of the fibre algebra, while the charges, $\mathcal{M}=(\nabla w)$ and the spectral parameter $\Xi=\chi$ remain real. For the black brane (Subsection~\ref{ss.bb}), the endomorphism parts of the Onsager generators vanish on the transverse directions $y_i$. The fibre is therefore the three-dimensional subbundle $\mathcal{V}_z=\mathrm{span}\{\partial_t,\partial_x,\partial_z\}\subset T_zM$ rather than the full tangent space, and the fibre algebra is the $\mathfrak{so}(1,2)$ generated by $A_T$, $A_X$ and $R(\partial_t,\partial_x)=[A_T,A_X]$. The pair $(\nabla u),(\nabla v)$ is replaced by $cA_T\pm s(z)A_X$, and the spectral parameter $\Xi=2c^2\omega_T(z)^2/\alpha-1$ depends only on the radial coordinate, which thus takes over the role of the lattice momentum $p$. Since $\omega_T(z)$ is non-constant, Proposition~\ref{prop.C_independence} again yields an infinite independent tower. For $d\geq3$ this holds even though the black brane is not locally symmetric and $u,v$ are not Killing vectors themselves.

For more general examples, we suspect some parts of the dictionary to be universal and independent of the concrete theories on both sides (such as the correspondence between spacetime and the Brillouin zone), other aspects (such as the precise matching between the local fibre algebra) are model-dependent and valid only for certain pairs of theories, e.g.\ Ising model and its $d=3$ (resp.\ black brane) gravity counterpart.


\section{Transfer Matrix}\label{s.trans}

The analysis of Section~\ref{s.resolution} established that the gravitational realisation of the Onsager algebra has the same fibred structure as the lattice one -- a base space (the Brillouin zone, respectively spacetime), a local fibre algebra, and a spectral parameter ($\cos p$, respectively $\Xi$). So far this correspondence has been formulated at the level of the algebra and of the charges $J_m$. On the lattice, however, the Onsager algebra was introduced for a different object, the \textit{transfer matrix} of the 2-dimensional Ising model, whose spectrum encodes the free energy, the correlation lengths and the phase transition~\cite{Onsager:1943jn}. In this section we ask what this object becomes on the gravity side.

We first review how the transfer matrix is built and diagonalised with the Onsager algebra, and what each feature of its spectrum means physically. Then we construct its gravitational counterpart, explain its geometric meaning, and apply it to the rotating BTZ black hole. There the correspondence becomes remarkably concrete -- the Ising dispersion relation is reproduced exactly by the holonomy of the black-hole geometry, with the Brillouin zone realised as the region between the two horizons.

\subsection{The Transfer Matrix of the Lattice}\label{sec:TM-lattice}

Consider the classical Ising model on a square lattice of $N$ columns and $M$ rows with periodic boundary conditions, spins $\sigma_{i,j}=\pm1$ ($i$ labels rows, $j$ columns), and couplings $K_h$ along the rows and $K_v$ along the columns. The partition function then reads
\begin{equation}\label{eq:TM-Z}
  Z=\sum_{\{\sigma\}}\exp\Big(K_h\sum_{i,j}\sigma_{i,j}\sigma_{i,j+1}
  +K_v\sum_{i,j}\sigma_{i,j}\sigma_{i+1,j}\Big).
\end{equation}
The idea of the transfer matrix $T$ is to build the lattice row by row. The configuration of one row is a basis state of the spin chain $\mathcal{H}=(\mathbb{C}^2)^{\otimes N}$ in the $\sigma^3$ basis, and the weight of adding one more row defines an operator $T$ on the Hilbert space $\mathcal{H}$, so that
\begin{equation}\label{eq:TM-ZtrT}
  Z=\operatorname{tr}\,T^M .
\end{equation}
The bonds within a row are diagonal in the $\sigma^3$ basis and give $e^{K_h\sum_j\sigma^3_j\sigma^3_{j+1}}=e^{K_hA_1}$. A vertical bond between two rows contributes, for each column, the $2\times2$ matrix $e^{K_v}\,\mathbf{1}+e^{-K_v}\sigma^1=\sqrt{2\sinh2K_v}\;e^{K_v^*\sigma^1}$, where the dual coupling $K_v^*$ is defined by $\tanh K_v^*=e^{-2K_v}$. Altogether,
\begin{equation}\label{eq:TM-Ising}
  T_{\rm Ising}=(2\sinh 2K_v)^{N/2}\,e^{K_v^*\sum_j\sigma^1_j}\,e^{K_hA_1}
  =(2\sinh 2K_v)^{N/2}\;U\,T(K_v^*,K_h)\,U^{\dagger},
\end{equation}
where $U=\prod_j\sigma^3_j$ and
\begin{equation}\label{eq:TM-def}
  T(K_1,K_2)\equiv e^{K_1A_0}\,e^{K_2A_1}
\end{equation}
is written in terms of the Dolan-Grady pair \eqref{e.ising_ham}. The conjugation by $U$ only flips the sign of $A_0=-\sum_j\sigma^1_j$ and does not affect the spectrum. The transfer matrix is therefore the group element obtained by exponentiating the two generators of the Onsager algebra.

\paragraph{Diagonalisation by the Onsager algebra:}
Because $T$ is a product of exponentials of $A_0$ and $A_1$, it inherits the block structure of Section~\ref{ss.jw_momentum}. After the Jordan-Wigner and Fourier transformations, every element of the Onsager algebra is a quadratic form $\sum_{p>0}\Psi^\dagger_p X(p)\Psi_p$, and products of exponentials of such forms are again of this type with the $2\times2$ matrices multiplied. Hence $T(K_1,K_2)$ factorises into independent momentum blocks, each governed by the $2\times2$ matrix\footnote{Using the fact that momentum blocks $e^{\mathcal{A}_0(p)}$ and $e^{\mathcal{A}_1(p)}$ of different momentum automatically commute.}
\begin{equation}\label{eq:TM-block}
  t(p)=e^{K_1\mathcal{A}_0(p)}\,e^{K_2\mathcal{A}_1(p)} =\big(\!\cosh\nu_1+\sinh\nu_1\,\tau^3\big) \big(\!\cosh\nu_2+\sinh\nu_2\,(\cos p\,\tau^3\!+\sin p\,\tau^2)\big),
\end{equation}
with the blocks \eqref{e24} and
\begin{equation}\label{eq:TM-beta}
  \nu_i\equiv\tfrac{\sqrt{\alpha}}{2}\,K_i ,\qquad\text{i.e.}\quad \nu_1=2K_v^*,\quad \nu_2=2K_h\qq{and} \alpha=16.
\end{equation}
Since $\det t(p)=1$, its eigenvalues are $e^{\pm\varepsilon(p)}$, where
\begin{equation}\label{eq:TM-lattice}
  \cosh\varepsilon(p)=\cosh\nu_1\cosh\nu_2+\cos p\,\sinh\nu_1\sinh\nu_2
\end{equation}
is Onsager's dispersion relation~\cite{Onsager:1943jn,Kaufman:1949ks,Schultz:1964fv}.\footnote{Onsager's original expression has $-\cos p$. The difference is the sign of $A_0$ in \eqref{e.ising_ham}, which is undone by the conjugation with $U$ in~\eqref{eq:TM-Ising} and amounts to $p\to\pi-p$. In the conventions used here the band minimum sits at $p=\pi$.} Diagonalising $t(p)$ defines fermionic quasiparticles $\eta_p$. In terms of them the transfer matrix becomes
\begin{equation}\label{eq:TM-diag}
  T_{\rm Ising}\simeq(2\sinh2K_v)^{N/2}\exp\Big(-\sum_p\varepsilon(p) \big(\eta_p^\dagger\eta_p-\tfrac12\big)\Big),
\end{equation}
up to the conjugation by $U$ and the usual separation into fermion-parity sectors.\footnote{For periodic spins, the Jordan-Wigner fermions are antiperiodic in the even-parity sector, $p\in\{\pi(2k-1)/N\}$, and periodic in the odd one, $p\in\{2\pi k/N\}$. This affects only finite-size corrections.} All eigenvalues of $T$ follow: the largest one, $\Lambda_{\max}=(2\sinh2K_v)^{N/2}\exp\big(\tfrac12\sum_p\varepsilon(p)\big)$, corresponds to no quasiparticles, and every quasiparticle of momentum $p$ lowers an eigenvalue by the factor $e^{-\varepsilon(p)}$.

\paragraph{Reading the spectrum:}
Each feature of the spectrum has a direct physical meaning. Since one application of $T$ advances the lattice by one row, $T$ plays the role of a Euclidean time evolution, and $\varepsilon(p)$ is the energy of a fermionic excitation of momentum $p$ in units of the lattice spacing.
\begin{itemize}
    \item \emph{Free energy:} For $M\to\infty$ the trace~\eqref{eq:TM-ZtrT} is dominated by $\Lambda_{\max}$, and the free energy per site is the integral of the dispersion over the Brillouin zone,
    \begin{equation}\label{eq:TM-free-energy}
        -\beta f=\lim_{N\to\infty}\frac1N\ln\Lambda_{\max}=\tfrac12\ln(2\sinh2K_v)+\frac{1}{2\pi}\int_0^{\pi}\varepsilon(p)\,\dd p .
    \end{equation}
    \item \emph{Gap and correlation length along the columns:} The smallest excitation energy
    \begin{equation}\label{eq:TM-gap}
        \varepsilon_{\min}=\varepsilon(\pi)=|\nu_1-\nu_2|=2|K_v^*-K_h|,
    \end{equation}
    is the gap. Correlations along a column decay as $e^{-l/\xi_\parallel}$ where $l\to\infty$ is the number of rows separating the two spins and $\xi_\parallel^{-1}=\varepsilon_{\min}$ in the disordered phase (and $2\varepsilon_{\min}$ for the connected correlator in the ordered phase)~\cite{McCoy:1973,Baxter:1982zz}.
    \item \emph{Complex momenta and correlations along the rows:} The dispersion~\eqref{eq:TM-lattice} can be continued to complex momenta, $p=\pi+i\kappa$ or $p=i\kappa$. Such modes are not part of the spectrum of the periodic chain. They describe evanescent, exponentially decaying modes, and their most important role is to control the spatial decay of correlations. Correlations along a row decay as $e^{-l/\xi_\perp}$, where $l\to\infty$ is the number of columns separating the two spins and $\xi_\perp^{-1}=\kappa_*$ is set by the zero of the dispersion at complex momentum
    \begin{equation}\label{eq:TM-kappa}
        \varepsilon(\pi+i\kappa_*)=0\quad\Longleftrightarrow\quad\cosh\kappa_*=1+\frac{\cosh(\nu_1-\nu_2)-1}{\sinh\nu_1\sinh\nu_2},
    \end{equation}
    which gives $\kappa_*=2|K_v-K_h^*|$. For isotropic couplings $\kappa_*=\varepsilon_{\min}$, as required by the lattice symmetry.
    \item \emph{Top of the band:} The largest energy, $\varepsilon(0)=\nu_1+\nu_2$, is a lattice-scale (non-universal) feature: it describes the most rapidly decaying excitations.
    \item \emph{Criticality:} The gap closes at the self-dual point $\nu_1=\nu_2$. In terms of the Ising couplings this reads $K_h=K_v^*$, or equivalently $\sinh2K_h\sinh2K_v=1$. This is the Ising phase transition, at which both correlation lengths diverge. Near $p=\pi$ the dispersion becomes relativistic
    \begin{equation}\label{eq:TM-relativistic}
        \varepsilon^2\simeq(\nu_1-\nu_2)^2+\sinh\nu_1\sinh\nu_2\,(p-\pi)^2,
    \end{equation}
    i.e.\ a free Majorana fermion of mass $|\nu_1-\nu_2|$, which becomes massless (the $c=1/2$ Ising CFT) at the critical point.
    \item \emph{Kramers--Wannier duality:} The dispersion~\eqref{eq:TM-lattice} is symmetric under $\nu_1\leftrightarrow\nu_2$, i.e.\ $K_h\leftrightarrow K_v^*$~\cite{Kramers:1941kn}. This maps the ordered phase ($K_h>K_v^*$) to the disordered one ($K_h<K_v^*$) with the same spectrum, and fixes the critical point as the self-dual one. Algebraically it is the automorphism $A_0\leftrightarrow A_1$ of the Onsager algebra.
\end{itemize}

\paragraph{Hamiltonian limit and the Dolan-Grady charges:}
In the extremely anisotropic limit $K_1=\delta$, $K_2=\lambda\delta$ with $\delta\to0$, the transfer matrix becomes the Euclidean evolution generated by the Dolan-Grady Hamiltonian,
\begin{equation}\label{eq:TM-ham-limit}
  T(\delta,\lambda\delta)=\exp\big(\delta(A_0+\lambda A_1)+\mathcal{O}(\delta^2)\big),\qquad\varepsilon(p)=\delta\,\omega(p)+\mathcal{O}(\delta^2),
\end{equation}
with $\omega(p)=2\sqrt{1+\lambda^2+2\lambda\cos p}$ the single-particle energies of the transverse-field Ising chain, i.e.\ the eigenvalues of $\mathcal{J}_0(p)$. The critical point $\nu_1=\nu_2$ becomes $\lambda=1$. All the Dolan-Grady charges $\mathcal{J}_m(p)=\cos(mp)\mathcal{J}_0(p)$ are diagonal in the same basis.

\begin{table}[t]
  \centering
  \renewcommand{\arraystretch}{1.25}
  \begin{tabular}{l|l}
    \textbf{Feature of the spectrum} & \textbf{Physical meaning}\\ \hline
    $\varepsilon(p)$ & energy of a fermionic excitation of momentum $p$\\
    $\int_0^\pi\varepsilon(p)\,\dd p$ & free energy, Eq.~\eqref{eq:TM-free-energy}\\
    $\varepsilon_{\min}=\varepsilon(\pi)=|\nu_1-\nu_2|$ & gap; inverse correlation length along columns\\
    zero at $p=\pi+i\kappa_*$ & inverse correlation length along rows\\
    $\varepsilon(0)=\nu_1+\nu_2$ & top of the band (lattice scale)\\
    $\nu_1=\nu_2$ & critical point; massless Majorana fermion\\
    $\nu_1\leftrightarrow\nu_2$ & Kramers--Wannier duality, ordered $\leftrightarrow$ disordered\\
    $K_{1,2}\to0$, $K_2/K_1=\lambda$ & Hamiltonian limit, transverse-field Ising chain\\
  \end{tabular}
  \caption{Features of the Ising transfer-matrix spectrum and their meaning.}
  \label{tab:TM-lattice}
\end{table}

We summarise these points in Table~\ref{tab:TM-lattice}. The key structural fact for what follows is that the entire problem reduces to the study of the single $SL(2)$ matrix $t(p)$, labelled by a point $p$ of the base. This is exactly the fibred structure that, according to Section~\ref{s.resolution}, the gravitational realisation shares.

\subsection{The Transfer Matrix in Gravity}\label{sec:TM-gravity}

Under the map \eqref{e.gagadefi} the transfer matrix~\eqref{eq:TM-def} becomes
\begin{equation}\label{eq:TM-grav-def}
  T(K_1,K_2)=e^{K_1\nabla_u}\,e^{K_2\nabla_v},
\end{equation}
an operator on vector fields. We take $u$ and $v$ to be commuting Killing vectors and focus on cases with local fibre algebra $\mathfrak{sl}(2,\mathbb{R})$, as were the examples discussed in the previous sections. Recall that every covariant derivative splits as $\nabla_k=\mathcal{L}_k+(\nabla k)$: a Lie derivative, which moves the base point, and the endomorphism $(\nabla k)$, which acts pointwise on the fibre $T_zM$. For commuting Killing vectors these pieces decouple. Indeed $\mathcal{L}_u(\nabla v)=(\nabla[u,v]_{\mathcal{L}})=0$ and $\mathcal{L}_u(\nabla u)=0$, so the Lie derivatives commute with $(\nabla u)$, $(\nabla v)$ and with each other, while $[(\nabla u),(\nabla v)]=R(u,v)$. Consequently
\begin{equation}\label{eq:TM-factor}
  T(K_1,K_2)
  =\underbrace{e^{K_1\mathcal{L}_u+K_2\mathcal{L}_v}}_{\Phi^*}\,\,\times\,\,
   \underbrace{e^{K_1(\nabla u)}\,e^{K_2(\nabla v)}}_{V} .
\end{equation}
This is the gravitational version of the block decomposition of Section~\ref{sec:TM-lattice}. The first factor is the pullback $\Phi^*$ by the isometry 
\begin{equation}\label{eq:isosio}
\Phi=\exp(K_1u+K_2v),    
\end{equation}
which moves points along the 2-dimensional orbits of the isometry group generated by $u$ and $v$. The second factor, $V(z)\in SO(1,2)_z$, is a local Lorentz transformation of the tangent space, in the local Lorentz fibre $\mathfrak{so}(1,2)_z$ of Section~\ref{s.resolution}. Just as $T$ commutes with any function of the lattice momentum $p$, the gravitational $T$ commutes with multiplication by any function of $\Xi$, since $\Xi$ is constant along the orbits. The scalar $\Xi$ thus plays the role of a conserved momentum label, and each orbit $\Sigma_\Xi$ is the analogue of a fixed-momentum block.

\paragraph{Geometric meaning: parallel transport.}
The operator $e^{s\nabla_u}$ parallel-transports a vector by a parameter distance $s$ along the integral curve of $u$. The transfer matrix~\eqref{eq:TM-grav-def} therefore parallel-transports vectors along an L-shaped path: a step $K_1$ along $u$ followed by a step $K_2$ along $v$. The isometry $\Phi$ records where the path ends, and $V(z)$ records the Lorentz transformation that a vector picks up along the way. Taking the two steps in the opposite order and comparing closes the path into a rectangle and the result is the holonomy around it
\begin{equation}\label{eq:TM-holonomy}
  e^{-K_1(\nabla u)}\,e^{-K_2(\nabla v)}\,e^{K_1(\nabla u)}\,e^{K_2(\nabla v)}
  =\exp\!\big(K_1K_2\,R(u,v)+\dots\big).
\end{equation}
This corresponds to the fact that the non-commutativity of the Onsager generators $[A,B]=R(u,v)$ (cf.~\eqref{e35}), is the infinitesimal holonomy of the Levi-Civita connection. The full transfer matrix is its finite, group-level version. In the Hamiltonian limit~\eqref{eq:TM-ham-limit} with $\lambda=1$
\begin{equation}
  T(\delta,\delta)=\exp\!\big(\delta J_0+\tfrac12\delta^2R(u,v)+\mathcal{O}(\delta^3)\big),
\end{equation}
i.e.\ $J_0=\nabla_w$ generates infinitesimal parallel transport along $w=u+v$, and the first correction is the curvature flux through the infinitesimal triangle with legs along $u$ and $v$ and hypotenuse along $w$.

\paragraph{Diagonalisation and spectrum:}
Within the algebra, the Dolan-Grady relations imply $(\nabla u)^3\allowbreak=\alpha(\nabla u)$ and $(\nabla v)^3=\alpha(\nabla v)$, so the exponentials in $V$ truncate,
\begin{equation}\label{eq:TM-exp-closed}
  e^{K(\nabla u)}=1+\frac{\sinh(K\sqrt\alpha)}{\sqrt\alpha}\,(\nabla u)+\frac{\cosh(K\sqrt\alpha)-1}{\alpha}\,(\nabla u)^2.
\end{equation}
To compute $V(z)$ as an explicit $3\times3$ matrix, note that $(\nabla u)$ and $(\nabla v)$ span a two-dimensional subspace of $\mathfrak{so}(1,2)_z\simeq\mathfrak{sl}(2,\mathbb{R})$, characterised by their norms (equal, by the Dolan-Grady relations) and their relative ``angle'' $\operatorname{tr}[(\nabla u)(\nabla v)]/\operatorname{tr}[(\nabla u)^2]$. The latter is precisely the spectral parameter $\Xi$ of \eqref{e.spectral_x}, which can also be read off from the first two charges as
\begin{equation}\label{eq:TM-rho}
  \Xi=\tfrac12\rho-1,\qquad
  \rho\equiv\frac{J_2-J_0}{J_1-J_0}=\frac{P_2(\Xi)}{P_1(\Xi)} .
\end{equation}
To compute the spectrum of $V(z)$ the approach is to lift $V(z)$ to the 2-dimensional representation of $\mathfrak{sl}(2,\mathbb{R})$ and take the trace. First write $\mathbf{a}\equiv(\nabla u)|_z$ and $\mathbf{b}\equiv(\nabla v)|_z$. By the Dolan-Grady relations, $\mathbf{a}^3=\alpha \mathbf{a}$ and $\mathbf{b}^3=\alpha \mathbf{b}$, so both have eigenvalues $0,\pm\sqrt\alpha$ on $T_zM$ and $\operatorname{tr}\mathbf{a}^2=\operatorname{tr}\mathbf{b}^2=2\alpha$. Under $\mathfrak{so}(1,2)_z\simeq\mathfrak{sl}(2,\mathbb{R})$, let $\hat a$ and $\hat b$ denote the images of $\mathbf{a}$ and $\mathbf{b}$ in the two-dimensional (spin one-half) representation. The eigenvalues of an element in the spin-one representation are twice those in the spin one-half one, so $\hat a$ and $\hat b$ have eigenvalues $\pm\sqrt\alpha/2$, i.e.
\begin{equation}\label{eq:TM-lift}
  \hat a=\tfrac{\sqrt\alpha}{2}\,n_a,\qquad \hat b=\tfrac{\sqrt\alpha}{2}\,n_b,\qquad n_a^2=n_b^2=\mathbf{1}.
\end{equation}
As in~\eqref{eq:TM-exp-closed}, the exponentials truncate
\begin{equation}\label{eq:TM-half-exp}
  e^{K_1\hat a}=\cosh\nu_1+\sinh\nu_1\,n_a\,,\qquad
  e^{K_2\hat b}=\cosh\nu_2+\sinh\nu_2\,n_b\,,\qquad
  \nu_i=\tfrac{\sqrt\alpha}{2}K_i \,.
\end{equation}
Their product $\hat V(z)=e^{K_1\hat a}e^{K_2\hat b}$ lies in $SL(2,\mathbb{R})$, so its eigenvalues are $e^{\pm\varepsilon}$ with $\cosh\varepsilon=\tfrac12\operatorname{tr}\hat V$. Since $n_a$ and $n_b$ are traceless
\begin{equation}\label{eq:TM-half-trace}
  \tfrac12\operatorname{tr}\hat V=\cosh\nu_1\cosh\nu_2+\tfrac12\operatorname{tr}(n_an_b)\,\sinh\nu_1\sinh\nu_2 \,,
\end{equation}
where
\begin{equation}\label{eq:TM-x-trace}
  \tfrac12\operatorname{tr}(n_an_b)=\frac{\operatorname{tr}(\hat a\hat b)}{\operatorname{tr}(\hat a^2)}=\frac{\operatorname{tr}(\mathbf{ab})}{\operatorname{tr}(\mathbf{a}^2)}
  =\Xi=\tfrac12\rho-1\,.
\end{equation}
In the second equality we used that the ratio $\operatorname{tr}(\hat a\hat b)/\operatorname{tr}(\hat a^2)$ is the same in every representation. Finally, $V(z)$ is the image of $\hat V(z)$ in the spin-one representation (the defining representation of $\mathfrak{sl}(2,\mathbb{R})$), i.e.\ the symmetric square of the spin one-half one. Its eigenvalues are therefore squares of those of $\hat{V}(z)$. Altogether, $V(z)$ has eigenvalues $1$ and $e^{\pm2\varepsilon(z)}$ with
\begin{equation}\label{eq:TM-grav-eps}
  \cosh\varepsilon=\cosh\nu_1\cosh\nu_2+\big(\tfrac12\rho-1\big)\sinh\nu_1\sinh\nu_2\,,\qquad \nu_i=\tfrac{\sqrt\alpha}{2}K_i \,,
\end{equation}
which is the precise analogue of the Onsager's relation~\eqref{eq:TM-lattice} with
\begin{equation}\label{eq:TM-dictionary}
  \cos p\;\longleftrightarrow\;\Xi\,.
\end{equation}
For the AdS$_3$ example (see Sec.~\ref{ss.AdS3}) with $\alpha=1$ one has $\rho=2(1-\chi)$ with $\chi=u\cdot v/L^2$ (and $\rho=2(1+\chi)$ for dS$_3$),\footnote{For the black brane of Section~\ref{ss.bb} the same construction applies with $(\nabla u)\to cA_T+sA_X$, $(\nabla v)\to cA_T-sA_X$, and $\tfrac12\rho=2c^2\omega_T^2/\alpha$.} hence
\begin{equation}\label{eq:TM-grav-AdS}
  \cosh\varepsilon(z)=\cosh\nu_1\cosh\nu_2-\chi(z)\,\sinh\nu_1\sinh\nu_2\,.
\end{equation}

It remains to diagonalise $T$ itself. This works in the same way as on the lattice, and it is simplest in coordinates adapted to the Onsager pair. Since $u$ and $v$ commute and are linearly independent, one can choose coordinates $(s_1,s_2,\vartheta)$ with
\begin{equation}\label{eq:TM-adapted}
    u=\partial_{s_1}\,,\qquad v=\partial_{s_2}\,,
\end{equation}
so that $s_{1,2}$ are the flow parameters of $u$ and $v$, and the orbits $\Sigma_\Xi$ are the surfaces $\vartheta=\text{const}$. For the dilatation solution \eqref{e.rania}--\eqref{e.goodexample}, for instance, one can take $x^+=e^{2s_1}$, $x^-=e^{2s_2}$ and $z=\vartheta\,e^{s_1+s_2}$, which gives the spectral parameter $\Xi=2/\vartheta^2-1$. Since $u$ and $v$ are Killing vectors, the metric components in these coordinates depend on $\vartheta$ only. Two simplifications follow. First, $(\mathcal{L}_uq)^i=\partial_{s_1}q^i$ and $(\mathcal{L}_vq)^i=\partial_{s_2}q^i$, so the isometry part of \eqref{eq:TM-factor} simply shifts the flow parameters. Second, the matrices $(\nabla u)^i{}_j=\Gamma^i{}_{js_1}$ and $(\nabla v)^i{}_j=\Gamma^i{}_{js_2}$, and hence $V$, depend only on $\vartheta$, i.e.\ only on the orbit. As such, we can equivalently label the matrix $V$ by the spectral parameter $\Xi$. Altogether, the transfer matrix acts on the components of a vector field $q$ as
\begin{equation}\label{eq:TM-components}
    (Tq)^i(s_1,s_2,\vartheta)=V^i{}_j(\Xi)\,q^j(s_1+K_1,\,s_2+K_2,\,\vartheta),
\end{equation}
i.e.\ as a shift along the orbit times a $3\times3$ matrix that is constant on the orbit. Since $T$ does not act on $\vartheta$, each orbit can be treated separately, just like each momentum block on the lattice. The shift is diagonalised by plane waves and the matrix by its eigenvectors, $V(\Xi)\,n_\lambda=\lambda\,n_\lambda$, so that
\begin{equation}\label{eq:TM-eigen}
    q^i=e^{i(k_1s_1+k_2s_2)}\,n_\lambda^i\quad\Longrightarrow\quad Tq=e^{i(k_1K_1+k_2K_2)}\,\lambda\,q,\qquad \lambda\in\big\{1,\,e^{2\varepsilon(\Xi)},\,e^{-2\varepsilon(\Xi)}\big\}.
\end{equation}
The plane-wave factor has no counterpart on the lattice, where $T$ does not move the sites of the chain. However, as we will show below on a concrete example, this part may naturally drop out. For rotating BTZ the shift by $(K_1,K_2)$ is the identification $\varphi\to\varphi+2\pi$, single-valuedness requires $k_1K_1+k_2K_2\in2\pi\mathbb{Z}$, and only $V(\Xi)$ remains. The eigenvectors of $V(\Xi)$ take over the role of the Bogoliubov transformation, which on the lattice rotates $\Psi_p$ into the eigenbasis of $t(p)$ and defines the quasiparticles $\eta_p\,$. 

Concretely, for $|\Xi|<1$, Eq.~\eqref{eq:TM-grav-eps} gives $\cosh\varepsilon>1$, i.e.\ a real $\varepsilon>0$, and $V(\Xi)$ is a Lorentz boost of the tangent space with rapidity $2\varepsilon(\Xi)$. In a suitable orthonormal basis $(f_0,f_1,f_2)$ of $T_zM$, with $f_0$ timelike, it reads
\begin{equation}\label{eq:TM-V-boost}
    V(\Xi)=\begin{pmatrix}\cosh2\varepsilon(\Xi)&\sinh2\varepsilon(\Xi)&0\\ \sinh2\varepsilon(\Xi)&\cosh2\varepsilon(\Xi)&0\\0&0&1\end{pmatrix}.
\end{equation}
Its eigenvectors are the two null vectors $\ell_\pm=f_0\pm f_1$, with $V\ell_\pm=e^{\pm2\varepsilon}\ell_\pm$, and the spacelike vector $f_2$, with $Vf_2=f_2$. Expanding a vector field in the frame $(\ell_+,\ell_-,f_2)$ is thus the analogue of expanding the lattice fermions in quasiparticle modes.

The dictionary~\eqref{eq:TM-dictionary} also has a transparent geometric meaning. Real lattice momenta, $|\cos p|<1$, therefore correspond to orbits on which the induced metric is Euclidean (spacelike orbits). The band edges $\cos p=\pm1$ correspond to null orbits, and complex momenta to timelike orbits.

\subsection{The Black Hole Dictionary}\label{ss.BTZT}

The dilatation solution of AdS$_3$ \eqref{e.rania}--\eqref{e.goodexample}, $u=2\zeta_0$, $v=2\xi_0$, $\alpha=1$, provides the cleanest application. The isometry $\Phi$ in~\eqref{eq:isosio} acts in the Poincar\'e patch \eqref{e.pmmetrikka} as
\begin{equation}\label{eq:TM-Phi}
  \Phi:\ (x^+,x^-,z)\;\mapsto\;\big(e^{2K_1}x^+,\;e^{2K_2}x^-,\;e^{K_1+K_2}z\big).
\end{equation}
This is precisely the identification map by which the rotating BTZ black hole is obtained as a quotient of AdS$_3$~\cite{Banados:1992wn,Banados:1992gq,Carlip:1995qv}. Concretely, the rotating BTZ metric\footnote{For $r_-=0$, the coordinate change $r=L^2/z$, $\varphi=x/L$ maps \eqref{eq:TM-BTZ-metric} to the $d=2$ black brane (non-rotating BTZ) \eqref{e.bbg} of Section~\ref{ss.bb} with $z_h=L^2/r_+$ and periodic $x\sim x+2\pi L$. The pair \eqref{eq:TM-BTZ-uv} then becomes the $d=2$ solution of Section~\ref{ss.bb} rescaled by two ($\alpha=1/4\to1$) and with $v\to-v$. The flip $v\to-v$ preserves the Dolan-Grady relations but exchanges $u+v\leftrightarrow u-v$, so here $w\propto\partial_x$ instead of $\partial_t$.}
\begin{equation}\label{eq:TM-BTZ-metric}
\begin{split}
  \dd s^2=-N^2\dd t^2+\frac{\dd r^2}{N^2}+r^2\big(\dd\varphi+N^\varphi \dd t\big)^2,\\
  N^2=\frac{(r^2-r_+^2)(r^2-r_-^2)}{L^2r^2},\quad N^\varphi=-\frac{r_+r_-}{Lr^2},
\end{split}
\end{equation}
is, for $r>r_+$,\footnote{With $r_+>|r_-|$, where the sign of $r_-$ encodes the sense of rotation, and the inner horizon lies at $r=|r_-|$.} the pullback of \eqref{e.pmmetrikka} under
\begin{equation}\label{eq:TM-embedding}
  x^\pm=\pm\sqrt{\frac{r^2-r_+^2}{r^2-r_-^2}}\;e^{(r_+\mp r_-)(\varphi\pm t/L)/L},\qquad z=\sqrt{\frac{r_+^2-r_-^2}{r^2-r_-^2}}\;e^{(r_+\varphi-r_-t/L)/L},
\end{equation}
and the periodicity $\varphi\sim\varphi+2\pi$ acts as~\eqref{eq:TM-Phi} with
\begin{equation}\label{eq:TM-BTZ-K}
  K_1=\frac{\pi(r_+-r_-)}{L}=2\pi^2L\,T_L,\qquad K_2=\frac{\pi(r_++r_-)}{L}=2\pi^2L\,T_R,
\end{equation}
where $T_{L,R}=(r_+\mp r_-)/(2\pi L^2)$ are the left and right temperatures of the black hole~\cite{Maldacena:1998bw}. In the rotating BTZ coordinates the Onsager pair and $\chi=-\Xi$ read
\begin{equation}\label{eq:TM-BTZ-uv}
  u=\frac{L\,(\partial_\varphi+L\,\partial_t)}{r_+-r_-},\qquad v=\frac{L\,(\partial_\varphi-L\,\partial_t)}{r_++r_-},\qquad\chi(r)=\frac{2r^2-r_+^2-r_-^2}{r_+^2-r_-^2},
\end{equation}
with $K_1u+K_2v=2\pi\,\partial_\varphi$. The orbits $\Sigma_\Xi$ are the surfaces of constant $r$.

Since $\Phi$ is the BTZ identification map itself, it acts trivially on fields living on the black hole. On BTZ the transfer matrix therefore reduces to its fibre part
\begin{equation}\label{eq:TM-BTZ-T}
  T\,q=V(\Xi)\,q,
\end{equation}
where $V(\Xi)$ is the Levi-Civita holonomy taken along the L-shaped loop of~\eqref{eq:TM-factor}. Inserting $\chi(r)$ into~\eqref{eq:TM-grav-AdS} gives
\begin{equation}\label{eq:TM-BTZ-eps}
  \cosh\varepsilon(r)=\cosh\frac{\pi r_-}{L}-\frac{r^2-r_+^2}{r_+^2-r_-^2}\left(\cosh\frac{\pi r_+}{L}-\cosh\frac{\pi r_-}{L}\right).
\end{equation}

\paragraph{Reading the BTZ spectrum:}
Each feature of the Ising spectrum of section~\ref{sec:TM-lattice} now acquires a geometric counterpart.
\begin{itemize}
    \item \emph{The Brillouin zone is the black-hole interior.} Since $\chi(r_+)=1$ and $\chi(|r_-|)=-1$, the dictionary~\eqref{eq:TM-dictionary} maps the Brillouin zone $p\in(0,\pi)$ onto the region between the inner and the outer horizon
    \begin{equation}\label{eq:TM-r-of-p}
        r^2(p)=r_+^2\sin^2\tfrac p2+r_-^2\cos^2\tfrac p2 .
    \end{equation}
    The momentum has a simple geometric meaning there. The curves of constant $(t,\varphi)$ are geodesics orthogonal to the orbits, and along them
    \begin{equation}\label{eq:TM-p-tau}
        p=\frac{2\tau}{L},
    \end{equation}
    where $\tau$ is the proper time elapsed since the inner horizon. The width $\pi$ of the Brillouin zone thus corresponds to the proper time $\pi L/2$ needed to cross the interior, which is independent of $r_\pm$, just as the width of the Brillouin zone is independent of the couplings. On this region, \eqref{eq:TM-BTZ-eps} coincides \emph{exactly} with the Ising dispersion~\eqref{eq:TM-lattice} at couplings $\nu_1=\pi^2L\,T_L$, $\nu_2=\pi^2L\,T_R$.
    \item \emph{Band edges are horizons.} The bottom of the band ($p=\pi$, the gap) lies on the outer horizon and the top ($p=0$) on the inner one
    \begin{equation}\label{eq:TM-band-edges}
        \varepsilon(r_+)=\frac{\pi|r_-|}{L}=\varepsilon_{\min},\qquad\varepsilon(|r_-|)=\frac{\pi r_+}{L}=\varepsilon(0).
    \end{equation}
    The inverse correlation length along the columns is therefore the holonomy exponent at the outer horizon.
    \item \emph{Complex momenta are the regions outside the interior.} For $r>r_+$ one finds $\chi=\cosh(2s/L)$, where $s$ is the proper distance from the outer horizon along the same geodesics, so that $p=\pi+2is/L$. Inside the inner horizon, $-\chi=\cosh(2s'/L)$ with $s'$ the proper distance from $|r_-|$, so $p=2is'/L$. This naturally extends~\eqref{eq:TM-p-tau}. The complexified momentum can thus be seen as the proper length of the radial geodesic in units of $L/2$. The zero~\eqref{eq:TM-kappa} that sets the correlation length along the rows lies at the radius $r_*>r_+$ where $V$ becomes unipotent, $\varepsilon(r_*)=0$, at proper distance $s_*=L\kappa_*/2$ from the horizon.
    \item \emph{Criticality is the non-rotating black hole.} The critical point $\nu_1=\nu_2$ corresponds to $T_L=T_R$, i.e.\ $r_-=0$ and vanishing angular momentum $J_{\rm BH}=2r_+r_-/L$, which is precisely the $d=2$ black brane of Section~\ref{ss.bb} with periodic $x$. The gap~\eqref{eq:TM-band-edges} closes, $r_*\to r_+$, and both correlation lengths diverge. Away from criticality, the Majorana mass is $|\nu_1-\nu_2|=\pi|r_-|/L=\pi|J_{\rm BH}|/(2r_+)$, i.e.\ it is set by the angular momentum.
    \item \emph{Phases and duality.} The ordered phase ($\nu_2>\nu_1$) corresponds to $T_R>T_L$, i.e.\ $r_->0$, and the disordered phase to $T_L>T_R$, i.e.\ $r_-<0$. Kramers--Wannier duality, $\nu_1\leftrightarrow\nu_2$, is the automorphism $A\leftrightarrow B$, which exchanges $u\leftrightarrow v$, $x^+\leftrightarrow x^-$ and $T_L\leftrightarrow T_R$ --  geometrically, it reverses the rotation, $J_{\rm BH}\to-J_{\rm BH}$ ($r_-\to-r_-$).
    \item \emph{Hamiltonian limit.} The anisotropic limit $K_{1,2}\to0$ with $K_2/K_1=\lambda$ corresponds to small black holes, $r_\pm\ll L$, with
    \begin{equation}
        \lambda=\frac{T_R}{T_L}=\frac{r_++r_-}{r_+-r_-}.
    \end{equation}
    In particular, the value $\lambda=1$ adopted in Section~\ref{s.gravity}, the critical point of the transverse-field Ising chain, is the non-rotating black hole. For the rotating black hole, restoring $\lambda=T_R/T_L$ turns $J_0$ into the covariant derivative along $\partial_\varphi$. see Appendix~\ref{a.lbd}.
\end{itemize}

The resulting dictionary is collected in Table~\ref{tab:TM-BTZ}. It refines the AdS$_3$ column of Table~\ref{tab:onsager_dictionary}. 
The spectral parameter $\Xi=-\chi$ of Section~\ref{s.resolution} is not just a local scalar. On the BTZ quotient it is a radial coordinate whose real range $-1\le \Xi\le1$ spans the black-hole interior, and the dressing polynomials $P_m(\Xi)=T_m(\Xi)-1$ are evaluated at the corresponding interior point. The fibrewise collapse of Section~\ref{s.resolution} has the same origin as the reduction of $T$ to $V$: at a fixed point everything takes place in a single $\mathfrak{sl}_2$ fibre, and the infinite structure is recovered only by letting the point move across the base.
\begin{table}[ht]
  \centering
  \renewcommand{\arraystretch}{1.3}
  \begin{tabular}{l|l}
    \textbf{Ising chain (lattice)} & \textbf{BTZ black hole (gravity)}\\ \hline
    couplings $\nu_1=2K_v^*$, $\nu_2=2K_h$ & temperatures $\nu_1=\pi^2L\,T_L$, $\nu_2=\pi^2L\,T_R$\\
    block $t(p)\in SL(2)$ on the spinor fibre & holonomy $V(z)\in SO(1,2)$ on $T_zM$\\
    momentum label $p$ (conserved by $T$) & orbit label $\Xi$ (conserved by $T$)\\
    Brillouin zone $0\le p\le\pi$ & interior $|r_-|\le r\le r_+$\\
    complex momenta $p=\pi+i\kappa$,\ $p=i\kappa$ & exterior $r>r_+$ and $r<|r_-|$\\
    dispersion: eigenvalues $e^{\pm\varepsilon}$ & eigenvalues of $V$: $1,\ e^{\pm2\varepsilon}$\\
    gap $\varepsilon(\pi)=|\nu_1-\nu_2|$ & outer horizon: $\varepsilon=\pi|r_-|/L$\\
    top of band $\varepsilon(0)=\nu_1+\nu_2$ & inner horizon: $\varepsilon=\pi r_+/L$\\
    row correlation length: zero at $\pi+i\kappa_*$ & radius $r_*$ where $V$ is unipotent\\
    critical point $\nu_1=\nu_2$ & non-rotating BTZ, $T_L=T_R$\\
    ordered / disordered phase & $T_R>T_L$ / $T_L>T_R$\\
    Kramers--Wannier duality & $J_{\rm BH}\to-J_{\rm BH}$\ \ ($T_L\leftrightarrow T_R$)\\
    Hamiltonian limit, $\lambda=K_2/K_1$ & small black hole, \ $\lambda=T_R/T_L$\\
    free energy $\frac{1}{2\pi}\int_0^\pi\varepsilon\,\dd p$ & $\frac{1}{\pi L}\int_0^{\pi L/2}\varepsilon\,\dd\tau$ across the interior\\
  \end{tabular}
  \caption{Structural dictionary between the Onsager transfer matrix of the Ising chain and the gravitational transfer matrix~\eqref{eq:TM-factor} of the AdS$_3$ dilatation solution on the BTZ quotient.}
  \label{tab:TM-BTZ}
\end{table}


\section{Discussion}\label{s.disc}

In this work we constructed a realization of the Onsager algebra in semi-classical gravity. We represented the Dolan-Grady pair by covariant derivatives, $A=\nabla_u$ and $B=\nabla_v$, acting on vector fields on a spacetime $(M,g)$. The Dolan-Grady relations then become the differential conditions \eqref{e.hard} on the triplet $(u,v,g)$. In the simplest setting, these take the form of the generalized Klein--Gordon equation \eqref{e.cat} for the Riemann tensor. Every solution comes with an infinite tower of mutually commuting operators $J_m$. Requiring $J_0=\nabla_{u+v}$ to be associated with a conserved quantity forces $w=u+v$ to be a Killing vector. The construction can be read in two ways. For a fixed metric, it is a set of equations for the vector fields $(u,v)$ that split a given isometry into a Dolan-Grady pair. As a joint system for $(u,v,g)$, it also constrains the background itself. In both readings, the lattice model and the curved spacetime appear as two distinct realizations of the same algebra. Our results point in two directions.

First, the construction offers a new way of organizing spacetime symmetries. The Dolan-Grady relations constrain how an isometry generator $J_0=\nabla_w$ can be split into the pair $(A,B)=(\nabla_u,\nabla_v)$. In the curved examples of Section~\ref{s.exmpls}, within the natural class of solutions, they force $u$ and $v$ to be Killing vectors themselves, and in AdS$_3$ the splitting is unique: it is the decomposition of $w$ into its left- and right-moving components (Appendix~\ref{a.killing}). The higher charges are built from $A$, $B$ and their commutators, so they remain inside the isometry subalgebra generated by $u$ and $v$. As we saw explicitly in Minkowski spacetime (Section~\ref{ss.mink}), such higher charges can produce more independent isometries, restricted by the rank of the subalgebra. Commuting sets of spacetime symmetries can thus be realized as (truncated) Onsager towers, the spacetime counterpart of the tower of conserved charges of an integrable spin chain. It would be interesting to understand which commuting sets arise in this way, and whether the higher-order realizations discussed below extend this organization to hidden symmetries generated by Killing tensors.

Second, and more importantly, the realization lets us relate properties of the lattice theory to those of the gravitational background, and of black holes in particular, in a consistent way. At first sight the gravitational tower seemed to collapse, since every higher charge takes the form $J_m=J_0+\big(T_m(\Xi)-1\big)\mathcal{M}$, cf.~\eqref{e.universal_collapse}. In Section~\ref{s.resolution} we showed that this collapse holds only over the ring of smooth functions. Over $\mathbb{C}$, which is the relevant notion for quantum operators, the charges remain linearly independent whenever the spectral parameter $\Xi$ is non-constant, as it is in all our curved examples (Proposition~\ref{prop.C_independence}). Exactly the same fibrewise collapse occurs on the lattice, where in each momentum block $\mathcal{J}_m(p)=T_m(\cos p)\,\mathcal{J}_0(p)$. Both realizations are therefore governed by evaluation representations of the same loop algebra. Under this correspondence, the Brillouin zone is replaced by spacetime, the pseudospin algebra by the local Lorentz algebra, and $\cos p$ by the spectral parameter $\Xi$ (Table~\ref{tab:onsager_dictionary}).

In Section~\ref{s.trans} we gave this structural correspondence a physical meaning through the transfer matrix. Its gravitational counterpart $e^{K_1\nabla_u}e^{K_2\nabla_v}$ factorizes into an isometry and a local Lorentz transformation. The Onsager commutator $[A,B]=R(u,v)$ becomes the infinitesimal holonomy of the Levi-Civita connection. The spectrum of the fibre part reproduces Onsager's dispersion relation exactly under $\cos p\leftrightarrow\Xi$ \eqref{eq:TM-dictionary}. The BTZ black hole is the quotient of AdS$_3$ by precisely this isometry. On it, the transfer matrix simplifies significantly and every feature of the Ising spectrum acquires a geometric counterpart (Table~\ref{tab:TM-BTZ}). The couplings are set by the left and right temperatures. The Brillouin zone is the region between the inner and outer horizons, with the band edges lying on the horizons. The critical point is the non-rotating black hole, and Kramers--Wannier duality reverses its angular momentum. The collapse of the tower, which initially looked like an obstruction, thus turns out to be the organizing principle of the correspondence.

Finally, we stress that the construction is not restricted to the examples studied here. We focused on maximally symmetric spacetimes and the black brane because they allow explicit solutions. For the same reason we assumed $[u,v]_{\mathcal{L}}=0$ and, except for the black brane, $(\nabla R)=0$. However, the map of Section~\ref{ss.construc} and the Dolan-Grady conditions \eqref{e.hard} are much more general. In particular, $g$ need not be a vacuum solution. One may equally consider a solution of the semi-classical Einstein equations $G_{\mu\nu}+\Lambda g_{\mu\nu}=8\pi G_N\langle T_{\mu\nu}\rangle$, which includes the backreaction of the quantum fields. Backgrounds with higher-curvature corrections are also allowed. The Onsager realization is then analyzed in the same steps: solve for $(u,v)$, check whether $J_0$ corresponds to an isometry, and study the resulting tower and its transfer matrix. The main difference is that the equations will generally have to be solved numerically.

In the rest of this section we discuss several generalizations of the construction and directions for future work.

\section*{Generalizations and Future Directions}

\paragraph{Spinning fields:} The discussion in the main part of this paper can be easily lifted to the formalism of Lie derivatives, instead of the covariant ones. This is because (as discussed in Sections~\ref{s.exmpls} and \ref{s.resolution}) in the examined examples each operator in the Onsager tower takes the form $J_m=J_0+P_m(\Xi)(\nabla w)$ of \eqref{e.universal_collapse} (see also Appendix~\ref{a.lbd}). Since $\mathcal{L}_w=\nabla_w-(\nabla w)$, one can trivially define a second tower $I_m\equiv J_m-(1+P_m(\Xi))(\nabla w)=J_m-T_m(\Xi)(\nabla w)=\mathcal{L}_w$, whose elements are the relevant symmetry generators once spinning fields are assumed.

\paragraph{Black hole thermodynamics:}
The dictionary established in Section~\ref{s.trans} is kinematical. It shows that the band structure of the Ising chain, its duality and its critical point have a natural home in the BTZ geometry, with the couplings set by the left and right temperatures. Whether it extends to dynamics is an interesting question for future work. Through~\eqref{eq:TM-p-tau}, the Ising free energy~\eqref{eq:TM-free-energy} becomes a proper-time average of the holonomy exponent along a geodesic crossing the black-hole interior
\begin{equation}
    \frac{1}{2\pi}\int_0^\pi\varepsilon(p)\,\dd p =\frac{1}{\pi L}\int_0^{\pi L/2}\varepsilon(\tau)\,\dd\tau .
\end{equation}
Whether this quantity, or the correlation lengths of~\eqref{eq:TM-band-edges}, can be related to the thermodynamics of the black hole (its entropy and temperatures) is an open question. We leave a closer examination of the black hole properties and thermodynamics and its generalization to more complicated black holes to future investigation.

\paragraph{Complex momenta and the black-hole interior:} The dictionary of Section~\ref{s.trans} identifies $-\tfrac{iL}{2}(p-\pi)$ with the proper length along the radial geodesic measured from the outer horizon: it is real outside the black hole and acquires an imaginary part only while crossing the interior, so that the width of the Brillouin zone corresponds to the horizon-to-horizon proper time $\pi L/2$. Complexified geodesic lengths of this kind are a standard holographic probe of the black-hole interior~\cite{Fidkowski:2003nf,Festuccia:2005pi}, and for black holes with an inner horizon the horizon-to-horizon time is what thermal one-point functions extract~\cite{Grinberg:2020fdj}. In higher dimensions the same structure underlies the \textit{bouncing singularities} of thermal correlators~\cite{Ceplak:2024bja,Ceplak:2025dds,Grozdanov:2026cut}. It would therefore be interesting to extend the transfer matrix analysis of Section~\ref{s.trans} to the black brane of Section~\ref{s.exmpls} with $d\ge 3$ and test whether the complex lattice momenta captures these features.

\paragraph{QFT Content:} 
The realization of the Dolan-Grady construction in gravity presented in this paper does not completely fix the theory content even after specifying the triplet $(u,v,g)$. It only fixes the background and makes sure that the QFT admits a tower of mutually commuting operators starting with $J_0$, which, by construction, is require to be associated to a conserved quantity of the theory. This, however, does constraint the concrete form of the field-part of the theory only indirectly. In a sense, our construction therefore applies generally to almost any \textit{generic} QFT on a curved spacetime. The discussion of the examples where one fixes \textit{both} -- the background and matter content -- is left for future studies. In particular, it would be interesting to directly include the internal symmetry algebra of a QFT in the construction of the Onsager generators. Such construction would be -- unlike the isometry algebra studied in this paper -- intrinsically dependent on the specific QFT content. This comes with many immediate technical and conceptual difficulties, but would allow one to make more concrete map between various aspects of the lattice models and the QFTs on curved spacetime.

\paragraph{Higher Order Operators:}

Throughout this paper the Dolan-Grady pair was realized by first-order operators, $A=\nabla_u$ and $B=\nabla_v$. This choice is what ties the construction to isometries. A natural next step is to take $A$ and $B$ of higher order. The most prominent candidates are second-order operators of Laplace type, such as $\nabla^\mu\nabla_\mu$ acting on vector fields or the d'Alembertian $\Box$ on scalars. Second-order operators would also extend the construction beyond isometries. On scalars, operators $\nabla_\mu K^{\mu\nu}\nabla_\nu$ built from a Killing tensor $K^{\mu\nu}$ commute with $\Box$ in spacetimes such as Kerr~\cite{Carter:1968rr,Carter:1977pq}. The price is that the Dolan-Grady relations no longer reduce to a curvature condition as simple as \eqref{e.cat}, e.g.~the two sides of \eqref{e.DG1} have different orders. We leave this analysis to future work.

\paragraph{Quantum gravity:}
Finally, in \cite{bordemann2001solutions} it was found that for locally symmetric spacetimes the Riemann tensor itself solves the classical Yang--Baxter equation, so it can be viewed as a classical $r$-matrix. They then constructed quantum $R$-matrices whose classical limit is the curvature. In our construction the curvature plays a similar role. It is the commutator of the two Onsager generators, and its finite version, the holonomy, is the gravitational transfer matrix. It would therefore be interesting to combine the two approaches. One could then ask what happens to the Onsager tower, the transfer matrix and the black hole dictionary when the classical curvature is replaced by its quantum counterpart in the sense of \cite{bordemann2001solutions}. If such a quantum version of the local geometry has a physical meaning, this could offer a simple algebraic route beyond the semi-classical setting of this paper and towards quantum gravity. We hope that the correspondence developed here, which puts lattice integrability and curved spacetime geometry on the same algebraic footing, will help to make such discussion precise.


\section*{Acknowledgements}

We are very grateful to Marius de Leeuw for useful discussion and comments on the draft. M.B.~is supported by ERC-2022-CoG-FAIM 101088193. S.V.~is supported by the Marie Skłodowska-Curie Actions programme GA-101177446 and the Slovenian Research and Innovation Agency (ARIS), contract number 5110-18/2025-5. All ideas, results and conclusions presented in this paper were done by the authors themselves, with the core idea pre-dating the current LLM era. In the process of creating this paper, Claude Opus 5.5 was used exclusively for proofreading, checking of computations, and helping with editing the text. Any potential mistake appearing in this article is of purely organic origin.


\appendix
    
\section{Recovering the coupling \texorpdfstring{$\lambda$}{lambda}}\label{a.lbd}

Throughout Sections~\ref{s.gravity}--\ref{s.trans} we set the coupling of the Dolan-Grady Hamiltonian \eqref{model} to $\lambda=1$. Restoring it is straightforward, because $\lambda$ does not enter the Dolan-Grady relations \eqref{e.DG1}--\eqref{e.DG2} and all conditions on the triplet $(u,v,g)$, and hence all backgrounds and solutions of Section~\ref{s.exmpls} remain unchanged. The coupling only enters  through
\begin{equation}\label{e.J0_lambda}
    J_0=\nabla_u+\lambda\nabla_v=\nabla_w,\qquad w\equiv u+\lambda v ,
\end{equation}
and through the higher charges \eqref{charges0}. 

The general structure is most transparent in the curved examples, where $[u,v]_{\mathcal L}=0$. The covariant derivatives split as $\nabla_u=\mathcal{L}_u+\mathbf{a}$, $\nabla_v=\mathcal{L}_v+\mathbf{b}$, where $\mathbf{a},\mathbf{b}$ are zeroth-order endomorphisms (for $u,v$ Killing $\mathbf{a}=(\nabla u)$ and $\mathbf{b}=(\nabla v)$, for the black brane $\mathcal{L}_u=c\,\mathcal{L}_{\partial_t}+s(z)\,\mathcal{L}_{\partial_x}$), while the first-order parts $\mathcal{L}_u,\mathcal{L}_v$ commute with each other and with $\mathbf{a},\mathbf{b}$. The commutators in \eqref{onsager} only see $\mathbf{a}$ and $\mathbf{b}$, so $A_{2k}=\mathcal{L}_u+\mathbf{a}_{2k}$ and $A_{2k+1}=\mathcal{L}_v+\mathbf{a}_{2k+1}$, where the $\mathbf{a}_m$ act fibrewise in the evaluation representation with spectral parameter $\Xi=\operatorname{tr}(\mathbf{ab})/\operatorname{tr}(\mathbf{a}^2)$ of \eqref{e.spectral_x}. The charges \eqref{charges0} then take the form
\begin{equation}\label{e.Jm_lambda}
    J_m=\mathcal{L}_{w_m}+T_m(\Xi)\,(\mathbf{a}+\lambda \mathbf{b}),\qquad w_m=\begin{cases} w=u+\lambda v, & m\ \text{even},\\ \widetilde w\equiv\lambda u+v, & m\ \text{odd},\end{cases}
\end{equation}
with $\mathcal{L}_w\equiv\mathcal{L}_u+\lambda\mathcal{L}_v$, $\mathcal{L}_{\widetilde w}\equiv\lambda\mathcal{L}_u+\mathcal{L}_v$, and $T_m$ the Chebyshev polynomials of \eqref{e.Jm_chebyshev}. The spectral parameter does not depend on $\lambda$ ($\Xi=-\chi$ for AdS$_3$, $\Xi=\chi$ for dS$_3$, and $\Xi=2c^2\omega_T^2/\alpha-1$ for the black brane). For $\lambda=1$ one has $\widetilde w=w$, and \eqref{e.Jm_lambda} reduces to $J_m=J_0+(T_m(\Xi)-1)(\nabla w)$, which is the collapse \eqref{e.universal_collapse} of Section~\ref{s.exmpls}. In particular, $I_m\equiv J_m-T_m(\Xi)(\nabla w)=\mathcal{L}_w$ for all $m$, which is the explicit form of the Lie-derivative tower discussed above. Restoring $\lambda$ has the following consequences:
\begin{itemize}
    \item \emph{More isometries can play the role of $J_0$.} In AdS$_3$ \ref{ss.AdS3}, any Killing vector $w=w_L+w_R$ whose chiral components have non-zero norms of the same sign can be written as \eqref{e.J0_lambda}, with $u=w_L$, $v=w_R/\lambda$ and
    \begin{equation}
        \lambda^2=\frac{w_R^2}{w_L^2}.
    \end{equation}
    The choice $\lambda=1$ restricts $J_0$ to Killing vectors with $w_L^2=w_R^2$, such as the dilatation \eqref{e.goodexample} or the global energy $E$. General $\lambda$ also admits for example rotating Hamiltonians $E+\Omega S$, where $S$ is the global angular momentum, with $\lambda=(1-\Omega)/(1+\Omega)$. Notably, for the rotating BTZ black hole of Section~\ref{ss.BTZT}, $\lambda=T_R/T_L$ gives $w=u+\lambda v=2L\,\partial_\varphi/(r_+-r_-)$ by \eqref{eq:TM-BTZ-uv}.
    \item \emph{The tower splits by parity.} For $\lambda\neq\pm1$, the odd charges have the principal vector field $\widetilde w=\lambda u+v\neq w$, which is again Killing whenever $u$ and $v$ are. The tower generated from $J_0$ then contains two independent commuting isometries, $w$ and $\widetilde w$ (equivalently $u$ and $v$), instead of one, and the Lie-derivative tower $I_m=\mathcal{L}_{w_m}$ alternates between $\mathcal{L}_w$ and $\mathcal{L}_{\widetilde w}$. In the dilatation example of Section~\ref{ss.AdS3}, for instance, $w,\widetilde w=(1+\lambda)(t\partial_t+x\partial_x+z\partial_z)\pm(1-\lambda)(x\partial_t+t\partial_x)$ are two different combinations of the dilatation and a boost. From the point of view of generating commuting Killing vectors, $\lambda=1$ is thus the degenerate point at which the second isometry is invisible.
    \item \emph{Collapse and its resolution.} Since $J_m=J_{[m]}+\big(T_m(\Xi)-T_{[m]}(\Xi)\big)(\mathbf{a}+\lambda \mathbf{b})$ with $[m]\equiv m \bmod 2$, the tower collapses over $C^\infty(M)$ onto $\mathrm{span}\{J_0,J_1,\mathbf{a}+\lambda \mathbf{b}\}$ for $\lambda\neq\pm1$, rather than onto $\mathrm{span}\{J_0,\mathcal{M}\}$. Proposition~\ref{prop.C_independence} continues to hold for every $\lambda\neq0$: the vanishing of the principal symbol of $\sum_m c_mJ_m$ removes the first-order parts, leaving $\big(\sum_m c_mT_m(\Xi)\big)(\mathbf{a}+\lambda \mathbf{b})=0$, and the Chebyshev polynomials are linearly independent.
    \item \emph{Unchanged structures.} The transfer matrix $T(K_1,K_2)=e^{K_1\nabla_u}e^{K_2\nabla_v}$ of Section~\ref{s.trans} does not involve $\lambda$, which only appears as the ratio $K_2/K_1$ in its Hamiltonian limit. The spectral parameter, the dictionary \eqref{eq:TM-dictionary} and the Chebyshev dressing are also $\lambda$-independent, as only the vector fields $w,\widetilde w$ and the endomorphism $\mathbf{a}+\lambda \mathbf{b}$ change. In representation-theoretic terms, the gravitational representation is the fibrewise evaluation representation, as on the lattice, supplemented by the abelian part $A_{\rm even}\mapsto\mathcal{L}_u$, $A_{\rm odd}\mapsto\mathcal{L}_v$, $G_\ell\mapsto0$. This part has no counterpart in the traceless lattice blocks \eqref{e.Onsager_p_blocks}, and at $\lambda=1$ the charges see it only through the single combination $\mathcal{L}_w$.
\end{itemize}


\section{Geodesic Dolan-Grady pairs in AdS\texorpdfstring{$_3$}{3}}\label{a.killing}

In this appendix we derive the result quoted in Section~\ref{ss.AdS3}. We consider vector fields $u$ and $v$ on AdS$_3$ that satisfy the assumptions 
\begin{enumerate}
    \item[(a)] $[u,v]_{\mathcal{L}}=0$,
    \item[(b)] $w=u+v$ is a Killing vector,
    \item[(c)] the integral curves of $u$ and $v$ are affinely parametrized geodesics and the norms are constant, $\nabla_uu=\nabla_vv=0$ and $u^2=v^2=\alpha L^2$, cf.~\eqref{e.3sol1}--\eqref{e.3sol2}.
\end{enumerate}
We also assume that $u$ and $v$ are linearly independent on an open connected set $U\subset M$. Otherwise $R(u,v)=-(u\wedge v)/L^2$ vanishes, so that $[A,B]=0$ and the pair is trivial. All statements below are local and refer to $U$. We show that, up to exchanging $u$ and $v$, the only solutions are $u=w_L$ and $v=w_R$, where $w_L$ and $w_R$ are the components of $w$ in the left- and right-moving $\mathfrak{sl}(2,\mathbb{R})$ factors of the isometry algebra.

Throughout this appendix we work in standard component formalism. We denote by $\varepsilon_{\mu\nu\rho}$ the volume form of AdS$_3$, with the orientation fixed by $\varepsilon_{txz}=+\sqrt{|g|}$ in the Poincar\'e coordinates \eqref{e.pmmetrikka}, where $x^\pm=t\pm x$. In Lorentzian signature it satisfies
\begin{equation}\label{e.k.epseps}
    \varepsilon_{\mu\nu\rho}\,\varepsilon^{\mu\sigma\tau}=-\big(\delta^\sigma_\nu\delta^\tau_\rho-\delta^\tau_\nu\delta^\sigma_\rho\big).
\end{equation}
In three dimensions every antisymmetric tensor can be written as $F_{\mu\nu}=\varepsilon_{\mu\nu\rho}f^\rho$ for a unique vector $f$. We use this fact repeatedly.

\paragraph{Step 1: Left- and right-moving Killing vectors.}
Let $\xi$ be a Killing vector of AdS$_3$. Since $\nabla_\mu\xi_\nu$ is antisymmetric, we can write $\nabla_\mu\xi_\nu=\varepsilon_{\mu\nu\rho}\eta^\rho$, and we call the vector $\eta$ the curl of $\xi$. The second derivative of a Killing vector is fixed by the curvature~\cite{Wald:1984rg}, which in AdS$_3$ gives
\begin{equation}\label{e.k.killid}
    \nabla_\lambda\nabla_\mu\xi_\nu=\frac{1}{L^2}\big(g_{\lambda\mu}\xi_\nu-g_{\lambda\nu}\xi_\mu\big).
\end{equation}
We insert $\nabla_\mu\xi_\nu=\varepsilon_{\mu\nu\rho}\eta^\rho$ on the left-hand side, contract both sides with $\varepsilon^{\mu\nu\kappa}$ and use \eqref{e.k.epseps}. This gives
\begin{equation}\label{e.k.curl2}
    \nabla_\lambda\eta_\kappa=\frac{1}{L^2}\,\varepsilon_{\lambda\kappa\rho}\,\xi^\rho .
\end{equation}
The right-hand side is antisymmetric in $\lambda$ and $\kappa$, so $\eta$ is again a Killing vector,\footnote{Since taking symmetrization of \eqref{e.k.curl2} in $\lambda$ and $\kappa$ makes RHS vanish and the equation becomes the defining condition for the Killing vector.} and \eqref{e.k.curl2} says that its curl is $\xi/L^2$. The curl therefore maps the 6-dimensional space of Killing vectors to itself and squares to $1/L^2$. Its eigenvalues are $\pm1/L$, and every Killing vector splits uniquely as $w=w_L+w_R$, with $w_{L,R}=\frac12\big(w\pm L\,\mathrm{curl}\,w\big)$ and
\begin{equation}\label{e.k.chiral}
    \nabla_\mu(w_L)_\nu=\frac1L\,\varepsilon_{\mu\nu\rho}\,w_L^\rho,\qquad \nabla_\mu(w_R)_\nu=-\frac1L\,\varepsilon_{\mu\nu\rho}\,w_R^\rho .
\end{equation}

We will need three consequences of \eqref{e.k.chiral}.
\begin{enumerate}
    \item[(i)] Contracting the first relation with $w_L^\mu$, or with $w_L^\nu$, gives zero. Hence $\nabla_{w_L}w_L=0$ and $\partial_\mu(w_L^2)=2w_L^\nu\nabla_\mu(w_L)_\nu=0$, i.e.\ $w_L$ is geodesic and has constant norm. The same holds for $w_R$.
    \item[(ii)] The mixed derivatives are
    \begin{equation}\label{e.k.mixed}
        (\nabla_{w_L}w_R)_\nu=-\frac1L\,\varepsilon_{\mu\nu\rho}\,w_L^\mu w_R^\rho=(\nabla_{w_R}w_L)_\nu .
    \end{equation}
    Hence $[w_L,w_R]_{\mathcal L}=\nabla_{w_L}w_R-\nabla_{w_R}w_L=0$, and $\nabla_{w_L}w_R$ vanishes exactly at the points where $w_L$ and $w_R$ are linearly dependent.
    \item[(iii)] For two commuting Killing vectors $X$ and $Y$, the Killing equation gives $\nabla_\mu(X\cdot Y)=-(\nabla_XY+\nabla_YX)_\mu=-2(\nabla_XY)_\mu$. For the scalar $P\equiv w_L\cdot w_R$ this reads
    \begin{equation}\label{e.k.gradP}
        \nabla_{w_L}w_R=-\tfrac12\,\nabla P .
    \end{equation}
    By \eqref{e.k.mixed}, $\nabla P$ is orthogonal to $w_L$ and $w_R$, so $w_L(P)=w_R(P)=0$. Using \eqref{e.k.epseps}, its norm is
    \begin{equation}\label{e.k.normP}
        (\nabla P)^2=\frac{4}{L^2}\big(P^2-w_L^2\,w_R^2\big).
    \end{equation}
    At points where $w_L$ and $w_R$ are linearly independent, this vanishes exactly when they span a null plane.
\end{enumerate}

\paragraph{Step 2: Symmetric and antisymmetric parts.}
We split the derivative of $u$ into its symmetric and antisymmetric parts,
\begin{equation}
    \nabla_\mu u_\nu=S_{\mu\nu}+F_{\mu\nu},\qquad S_{\mu\nu}=S_{\nu\mu},\quad F_{\mu\nu}=-F_{\nu\mu}.
\end{equation}
The vector $u$ is Killing if and only if $S_{\mu\nu}=0$. Since $w$ is Killing, the symmetric part of $\nabla_\mu v_\nu=\nabla_\mu w_\nu-\nabla_\mu u_\nu$ is $-S_{\mu\nu}$, so
\begin{equation}
    \nabla_\mu v_\nu=-S_{\mu\nu}+H_{\mu\nu},\qquad H_{\mu\nu}=-H_{\nu\mu}.
\end{equation}
Next we use condition (c). The geodesic equation contracts $\nabla_\mu u_\nu$ with $u$ on the first index, $0=u^\mu\nabla_\mu u_\nu=u^\mu(S_{\mu\nu}+F_{\mu\nu})$. The constancy of $u^2$ contracts it on the second index, $0=\tfrac12\partial_\nu(u^2)=u^\mu\nabla_\nu u_\mu=u^\mu(S_{\mu\nu}-F_{\mu\nu})$. Taking the sum and the difference of these two equations, and repeating the argument for $v$, we find
\begin{equation}\label{e.k.annih}
    u^\mu S_{\mu\nu}=u^\mu F_{\mu\nu}=0,\qquad v^\mu S_{\mu\nu}=v^\mu H_{\mu\nu}=0 .
\end{equation}

\paragraph{Step 3: Antisymmetric parts in three dimensions.}
Write $F_{\mu\nu}=\varepsilon_{\mu\nu\rho}f^\rho$. The contraction $u^\mu F_{\mu\nu}=\varepsilon_{\mu\nu\rho}u^\mu f^\rho$ is the Hodge dual of $u\wedge f$, so the condition \eqref{e.k.annih} means that $f$ is parallel to $u$. The same argument applies to $H_{\mu\nu}$ and $v$. Hence
\begin{equation}\label{e.k.FH}
    F_{\mu\nu}=\varphi\,\varepsilon_{\mu\nu\rho}u^\rho,\qquad H_{\mu\nu}=\psi\,\varepsilon_{\mu\nu\rho}v^\rho
\end{equation}
for some smooth functions $\varphi$ and $\psi$ on $U$.

\paragraph{Step 4: The Lie bracket.}
Since the connection is torsion-free, condition (a) reads $\nabla_uv=\nabla_vu$. By \eqref{e.k.annih} the symmetric part $S$ drops out of both sides, and with \eqref{e.k.FH} we get
\begin{equation}
    (\nabla_uv)_\nu=u^\mu H_{\mu\nu}=\psi\,\varepsilon_{\mu\nu\rho}u^\mu v^\rho,\qquad (\nabla_vu)_\nu=v^\mu F_{\mu\nu}=-\varphi\,\varepsilon_{\mu\nu\rho}u^\mu v^\rho .
\end{equation}
Since $u$ and $v$ are linearly independent, $\varepsilon_{\mu\nu\rho}u^\mu v^\rho\neq0$, and therefore $\psi=-\varphi$. In the derivative of $w=u+v$ the symmetric parts cancel, and we are left with
\begin{equation}\label{e.k.dw}
    \nabla_\mu w_\nu=\varphi\,\varepsilon_{\mu\nu\rho}(u-v)^\rho .
\end{equation}

\paragraph{Step 5: Comparison with the chiral decomposition.}
By \eqref{e.k.chiral}, the derivative of $w=w_L+w_R$ is also given by $\nabla_\mu w_\nu=\frac1L\varepsilon_{\mu\nu\rho}(w_L-w_R)^\rho$. Comparing with \eqref{e.k.dw}, and using that the vector $f$ in $\varepsilon_{\mu\nu\rho}f^\rho$ is unique, we obtain
\begin{equation}\label{e.k.compare}
    \varphi\,(u-v)=\frac1L\,(w_L-w_R).
\end{equation}
The function $\varphi$ cannot vanish on an open subset of $U$. If it did, the Killing vector $w_L-w_R$ would vanish there, and hence everywhere, since a Killing vector is determined by its value and its first derivative at a single point~\cite{Wald:1984rg}. Then $w_L=w_R$ would lie in both eigenspaces of the curl, so that $w_L=w_R=0$ and $w=0$. We may therefore work on the subset of $U$ where $\varphi\neq0$ and define $\beta\equiv1/(L\varphi)$. Then \eqref{e.k.compare} gives $u-v=\beta(w_L-w_R)$, and together with $u+v=w_L+w_R$ we find
\begin{equation}\label{e.k.uvbeta}
    u=\tfrac12\big((1+\beta)\,w_L+(1-\beta)\,w_R\big),\qquad v=\tfrac12\big((1-\beta)\,w_L+(1+\beta)\,w_R\big).
\end{equation}
It follows that $u\wedge v=\beta\,w_L\wedge w_R$, so $w_L$ and $w_R$ are linearly independent and span the same plane as $u$ and $v$. At this stage $\beta$ is an arbitrary non-vanishing function: \eqref{e.k.uvbeta} follows from (a)--(c), but for general $\beta$ it does not satisfy them. We now impose the geodesic equation on \eqref{e.k.uvbeta} directly.

\paragraph{Step 6: The geodesic equation.}
By (i) and (ii), $\nabla_{w_L}w_L=\nabla_{w_R}w_R=0$ and $\nabla_{w_R}w_L=\nabla_{w_L}w_R$, so that
\begin{equation}
    \nabla_uw_L=\tfrac12(1-\beta)\,\nabla_{w_L}w_R,\qquad \nabla_uw_R=\tfrac12(1+\beta)\,\nabla_{w_L}w_R .
\end{equation}
Including the derivative of $\beta$ and using \eqref{e.k.gradP}, we find
\begin{equation}\label{e.k.geod}
\begin{split}
    \nabla_uu&=\tfrac12\,u(\beta)\,(w_L-w_R)+\tfrac12(1-\beta^2)\,\nabla_{w_L}w_R\\
    &=\tfrac12\,u(\beta)\,(w_L-w_R)-\tfrac14(1-\beta^2)\,\nabla P .
\end{split}
\end{equation}
We contract \eqref{e.k.geod} with $\nabla P$. The first term drops out, because $(w_L-w_R)\cdot\nabla P=w_L(P)-w_R(P)=0$ by (iii). The geodesic equation $\nabla_uu=0$ therefore implies
\begin{equation}
    (1-\beta^2)\,(\nabla P)^2=0 .
\end{equation}
By \eqref{e.k.normP}, $(\nabla P)^2$ is non-zero except where the plane spanned by $w_L$ and $w_R$, equivalently by $u$ and $v$, is null.\footnote{For the solutions obtained below, these are the points where $u\cdot v=\pm u^2$, i.e.\ where the spectral parameter \eqref{e.spectral_x} takes the values $\Xi=\mp1$. In the BTZ example of Section~\ref{ss.BTZT} they are the two horizons.} The norms $w_L^2$ and $w_R^2$ are constant by (i), and $\nabla P\neq0$ by \eqref{e.k.mixed} and \eqref{e.k.gradP}. The plane is therefore null only on at most two level sets of $P$, which, like the set where $\varphi=0$, have empty interior. Hence $\beta^2=1$, or equivalently $\varphi^2=1/L^2$, on a dense subset of $U$, and by continuity of $\varphi$ on all of $U$. Since $U$ is connected, the sign of $\varphi$ is constant, and $\beta=\pm1$.

\paragraph{Result.}
For $\beta=1$, \eqref{e.k.uvbeta} gives $u=w_L$ and $v=w_R$, while $\beta=-1$ gives the same pair with $u$ and $v$ exchanged. In both cases $u$ and $v$ are Killing vectors, i.e.\ $S_{\mu\nu}=0$, and \eqref{e.k.FH} reduces to \eqref{e.k.chiral} with $\varphi=\pm1/L$. The norm condition in (c) becomes
\begin{equation}
    w_L^2=w_R^2=\alpha L^2 .
\end{equation}
Conversely, for any Killing vector $w$ whose components satisfy this condition, the pair $u=w_L$, $v=w_R$ satisfies (a)--(c) by (i) and (ii). These are the solutions used in Section~\ref{ss.AdS3}.

The same steps apply to dS$_3$. There the curvature has the opposite sign, so the right-hand side of \eqref{e.k.killid} changes sign and the curl squares to $-1/L^2$. Its eigenvalues are $\pm i/L$, and $w_L$ and $w_R$ are complex, as in Section~\ref{ss.dS3}. Steps 2--6 go through with $1/L$ replaced by $i/L$ and again give $u=w_L$ and $v=w_R$, now with $w_L^2=w_R^2=-\alpha L^2$.


\bibliographystyle{JHEP}
\bibliography{draft} 

\end{document}